\documentclass[12pt]{article}
\usepackage[T1]{fontenc}
\usepackage[utf8]{inputenc}
\usepackage{lmodern}
\usepackage{amsmath,amssymb,amsthm,mathtools}
\usepackage{mathrsfs}
\usepackage[margin=0.95in]{geometry}
\usepackage{enumitem}
\SetEnumitemKey{resultparts}{label=(\roman*),leftmargin=*,
  topsep=3pt plus 1pt minus 1pt,itemsep=2pt plus 1pt,parsep=0pt,partopsep=0pt}
\usepackage{needspace}
\usepackage[round,authoryear]{natbib}
\usepackage{hyperref}
\usepackage{color}

\IfFileExists{kotex.sty}{\usepackage{kotex}}{}

\hypersetup{
  colorlinks=false,
  pdfborder={0 0 1},
  linkbordercolor={1 0 0}, % 수식·정리·섹션 참조
  citebordercolor={0 1 0}, % 문헌 인용
  urlbordercolor={0 0 1}   % URL
}
\mathtoolsset{showonlyrefs=true}  % only equations which are labeled AND referenced will be numbered.   % IMPORTANT NOTE...must use \eqref{} instead of (\ref{}) 

\numberwithin{equation}{section}
\newtheorem{theorem}{Theorem}[section]
\newtheorem{proposition}[theorem]{Proposition}

\newtheorem{lemma}[theorem]{Lemma}
\newtheorem{corollary}[theorem]{Corollary}
\theoremstyle{definition}
\newtheorem{definition}[theorem]{Definition}
\newtheorem*{definition*}{Definition}
\newtheorem{assumption}[theorem]{Assumption}

\theoremstyle{remark}
\newtheorem{remark}[theorem]{Remark}
\newtheorem*{remark*}{Remark}
\allowdisplaybreaks[1]
\hypersetup{
  pdftitle={A Model-Free Hansen--Scheinkman Decomposition for Sublinear Sub-Markov Semigroups},
  pdfauthor={Jongjin Park and Hyungbin Park},
  pdfsubject={MSC2020 subject classifications. Primary 60J35, 91G30; secondary 60G44, 35P30.},
  pdfkeywords={Hansen--Scheinkman decomposition, sublinear semigroups, critical eigenpairs, model uncertainty, stochastic discount factors, long bond}
}

\begin{document}
\lefthyphenmin=2
\righthyphenmin=3
\title{A Model-Free Hansen--Scheinkman Decomposition for Sublinear Sub-Markov Semigroups}
\author{Jongjin Park\textsuperscript{a}\thanks{pjj4230@snu.ac.kr}\hspace{0.75em}and Hyungbin Park\textsuperscript{a,b}\thanks{hyungbin@snu.ac.kr}\\[.5em]
\small \textsuperscript{a}\,Research Institute of Mathematics, Seoul National University, Seoul, Republic of Korea\\
\small \textsuperscript{b}\,Department of Mathematical Sciences, Seoul National University, Seoul, Republic of Korea}
\date{16 November 2026}
\maketitle

\begin{abstract}
 This paper develops a model-free Hansen--Scheinkman decomposition for sublinear sub-Markov semigroups. Starting from an axiomatically specified semigroup, we derive the decomposition without specifying a probabilistic setting or a stochastic discount factor in advance. The decomposition factors the semigroup into three components representing long-term discounting, transitory state dependence, and the long forward valuation of future payoffs. The main challenge is to establish the convergence of long forward valuations as the time horizon tends to infinity, particularly when the state space is noncompact or the long forward valuation semigroup fails to preserve constants. To overcome these difficulties, we develop a spectral theory for sublinear sub-Markov semigroups on noncompact state spaces by combining local H\"older estimates with Lyapunov bounds. As an application of these model-free results, we derive a robust Hansen--Scheinkman decomposition of a stochastic discount factor under a family of probability measures.
\end{abstract}

\begin{quote}
\end{quote}

\section{Introduction}\label{sec:introduction}

\subsection{Overview}

The Hansen--Scheinkman (HS) decomposition plays a central role in the economic analysis of long-term asset prices. The decomposition provides insight into the asymptotic behavior of the stochastic discount factor and reveals how long-term risks are priced. An extensive literature has examined the HS decomposition in the classical framework of linear valuation~\citep{hansen2009long,qin2017long}. This paper extends the decomposition to a sublinear valuation framework. We establish a model-free version of the HS decomposition without specifying a probabilistic setting or a stochastic discount factor in advance. As an application of this result, we derive a robust HS decomposition of a stochastic discount factor under a family of probability measures.

In the classical linear setting, the HS decomposition expresses the stochastic discount factor as a product of three components. For a state process $X$ starting at $x$ and a stochastic discount factor $\mathsf{S}$, this factorization takes the form
\begin{equation}\label{eqn:our_decomp}
	\mathsf{S}_t=e^{-\lambda t}\frac{\phi(x)}{\phi(X_t)}N_t,
	\qquad t\ge0,
\end{equation}
where the exponential term is the discounting component with long-term rate $\lambda$, the ratio $\frac{\phi(x)}{\phi(X_t)}$ is the transitory component determined by the positive function $\phi$, and $N$ is a positive martingale that defines the long forward measure. The rate $\lambda$ and the function $\phi$ also determine the price of the long bond, given by $B_t^\infty=e^{\lambda t}\phi(X_t)/\phi(x)$.

This classical HS decomposition also admits a formulation in terms of a linear sub-Markov semigroup $\mathcal L$. The time-zero value of a payoff $f(X_t)$ is given by
\begin{equation}
	\mathcal L_t f(x):=\mathbb E_x[\mathsf{S}_t f(X_t)].
\end{equation}
The long forward valuation semigroup $\mathcal Q$ is defined by
\[
\mathcal Q_t g(x)
:=\mathbb E_x\!\left[N_t g(X_t)\right]
=\mathbb E_x'\!\left[g(X_t)\right]
\]
for each test function $g$, where $\mathbb E_x'$ denotes expectation under the long forward measure for the initial state $x$. Substituting \eqref{eqn:our_decomp} into the definition of $\mathcal L_t f(x)$ yields
\begin{equation}\label{eqn:HS_valuation}
	\mathcal L_t f(x)
	=e^{-\lambda t}\phi(x)\,
	\mathcal Q_t\Bigl(\frac{f}{\phi}\Bigr)(x).
\end{equation}
Equation~\eqref{eqn:HS_valuation} expresses the decomposition as an identity between operators acting on payoff functions. This formulation allows long-term analysis to begin with a given valuation semigroup without first specifying the probability law of the state process. In practice, prices of traded payoffs are observable even when the dynamics of the underlying state process are difficult to infer.

This paper makes three main contributions.
First, we establish a model-free HS decomposition for an axiomatically specified sublinear sub-Markov semigroup $\mathcal T$. Under suitable conditions, the classical factorization~\eqref{eqn:HS_valuation} extends to $\mathcal T$ in the form
\begin{equation}\label{eqn:model_free_HS_valuation}
	\mathcal T_t f(x)
	=e^{-\lambda t}\phi(x)\,
	\mathcal Q_t\Bigl(\frac{f}{\phi}\Bigr)(x),
\end{equation}
where $\lambda$ is the long-term discount rate for a unit payoff, $\phi$ is the normalized positive function satisfying $\mathcal T_t\phi=e^{-\lambda t}\phi$ for all $t\ge0$, and $\mathcal Q$ is the sublinear long forward valuation semigroup.
We prove that $\mathcal Q_t(f/\phi)$ in~\eqref{eqn:model_free_HS_valuation} converges exponentially in a weighted norm to a constant that depends on $f$.
To the best of our knowledge, this is the first derivation of the HS decomposition directly from a sublinear semigroup without specifying a probability model or a stochastic discount factor in advance.
We also derive an analogous HS decomposition for the superlinear sub-Markov semigroup defined by $f\mapsto-\mathcal T_t(-f)$.

We emphasize that the HS decomposition remains model-free, although the proof relies on the stochastic representation of $\mathcal T$ developed in Section~\ref{sec:preliminaries}. The auxiliary probability measures underlying this representation are constructed directly from $\mathcal T$ itself. These measures serve a purely mathematical purpose and carry no empirical interpretation as laws governing market outcomes.

Second, we apply our model-free results to a probabilistic setting and derive a robust HS decomposition under model uncertainty. Consider a state process $X$ with $X_0=x$, a suitable family $\mathscr P_x$ of probability measures describing its possible dynamics, and a stochastic discount factor $\mathsf{S}$ common to all measures in $\mathscr P_x$. For each initial state $x$, write $\mathcal{E}^{\mathscr P_x}:=\sup_{\mathbb P\in\mathscr P_x}\mathbb E^{\mathbb P}$ for the upper expectation over $\mathscr P_x$. The upper expectation of discounted payoffs defines the sublinear sub-Markov semigroup
\[
\mathcal T_t f(x)
:=\mathcal{E}^{\mathscr P_x}[\mathsf{S}_t f(X_t)]
=\sup_{\mathbb P\in\mathscr P_x}
\mathbb E^{\mathbb P}\!\left[\mathsf{S}_t f(X_t)\right].
\]
Applying the model-free decomposition to this semigroup, we obtain
\begin{equation}\label{eqn:ro}
	\mathsf{S}_t=e^{-\lambda t}\frac{\phi(x)}{\phi(X_t)}N_t,
	\qquad t\ge0,
\end{equation}
where the long-term discount rate $\lambda$ and the normalized positive function $\phi$ are those in~\eqref{eqn:model_free_HS_valuation}, and $N$ is an $\mathcal{E}^{\mathscr P_x}$-martingale.
The robust HS decomposition in~\eqref{eqn:ro} extends the single-measure results of \citet{hansen2009long} and \citet{qin2017long} to a family of probability measures and includes the volatility uncertainty setting of \citet{KimPark2025} as a special case.
A similar decomposition can also be obtained for model-specific stochastic discount factors $\mathsf{S}^{\mathbb P}$ from the semigroup $\mathcal T_t f(x):=\sup_{\mathbb P\in\mathscr P_x}\mathbb E^{\mathbb P}[\mathsf{S}_t^{\mathbb P} f(X_t)]$.

One of the key distinctions between the classical and robust HS decompositions lies in the economic role of $N$. In the classical decomposition \eqref{eqn:our_decomp}, the martingale $N$ plays two distinct roles: $N$ determines long forward valuations and serves as the density process of the long forward measure. Under model uncertainty, $N$ retains the first role. Specifically, the robust long forward valuation semigroup $\mathcal Q$ admits the representation
\begin{equation}
	\mathcal Q_t g(x)=\mathcal{E}^{\mathscr P_x}[N_t g(X_t)]
\end{equation}
for each admissible test function $g$.
The second role, however, is no longer guaranteed, since $N$ is in general only a supermartingale under each $\mathbb P\in\mathscr P_x$ and therefore need not define a long forward measure.
This motivates the search for a factor of $N$ that can serve as a density
process for a change of measure.

Third, we study a finer decomposition of the $\mathcal E^{\mathscr P_x}$-martingale $N$. Specifically, we investigate the conditions under which $N$ admits a factorization $N=Me^{-K}$, where $M$ is a positive symmetric $\mathcal E^{\mathscr P_x}$-martingale and $K$ is a nondecreasing process. 
This factorization yields the quasi-sure representation
\begin{equation}
    \mathsf{S}_t=e^{-\lambda t}\frac{\phi(x)}{\phi(X_t)}M_te^{-K_t}.
\end{equation}
The factor $e^{-K}$ captures the cumulative downward adjustment due to model uncertainty, while $M$ plays the second economic role of the classical martingale $N$ in \eqref{eqn:our_decomp}. In particular, the symmetry of $M$ ensures that, under each model $\mathbb P\in\mathscr P_x$, $M$ serves as the density process for a change of measure from $\mathbb P$ to $\mathbb Q^{\mathbb P}$. The robust long forward valuation semigroup $\mathcal Q$ then admits the representation
\begin{equation}
    \mathcal Q_t g(x)
    =\mathcal E^{\mathscr P_x}\!\left[M_t e^{-K_t}g(X_t)\right]
    =\sup_{\mathbb P\in\mathscr P_x}
    \mathbb E^{\mathbb Q^{\mathbb P}}\!\left[e^{-K_t}g(X_t)\right]
\end{equation}
for each admissible test function $g$.

\subsection{Mathematical challenges}
\label{subsec:mathematical-challenges}

Two mathematical challenges arise in deriving the model-free HS decomposition~\eqref{eqn:model_free_HS_valuation} and analyzing the long-term behavior of $\mathcal T$.
The first challenge is to develop a spectral theory for sublinear sub-Markov semigroups on noncompact state spaces.
Nonlinear spectral methods for strongly positive operators are well established in the compact setting \citep{arapostathis2016risk}.
These methods, however, do not extend directly to a noncompact state space because local regularity estimates alone are insufficient to control the behavior of valuations at infinity.
To overcome this difficulty, we first derive local H\"older estimates using the stochastic representation of sublinear valuations developed by \citet{ParkCriensPark2026Global} and probabilistic occupation estimates \citep{Krylov2012Estimates}.
Combining these estimates with the control at infinity provided by a Lyapunov condition, we show that, on a suitable weighted function space, each valuation operator contracts the Kuratowski measure of noncompactness by a factor strictly smaller than its cone spectral radius.
This allows us to apply the nonlinear Krein--Rutman theorem of \citet{MalletParetNussbaum2010} at each fixed maturity.
Applying a compactness argument over dyadic maturities to $\mathcal T$ and its conjugate $f\mapsto-\mathcal T_t(-f)$, we obtain a positive and a negative eigenfunction for the semigroup.

The second challenge is to establish exponential convergence of
$\mathcal Q_t(f/\phi)$ in~\eqref{eqn:model_free_HS_valuation}
to a constant in a weighted norm as $t\to\infty$.
Two difficulties arise naturally when the analysis starts from a
sublinear sub-Markov semigroup.
First, although normalization by the positive eigenfunction gives
$\mathcal Q_t1=1$, sublinearity does not guarantee that
$\mathcal Q_t(-1)=-1$.
Thus $\mathcal Q$ may fail to preserve constants, a property underlying the ergodic theory of sublinear Markov semigroups developed by \citet{feng2021ergodicity} and the weighted contraction argument of \citet{ZhaoZhao2026Weighted}.
Second, our spectral construction of $\phi$ establishes its local H\"older continuity but does not guarantee that $\nabla\phi$ exists at every point of $D$.
This poses an obstacle to adapting several approaches to the long-term analysis of Hamilton--Jacobi--Bellman equations, in which the drift of an auxiliary ergodic diffusion is defined in terms of the gradient of a solution to the associated stationary equation \citep{ichihara2013large,robertson2015large,arapostathis2020relative}.

To address both difficulties, we combine the stochastic representation of $\mathcal T$ with a weighted contraction argument that requires neither preservation of all constants by $\mathcal Q$ nor differentiability of $\phi$.
Specifically, we measure the weighted distance from $g=f/\phi$ to the set of constants fixed by every $\mathcal Q_s$. When this set is the nonnegative half-line, the distance is the maximum of the weighted oscillation of $g$ and the weighted norm of its negative part.
To estimate this distance along the orbit $(\mathcal Q_t g)_{t\ge0}$, we derive upper and lower bounds on $\mathcal Q_t g(x)$ using probability measures attaining $\mathcal T_t f(x)$ and $\mathcal T_t\phi(x)$, respectively.
Combining these bounds with occupation estimates, Lyapunov inequalities, and a compactness argument, we show that $\mathcal Q_T$ strictly contracts this distance for some $T>0$.
A uniform stability estimate then allows us to conclude that $\mathcal Q_t g$ converges exponentially to a constant in the
weighted norm.

\subsection{Related literature}
\label{subsec:related-literature}

A substantial body of research has contributed to the development of the HS decomposition in asset pricing.
\citet{alvarez2005using} decomposed the pricing kernel into permanent and transitory components in a discrete-time setting.
\citet{hansen2009long} and \citet{hansen2012dynamic} related the pricing of long-term risk to the spectral properties of valuation semigroups.
In a general Markovian setting, \citet{qin2016positive} established the uniqueness of the HS decomposition under a recurrence condition on the state process under the probability measure induced by a positive eigenfunction.
Using martingale methods, \citet{qin2017long} extended the long-term factorization of the stochastic discount factor to a general semimartingale framework and established its connection to the long bond and the long forward measure.
\citet{qin2018along} obtained a similar factorization within the Heath--Jarrow--Morton framework.
\citet{hansen2017stochastic} explored the economic implications of the probability measure induced by the martingale component of the decomposition.
More recently, \citet{severino2025long} reconciled the growth of the stochastic discount factor with the instantaneous relationships between returns and rates in markets with stochastic interest rates.
Using ergodic quadratic $G$-BSDEs, \citet{KimPark2025} derived a robust long-term decomposition of stochastic discount factors in models driven by $G$-Brownian motion.
Our framework accommodates more general forms of model uncertainty and recovers their decomposition as a special case.
Remark~\ref{rem:sdf-kim-park} and Appendix~\ref{app:kim-park-verification} discuss this connection in detail.

A central application of the HS decomposition is the analysis of risk premia across investment horizons.
Several studies have examined how the exposure of cash flows to risk and the price of that exposure evolve over time~\citep{borovivcka2011risk,hansen2012pricing,borovivcka2016term}.
\citet{bakshi2012variance} derived lower bounds on the variances of the permanent and transitory components of stochastic discount factors.
Other applications include the analysis of the term structure of asset prices and returns~\citep{backus2018term}.
\citet{qin2018blong} estimated the martingale component of the stochastic discount factor using U.S. Treasury data and examined its implications for the term structure of bond risk premia.

From a mathematical perspective, our results connect the HS decomposition to several areas of probability and stochastic control.
The spectral characterization of the long-term discount rate $\lambda$ in \eqref{eqn:model_free_HS_valuation} parallels that of long-term growth rates in risk-sensitive control~\citep{arapostathis2016risk}.
The exponential convergence of $\mathcal Q_t(f/\phi)$ is closely related to weighted convergence results for Markov chains~\citep{HairerMattingly2011Harris} and sublinear Markov semigroups~\citep{ZhaoZhao2026Weighted}.
The factorization $N=Me^{-K}$ also raises an aggregation problem in quasi-sure stochastic analysis~\citep{soner2011quasi,nutzsoner2012superhedging}, namely, whether $M$ and $K$ admit common versions across models.

One approach to studying long-term behavior is to construct an auxiliary diffusion from a solution of an elliptic equation.
\citet{guasoni2011portfolios} used a solution of an ergodic Hamilton--Jacobi--Bellman equation to identify the change of measure underlying their HS-type factorizations.
\citet{kardaras2012robust} used a generalized principal eigenfunction to transform a killed diffusion and related the asymptotic decay of survival probabilities to the ergodicity of the transformed process.
For semilinear parabolic equations with quadratic growth in the gradient, \citet{robertson2015large} specified the drift of an auxiliary diffusion in terms of the gradient of a stationary solution.
They combined Lyapunov estimates with the ergodicity of this diffusion to show that the centered solution converges locally uniformly to a constant.

Our long-term convergence results are also related to the ergodic theory of sublinear Markov semigroups.
\citet{feng2021ergodicity} established a spectral criterion for the ergodicity of an invariant sublinear expectation.
\citet{ZhaoZhao2026Existence} developed a Harris-type approach based on local coupling and applied it to a class of weakly dissipative $G$-SDEs.
More recently, \citet{ZhaoZhao2026Weighted} combined a Lyapunov drift condition with a local oscillation contraction to establish weighted exponential convergence to an invariant sublinear expectation.
Our analysis establishes the weighted convergence in \eqref{eq:normalized-orbit-convergence} without requiring $\mathcal Q$ to preserve constants.

The rest of this paper is structured as follows.
Section~\ref{sec:preliminaries} introduces dynamic sublinear valuations and establishes their stochastic representation.
Section~\ref{sec:holder-estimate} derives local H\"older estimates and Lyapunov bounds.
Section~\ref{sec:long-term-decomposition} uses these estimates to establish the model-free HS decomposition and prove exponential convergence of long forward valuations.
Section~\ref{sec:residual-factors} applies the model-free results to construct the robust long bond and derive the robust HS decomposition of a stochastic discount factor.
Section~\ref{sec:pricing-applications} determines when $N$ admits a common factorization $N=Me^{-K}$ and when $M$ defines a change of measure under each model.
Section~\ref{sec:conclusion} concludes.
Appendix~\ref{app:sdf-technical-proofs} proves Proposition~\ref{prop:eigenfunction-martingale}, Appendix~\ref{app:prelim-proofs} gives proofs and proof sketches for Section~\ref{sec:preliminaries}, and Appendix~\ref{app:sdf-examples} presents the models and calculations underlying Remarks~\ref{rem:sdf-aggregation-failure}, \ref{rem:sdf-kim-park} and~\ref{rem:sdf-strict-local}.

\section{Sublinear valuations and their stochastic representation}
\label{sec:preliminaries}

As a preliminary to the long-term analysis, we define a dynamic sublinear valuation $\mathcal T$ and establish its stochastic representation. 
All the results in this section were established in \citet{ParkCriensPark2026Global}.
For completeness, we sketch their proofs in Appendix~\ref{app:prelim-proofs}.

Let $D\subset\mathbb R^d$ be a convex open set with an exhaustion $D_n\Subset D_{n+1}$ by smooth convex open sets.
Write $\operatorname{USC}_b(D)$ for the bounded real-valued upper semicontinuous functions and $C_b^\infty(D)$ for smooth functions whose derivatives of every order, including order zero, are bounded.
A continuous function on $D$ is proper if its sublevel sets are compact in $D$; convergence outside compact sets always refers to this topology.
Throughout this paper, a time-homogeneous dynamic sublinear valuation refers to a sublinear sub-Markov semigroup as defined below.

\begin{definition}\label{def:valuation}
A dynamic sublinear valuation, or sublinear sub-Markov semigroup, is a family $\mathcal T=(\mathcal T_t)_{t\ge0}$
of maps from $\operatorname{USC}_b(D)$ into itself with $\mathcal T_0=I$ such that
\begin{enumerate}[label=(V\arabic*)]
\item\label{V1} $\mathcal T_t$ is monotone, positively homogeneous and subadditive.
\item\label{V2} $\|\mathcal T_tf\|_\infty\le\|f\|_\infty$.
\item\label{V3} $f_n\downarrow f$ in $\operatorname{USC}_b(D)$ implies $\mathcal T_tf_n\downarrow\mathcal T_tf$ pointwise.
\item\label{V4} $(t,x)\mapsto\mathcal T_tf(x)$ is upper semicontinuous on $[0,\infty)\times D$.
\item\label{V5} $\mathcal T_{s+t}=\mathcal T_s\mathcal T_t$ for $s,t\ge0$.
\end{enumerate}
\end{definition}

To study the long-term behavior of a dynamic sublinear valuation $\mathcal T$, we use its upper generator, which describes the infinitesimal action of $\mathcal T$ on $f\in C_b(D)$ and is defined by
\begin{equation}\label{eq:relaxed-upper-generator}
\overline{\mathcal G}^{\mathcal T}f(x)
:=\limsup_{\substack{h\downarrow0\\y\to x}}
\frac{\mathcal T_hf(y)-f(y)}{h},
\qquad f\in C_b(D),\quad x\in D.
\end{equation}
For each fixed $f\in C_b(D)$, the joint upper limit in \eqref{eq:relaxed-upper-generator} defines an extended-real-valued upper semicontinuous function of $x$.
We impose the following finiteness and locality conditions on $\overline{\mathcal G}^{\mathcal T}$ for $f\in C_b^\infty(D)$.

\begin{assumption}\label{ass:local-specification}
For a dynamic sublinear valuation $\mathcal T$, the quantity in \eqref{eq:relaxed-upper-generator} is finite for every $f\in C_b^\infty(D)$ and local in the following sense: if $f,g\in C_b^\infty(D)$ agree in a neighborhood of $x$, then $\overline{\mathcal G}^{\mathcal T}f(x)=\overline{\mathcal G}^{\mathcal T}g(x)$.
\end{assumption}

Write $\mathbb S^d$ for the symmetric matrices, $\mathbb S_+^d$ for their
positive semidefinite cone, and $J_x^2f=(f(x),\nabla f(x),D^2f(x))$.
Equip $\mathsf J=\mathbb R\times\mathbb R^d\times\mathbb S^d$ with the
inner product $\langle\xi,Z\rangle_{\mathsf J}=cz+b\cdot p+\tfrac12\operatorname{tr}(aH)$
for $\xi=(c,b,a)$ and $Z=(z,p,H)$. Set $L^\xi f(x)=\langle\xi,J_x^2 f\rangle_{\mathsf J}$.
The next proposition shows that it suffices for their values, gradients, and Hessians to agree at $x$.

\begin{proposition}\label{prop:upper-generating-function}
Under Assumption~\ref{ass:local-specification}, a unique finite
$G:D\times\mathsf J\to\mathbb R$ satisfies
\begin{equation}\label{eq:chosen-upper-generator}
 \overline{\mathcal G}^{\mathcal T}f(x)=G[f](x):=G(x,J_x^2f)
 \qquad(f\in C_b^\infty(D)).
\end{equation}
It has the following properties.
\begin{enumerate}[label=(G\arabic*),leftmargin=*]
\item\label{G1} $G$ is jointly upper semicontinuous and sublinear in $Z$, with
$|G(x,Z)-G(x,Z')|\le L_K\|Z-Z'\|$ for $x\in K\Subset D$ and some $L_K<\infty$.
\item\label{G2} $G$ is nondecreasing in $H$ in the positive semidefinite order.
\item\label{G3} $G$ is nonincreasing in $z$.
\end{enumerate}
\end{proposition}

For any $G:D\times\mathsf J\to\mathbb R$ satisfying \ref{G1}--\ref{G3},
define its support correspondence $x\mapsto\mathfrak A_G(x)$ by
\begin{equation}\label{eq:support-correspondence}
\mathfrak A_G(x):=
\bigl\{\xi\in\mathsf J:
\langle\xi,Z\rangle_{\mathsf J}\le G(x,Z)
\text{ for every }Z\in\mathsf J\bigr\},
\qquad x\in D.
\end{equation}

\begin{lemma}\label{lem:support-correspondence-properties}
The correspondence in \eqref{eq:support-correspondence} is locally bounded
with closed graph and nonempty compact convex values in
$(-\infty,0]\times\mathbb R^d\times\mathbb S_+^d$, and
\begin{equation}\label{eq:support-representation}
 G(x,Z)=\max_{\xi\in\mathfrak A_G(x)}\langle\xi,Z\rangle_{\mathsf J}.
\end{equation}
\end{lemma}

\begin{proof}
The support function of the set in \eqref{eq:support-correspondence} is $G(x,\cdot)$ by finite-dimensional convex duality, which gives \eqref{eq:support-representation}.
By \ref{G1}, the graph is closed and
$\|\xi\|\le L_K$ for $x\in K\Subset D$ and $\xi\in\mathfrak A_G(x)$.
Testing \eqref{eq:support-correspondence} at $(0,0,-H)$ with $H\ge0$ and at $(1,0,0)$
gives $a\ge0$ and $c\le0$ by \ref{G2} and \ref{G3}, respectively.
See \citet[Lemma~2.2]{ParkCriensPark2026Global}.
\end{proof}

We now introduce the canonical path space on which the probability laws representing $\mathcal T$ are defined.
Let $\widehat D=D\cup\{\Delta\}$ be the one-point compactification and equip
$\Omega^{\mathrm{cad}}=D([0,\infty),\widehat D)$ with the Skorokhod $J_1$ topology.
For the coordinate process $X$, set $\zeta=\inf\{t:X_t=\Delta\}$.
Let $\Omega$ be the standard Borel subspace of paths continuous before $\zeta$
and absorbed at $\Delta$ thereafter. Use $\mathcal F_t=\sigma(X_r:r\le t)$,
$\mathcal F=\sigma(X_r:r\ge0)$ and the relative weak topology on
$\mathcal M=\{\mathbb P\in\mathcal P(\Omega^{\mathrm{cad}}):\mathbb P(\Omega)=1\}$.
Extend payoffs by zero at $\Delta$. Set $\tau_n^s=\inf\{t\ge s:X_t\notin D_n\}$ and $\tau_n=\tau_n^0$.

On the canonical path space $\Omega$, an \emph{uncertainty structure} consists of a family of nonempty fibers $\mathcal P_{s,x}\subset\mathcal M$, indexed by $s\ge0$ and $x\in\widehat D$, such that $X_r=x$ for all $r\le s$, $\mathbb P$-almost surely, under every $\mathbb P\in\mathcal P_{s,x}$.
We write $\mathcal P_x=\mathcal P_{0,x}$.
We define the family of laws $\mathcal P(G)$ as follows.
Informally, each fiber $\mathcal P_{s,x}(G)$ consists of the laws under which $X$ starts from $(s,x)$ and its local characteristics take values in $\mathfrak A_G(X_r)$ before killing.
To be precise, for $s\ge0$ and $x\in D$, let $\mathcal P_{s,x}(G)$ consist of the laws $\mathbb P\in\mathcal M$ satisfying $\mathbb P(X_r=x\text{ for every }0\le r\le s)=1$ for which there exist progressively measurable coefficients $\xi_r=(c_r,b_r,a_r)$ with
\[
\xi_r\in\mathfrak A_G(X_r)
\qquad dr\otimes\mathbb P\text{-a.e. on }\{s\le r<\zeta\}
\]
such that the following hold in the usual augmentation under $\mathbb P$.
\begin{enumerate}[resultparts]
\item\label{part:law-characteristics-i}
The process $N^\zeta_t:=\mathbf1_{\{\zeta\le t\}}$ has predictable compensator
\begin{equation}\label{eq:generic-killing-compensator}
A_t^{\mathbb P}=\int_s^{t\vee s}(-c_r)\mathbf1_{\{r<\zeta\}}\,dr,
\qquad t\ge0.
\end{equation}
\item\label{part:law-characteristics-ii}
For every open $U\Subset D$ containing $x$ and every $s<T<\infty$, set
$\rho:=T\wedge\inf\{r\ge s:X_r\notin U\}$.
Let $X^\rho$ agree with $X$ before $\rho$ and thereafter remain at $X_\rho$ on $\{\rho<\zeta\}$ and at $X_{\zeta-}$ on $\{\rho=\zeta\}$.
There is a continuous local $\mathbb P$-martingale $M^\rho$, zero up to $s$, such that
\begin{equation}\label{eq:generic-live-characteristics}
X^\rho_t=x+\int_s^{t\wedge\rho}b_r\,dr+M^\rho_t,
\qquad
\langle M^\rho\rangle_t=\int_s^{t\wedge\rho}a_r\,dr,
\qquad t\ge s.
\end{equation}
\end{enumerate}
For $x=\Delta$, set $\mathcal P_{s,\Delta}(G)=\{\delta_\Delta\}$,
where $\delta_\Delta$ is concentrated on the constant path at $\Delta$.

To value a payoff in two steps as in \ref{V5}, we condition and paste
laws at the intermediate date.
For $\mathbb P\in\mathcal M$ and deterministic $t\ge0$, write
\begin{equation}\label{eq:restarted-conditioning}
 \mathbb P_{t,\omega}=\mathbb P((X_{r\vee t})_{r\ge0}\in\cdot\mid\mathcal F_t)(\omega).
\end{equation}
In \eqref{eq:restarted-conditioning}, only the past is replaced by the constant $X_t$.
A restart-compatible $\mathcal F_t$-measurable kernel $\nu$ assigns each $\omega$
a law with past constant at $X_t(\omega)$ through $t$. Write
$\omega\otimes_t\eta$ for the path following $\omega$ through $t$ and
$\eta$ thereafter and set
\begin{equation}\label{eq:restarted-concatenation}
 (\mathbb P\otimes_t\nu)(A)=\int\!\!\int
 \mathbf1_A(\omega\otimes_t\eta)\,\nu(\omega,d\eta)\,\mathbb P(d\omega).
\end{equation}
The next definition combines compactness with stability under \eqref{eq:restarted-conditioning} and \eqref{eq:restarted-concatenation}.
For singleton fibers, the latter reduces to the Markov property.

\begin{definition}\label{def:uncertainty-stability}
An uncertainty structure is stable if it has both properties below.
\begin{enumerate}[resultparts]
\item\label{item:uncertainty-topological-stability}
Topological stability. The fibers are convex, the graph over $[0,\infty)\times D$
is closed and the union of the fibers over each compact subset is compact.
\item\label{item:uncertainty-dynamic-stability}
Dynamic stability. For $\mathbb P\in\mathcal P_{s,x}$ and deterministic $t\ge s$,
$\mathbb P_{t,\omega}\in\mathcal P_{t,X_t(\omega)}$ almost surely, and
$\mathbb P\otimes_t\nu\in\mathcal P_{s,x}$ whenever
$\nu$ is a restart-compatible $\mathcal F_t$-measurable kernel in
\eqref{eq:restarted-concatenation} with $\nu(\omega)\in\mathcal P_{t,X_t(\omega)}$ almost surely.
\end{enumerate}
Time homogeneity means $\mathcal P_{s,x}=\{\mathbb P\circ\Theta_s^{-1}:
\mathbb P\in\mathcal P_x\}$, where $(\Theta_s\omega)(r)=\omega((r-s)^+)$.
\end{definition}

We now identify an uncertainty structure $\mathcal R^{\mathcal T}$ of $\mathcal P(G)$ that gives a stochastic representation of the dynamic sublinear valuation $\mathcal T$.
For each $(s,x)\in[0,\infty)\times\widehat D$, let $\mathcal R^{\mathcal T}_{s,x}$ consist of all laws $\mathbb P\in\mathcal M$ satisfying $\mathbb P(X_r=x\text{ for every }0\le r\le s)=1$ under which
\begin{equation}\label{eq:recovered-structure}
\bigl((\mathcal T_{R-t}f)(X_t)\mathbf1_{\{t<\zeta\}}\bigr)_{s\le t\le R}
\quad\text{is a supermartingale}
\end{equation}
for every $R\ge s$ and every $f\in\operatorname{USC}_b(D)$.
The following proposition provides a stochastic representation of the dynamic sublinear valuation $\mathcal T$.

\begin{proposition}\label{prop:representation}
Let $\mathcal T$ satisfy Assumption~\ref{ass:local-specification}, and let
$G$ be its upper generating function in \eqref{eq:chosen-upper-generator}.
Suppose that there exist a proper function $\Xi\in C^2(D)$ and a constant
$C_\Xi\ge0$ such that
\begin{equation}\label{eq:preliminary-lyapunov}
 \Xi\ge1,\qquad G[\Xi]\le C_\Xi\Xi\quad\text{on }D.
\end{equation}
Then the following hold.
\begin{enumerate}[resultparts]
\item\label{item:structure-stability}
$\mathcal R^{\mathcal T}$ is a time-homogeneous stable uncertainty structure.
\item\label{item:structure-representation}
For every $(s,x)\in[0,\infty)\times\widehat D$,
$\mathcal R^{\mathcal T}_{s,x}\subseteq\mathcal P_{s,x}(G)$.
Moreover, the uncertainty structure $\mathcal R^{\mathcal T}$
\emph{represents} the valuation $\mathcal T$ in the sense that,
for every $t\ge0$, $x\in D$ and $f\in\operatorname{USC}_b(D)$,
\begin{equation}\label{eq:valuation-representation}
 \mathcal T_t f(x)=\max_{\mathbb P\in\mathcal R_x^{\mathcal T}}\mathbb E^{\mathbb P}[f(X_t)].
\end{equation}
\end{enumerate}
\end{proposition}

\section{Weighted extensions and local estimates}
\label{sec:holder-estimate}

This section collects the technical arguments used in Sections~\ref{sec:long-term-decomposition}--\ref{sec:pricing-applications}.
Let $w\colon D\to(0,\infty)$ be continuous. For $f\colon D\to\mathbb R$, write $\|f\|_w:=\sup_{x\in D}|f(x)|/w(x)$ and define
\begin{equation}\label{eq:weighted-spaces}
\begin{aligned}
\operatorname{USC}_w(D)
  &:= \{f\in\operatorname{USC}(D): \|f\|_w<\infty\},\quad C_w(D)
  := \{f\in C(D): \|f\|_w<\infty\},
\\
\operatorname{USC}_{w,0}(D)
  &:= \{f\in\operatorname{USC}_w(D): \frac{f}{w}\in C_0(D)\},\quad
C_{w,0}(D)
  := \{f\in C_w(D): \frac{f}{w}\in C_0(D)\}.
\end{aligned}
\end{equation}

For the long-term analysis, we strengthen \eqref{eq:preliminary-lyapunov} by imposing local uniform ellipticity and the two Lyapunov inequalities.
For related Lyapunov conditions in the linear setting, see \citet{pinsky1995positive}.
Note also that \eqref{eq:geometric-lyapunov} below implies \eqref{eq:preliminary-lyapunov} with \(\Xi=V\) and \(C_\Xi=C\).

\begin{assumption}\label{ass:long-term}\label{ass:lyapunov-gap}
Let $\mathcal T$ satisfy Assumption~\ref{ass:local-specification}, and let $G$ be its upper generating function from Proposition~\ref{prop:upper-generating-function}. Assume the following.
\begin{enumerate}[label=(\roman*)]
\item\label{ass:local-specification-local-ellipticity} For each compact $K\Subset D$ there is $\nu_K>0$ such that
$a\ge\nu_K I_d$ for all $x\in K$ and $(c,b,a)\in\mathfrak A_G(x)$.
\item\label{ass:lyapunov} There are a proper $V\in C^2(D)$ with $V\ge1$, a nonempty
compact set $K_V\Subset D$, constants $C\ge0$ and $\alpha>\beta\ge0$,
and a nonzero $\psi\in C_b^\infty(D)$ with $0\le\psi\le1$ such that
\begin{equation}\label{eq:geometric-lyapunov}
G[V]\le C\mathbf1_{K_V}-\alpha V\quad\text{on }D,
\end{equation}
and
\begin{equation}\label{eq:lower-lyapunov-test}
G[-\psi]\le\beta\psi\quad\text{on }D.
\end{equation}
\end{enumerate}
\end{assumption}

\subsection{Extension to weighted payoffs}
\label{subsec:weighted-extension}

In Definition~\ref{def:valuation}, we restricted dynamic sublinear valuations to bounded payoffs.
Using the stochastic representation in Proposition~\ref{prop:representation}, we now extend their domain to $\operatorname{USC}_{V^\theta}(D)$ for each $\theta\in(0,1)$.
The following lemma provides the technical estimates needed for this extension.

\begin{lemma}\label{lem:lyapunov-moments}
Assume \eqref{eq:geometric-lyapunov}. Fix $0<\eta\le1$, $x\in D$, and
$\mathbb P\in\mathcal P_x(G)$.
\begin{enumerate}[resultparts]
\item\label{itm:lyapunov-integral}
For every $t\ge0$,
\begin{equation}\label{eq:integral-estimate-Veta}
 \mathbb E^{\mathbb P}[V(X_t)^\eta\mathbf1_{\{t<\zeta\}}]
 \le e^{-\eta\alpha t}V(x)^\eta
 +\eta C\int_0^t e^{-\eta\alpha(t-s)}
 \mathbb P(X_s\in K_V,\ s<\zeta)\,ds .
\end{equation}
\item\label{itm:lyapunov-moment}
In particular, for every $t\ge0$,
\begin{equation}\label{eq:weight-moments}
 \mathbb E^{\mathbb P}[V(X_t)^\eta\mathbf1_{\{t<\zeta\}}]
 \le e^{-\eta\alpha t}V(x)^\eta+\frac C\alpha(1-e^{-\eta\alpha t})
 \le e^{\eta Ct}V(x)^\eta .
\end{equation}
\end{enumerate}
\end{lemma}

\begin{proof}
To prove part~\ref{itm:lyapunov-integral}, fix $\xi=(c,b,a)\in\mathfrak A_G(x)$.
Differentiation gives
\[
 \frac{L^\xi V^\eta}{V^\eta}
 =\eta\frac{L^\xi V}{V}+(1-\eta)c
 -\frac{\eta(1-\eta)}2
 \langle a\nabla\log V,\nabla\log V\rangle .
\]
Since $c\le0$ and $a\ge0$, \eqref{eq:support-representation} and
\eqref{eq:geometric-lyapunov} yield
$G[V^\eta]\le\eta V^{\eta-1}G[V]\le\eta C\mathbf1_{K_V}-\eta\alpha V^\eta$.
Using \eqref{eq:generic-killing-compensator}--\eqref{eq:generic-live-characteristics},
apply It\^o's formula and the product rule to
$e^{\eta\alpha s}V^\eta(X_s)\mathbf1_{\{s<\zeta\}}$ up to $t\wedge\tau_n$.
The stopped local martingale is bounded on $[0,t]$ by the local boundedness
in Lemma~\ref{lem:support-correspondence-properties}.
Taking expectations, we obtain \eqref{eq:integral-estimate-Veta}
by Fatou's lemma as $n\to\infty$.
For part~\ref{itm:lyapunov-moment}, bounding the probability in
\eqref{eq:integral-estimate-Veta} by one gives the first inequality in
\eqref{eq:weight-moments}. For the second, use $V\ge1$ and
$1-e^{-\eta\alpha t}\le\eta\alpha t$ to bound the middle term by
$(1+\eta Ct)V(x)^\eta\le e^{\eta Ct}V(x)^\eta$.
\end{proof}

Fix $\theta\in(0,1)$ and $g\in\operatorname{USC}_{V^\theta}(D)$.
For $m>0$, put $g^{(m)}=(-m)\vee(g\wedge m)$ and $p=1/\theta$. Since $|g-g^{(m)}|\le m^{1-p}|g|^p$, \eqref{eq:weight-moments}
with $\eta=1$ yields
\begin{equation}\label{eq:weighted-truncation}
 \sup_{\mathbb P\in\mathcal P_x(G)}\sup_{0\le t\le T}
 \mathbb E^{\mathbb P}|g(X_t)-g^{(m)}(X_t)|
 \le e^{CT}V(x)\|g-g^{(m)}\|_V
 \le e^{CT}V(x)m^{1-p}\|g\|_{V^\theta}^p .
\end{equation}
In the following proposition, we use the estimates in Lemma~\ref{lem:lyapunov-moments} to pass to the limit as $m\to\infty$ in the stochastic representation of $\mathcal T_t g^{(m)}$.

\begin{proposition}\label{prop:weighted-extension}
Suppose that Assumption~\ref{ass:long-term} holds and fix $\theta\in(0,1)$.
Then the stochastic representation \eqref{eq:valuation-representation} extends each $\mathcal T_t$ to a map from $\operatorname{USC}_{V^\theta}(D)$ into itself.
Moreover, the extended family $(\mathcal T_t)_{t\ge0}$ has the following properties.
\begin{enumerate}[resultparts]
\item\label{itm:weighted-truncation-attainment}
For $g\in\operatorname{USC}_{V^\theta}(D)$, the map
$(u,s,x,\mathbb P)\mapsto\mathbb E^{\mathbb P}[g(X_{s+u})]$
is upper semicontinuous on the set of $u,s\ge0$, $x\in D$ and
$\mathbb P\in\mathcal R^{\mathcal T}_{s,x}$.
The maximum in \eqref{eq:valuation-representation} is attained for $g$,
and $\mathcal T_tg^{(m)}(x)\to\mathcal T_tg(x)$ locally uniformly in $(t,x)$.
\item\label{itm:weighted-axioms} The extension satisfies $\mathcal T_0=I$, \ref{V1}, \ref{V3}--\ref{V5} and, for $f,g\in\operatorname{USC}_{V^\theta}(D)$,
\begin{equation}\label{eq:weighted-extension-growth}
 \|\mathcal T_t f-\mathcal T_t g\|_{V^\eta}
 \le e^{\eta Ct}\|f-g\|_{V^\eta},\qquad \eta\in\{\theta,1\}.
\end{equation}
\item\label{itm:extended-orbit}
The fibers in \eqref{eq:recovered-structure} are unchanged if the tests
range over $\operatorname{USC}_{V^\theta}(D)$.
For $x\in D$, $R>0$ and $f\in\operatorname{USC}_{V^\theta}(D)$,
the process in \eqref{eq:recovered-structure} is a martingale on $[0,R]$
under every $\mathbb P\in\mathcal R_x^{\mathcal T}$ attaining the maximum
in \eqref{eq:valuation-representation} for $\mathcal T_R f(x)$.
\end{enumerate}
\end{proposition}
\begin{proof}
For $g\in\operatorname{USC}_{V^\theta}(D)$, first define $\mathcal T_tg$ by replacing the maximum in \eqref{eq:valuation-representation} with a supremum.
Finiteness and \eqref{eq:weighted-extension-growth} follow from
\eqref{eq:weight-moments} by comparing expectations under the same law.
For part~\ref{itm:weighted-truncation-attainment}, take $0\le\chi_m\le1$ in
$C_c(D)$ equal to one on $\{V\le m\}$. Then $\chi_m g$, extended by zero
at $\Delta$, is bounded and upper semicontinuous on $\widehat D$.
For any $s\ge0$, $x\in D$ and $\mathbb P\in\mathcal P_{s,x}(G)$,
continuity of the compensator in \eqref{eq:generic-killing-compensator} gives
\begin{equation}\label{eq:no-fixed-time-killing}
 \mathbb P(\zeta=t)=0\qquad(t\ge0).
\end{equation}
Since $X$ is continuous except possibly at $\zeta$,
Proposition~\ref{prop:representation}\ref{item:structure-representation}
implies that $X$ is almost surely continuous at $s+u$ under every
$\mathbb P\in\mathcal R^{\mathcal T}_{s,x}$. Joint continuity of evaluation
in time and path at such points in the Skorokhod topology and the Portmanteau
theorem give the asserted upper semicontinuity for $\chi_m g$.
Since $\|(1-\chi_m)g\|_V\le m^{\theta-1}\|g\|_{V^\theta}$,
time homogeneity and \eqref{eq:weight-moments} give locally uniform
convergence of the expectations to those of $g$, uniformly over the indicated laws.
Thus upper semicontinuity passes to $g$. Compactness gives attainment,
and \eqref{eq:weighted-truncation} gives locally uniform convergence of
$\mathcal T_tg^{(m)}$ to $\mathcal T_tg$, hence \ref{V4}.

The identity at zero and \ref{V1} are immediate. For $g_n\downarrow g$,
the closed sets of $\mathbb P\in\mathcal R_x^{\mathcal T}$ with $\mathbb E^{\mathbb P}[g_n(X_t)]\ge
\lim_k\mathcal T_tg_k(x)$ are nested and nonempty. Compactness gives a law in their intersection
\citep[cf.][proof of Theorem~10.1.10(ii)]{zhang2017backward}.
Since $|g_n|\le |g_1|+|g|$, dominated convergence under this law gives \ref{V3}.

By \eqref{eq:weighted-extension-growth} with $\eta=1$, replacing $g$ by $g^{(m)}$ on either
side of \ref{V5} changes its value at $x$ by at most
$e^{C(s+t)}V(x)\|g-g^{(m)}\|_V\to0$. Similarly, for $\mathbb P\in\mathcal R_{s,x}^{\mathcal T}$,
$x\in D$, the $L^1(\mathbb P)$ error in \eqref{eq:recovered-structure}
is at most $e^{C(R-s)}V(x)\|g-g^{(m)}\|_V$ by \eqref{eq:weighted-extension-growth} with $\eta=1$, time homogeneity and
\eqref{eq:weight-moments}. The supermartingale inequalities thus pass to the
limit. The converse follows by restriction, and absorption handles $x=\Delta$.
Finally, under any maximizing law in part~\ref{itm:extended-orbit}, the
supermartingale in \eqref{eq:recovered-structure} has the same expectation
$\mathcal T_R f(x)$ at times $0$ and $R$. Its expectation is therefore
constant on $[0,R]$, so each conditional supermartingale inequality is an equality.
\end{proof}

\subsection{Semigroup regularity}
\label{subsec:semigroup-regularity}

Throughout this subsection, assume that $G$ satisfies \ref{G1}--\ref{G3}
and \eqref{eq:preliminary-lyapunov} and that $\mathfrak A_G$ satisfies
Assumption~\ref{ass:long-term}\ref{ass:local-specification-local-ellipticity}.
We first derive a lower bound on the expected time spent in a Borel set before exit or killing.
Using this bound and the martingale property in Proposition~\ref{prop:weighted-extension}\ref{itm:extended-orbit},
we prove local H\"older continuity of valuation orbits at positive times and the $C_b$-Feller property of $\mathcal T$.

For the occupation estimate, fix $(t_0,x_0)\in(0,\infty)\times D$ and, for each $r>0$, define
\begin{equation}\label{eq:occupation-cylinders}
\begin{aligned}
Q_r(t_0,x_0)&:=(t_0-r^2,t_0]\times B_r(x_0),\\
A_r(t_0,x_0)&:=(t_0-8r^2,t_0-5r^2)\times B_r(x_0),
\end{aligned}
\end{equation}
where $B_r(x_0)$ denotes the open Euclidean ball of radius $r$
centered at $x_0$. For a Borel set $\Gamma\subset\mathbb R^{1+d}$,
write $|\Gamma|$ for its space-time Lebesgue measure.
Fix $R>0$ such that $\overline{Q_{4R}(t_0,x_0)}\subset(0,\infty)\times D$,
and let $\nu:=\nu_{\overline{B_{4R}(x_0)}}>0$ be the constant given
by local uniform ellipticity. By local boundedness of $\mathfrak A_G$,
we may choose finite constants $\Lambda\ge\nu$ and $M_b,k\ge0$ such that
\begin{equation}\label{eq:holder-coefficient-bounds}
\nu I_d\le a\le\Lambda I_d,\qquad |b|\le M_b,\qquad -k\le c\le0
\end{equation}
for every $x\in\overline{B_{4R}(x_0)}$ and every
$(c,b,a)\in\mathfrak A_G(x)$. Thus \eqref{eq:holder-coefficient-bounds}
holds on $\overline{B_{4r}(x_0)}$ with the same constants for all
$0<r\le R$.

\begin{proposition}\label{prop:holder-occupation-killing}
There exists $p\in(0,1)$, depending only on $d,\nu,\Lambda,M_bR$,
such that for every $0<r\le R$, every Borel set
$\Gamma\subset A_r(t_0,x_0)$ with $|\Gamma|\ge|A_r(t_0,x_0)|/2$,
every $(t,x)\in Q_r(t_0,x_0)$ and every $\mathbb P\in\mathcal P_x(G)$,
\[
 \mathbb E^{\mathbb P}\int_0^\rho
 \mathbf1_\Gamma(t-s,X_s)\,ds\ge 8r^2(p-8kr^2),
\]
where $\rho:=8r^2\wedge\inf\{s\ge0:X_s\notin B_{2r}(x_0)\}$.
\end{proposition}

\begin{proof}
Fix $r,\Gamma,(t,x)$ and $\mathbb P$ as in the statement.
By \eqref{eq:generic-killing-compensator} and
\eqref{eq:holder-coefficient-bounds}, the compensator of $N^\zeta$
stopped at $\rho$ is bounded by $8kr^2$. Hence
\begin{equation}\label{eq:holder-killing-error}
 \mathbb P(\zeta\le\rho)
 =\mathbb E^{\mathbb P}\int_0^\rho(-c_s)\mathbf1_{\{s<\zeta\}}\,ds
 \le8kr^2.
\end{equation}

Write $B_1=B_1(0)$ and move the center from $x$ to $x_0$ during the
first unit of rescaled time. For $0\le s\le2$, set
\begin{equation}\label{eq:occupation-centered-process}
 m_s=x_0+(1-s)^+(x-x_0),\quad
 Y_s=\frac{X^\rho_{4r^2s}-m_s}{r},\quad
 \tau=\frac{\rho}{4r^2}\wedge\inf\{s\in[0,2]:|Y_s|\ge1\}.
\end{equation}
Then $Y_0=0$ and $B_r(m_s)\subset B_{2r}(x_0)$.
In particular, if $\tau<2$ and $|Y_\tau|<1$, then $\rho=\zeta$.
For almost every $s<\tau$, the drift and covariance densities of $Y$ are
$4r b_{4r^2s}+r^{-1}(x-x_0)\mathbf1_{\{s<1\}}$ and $4a_{4r^2s}$ by
\eqref{eq:generic-live-characteristics}.
By \eqref{eq:holder-coefficient-bounds}, the drift has norm at most
$K:=4M_bR+1$ and the covariance density lies between $4\nu I_d$ and $4\Lambda I_d$.

By \eqref{eq:occupation-cylinders}, the set
\[
 F:=\{(s,y):(t-4r^2s,x_0+ry)\in\Gamma\}
\]
lies in $(1,2)\times B_1$ and has measure
$|F|=|\Gamma|/(4r^{d+2})\ge3|B_1|/8$.
Choose a compact $H\subset F$ with $|H|\ge3|B_1|/16$ and
$f_j\in C_c^\infty((1,2)\times B_1)$ such that
$\mathbf1_H\le f_j\le1$ and $f_j\to\mathbf1_H$ pointwise.
Extend each $f_j$ by zero and set $\delta=\min\{1/2,2\nu,(2\Lambda)^{-1}\}$.
For each $j$, let $u_j$ solve
\begin{equation}\label{eq:occupation-bellman}
 \partial_s u_j+
 \inf_{\substack{\delta I_d\le A\le\delta^{-1}I_d\\ |b|\le K}}
 \bigl\{\operatorname{tr}(A D^2u_j)+b\cdot\nabla u_j\bigr\}=-f_j
 \quad\text{in }(0,2)\times B_1
\end{equation}
with zero lateral and terminal data.
By \citet[proof of Theorem~3.1, equations (3.2)--(3.4) in the arXiv version]{Krylov2012Estimates},
each $u_j$ is continuous up to the boundary and $C^{1,2}$ in the interior, and
\[
 \int_{(1,2)\times B_1} f_j^\gamma\,ds\,dy\le N u_j(0,0)^\gamma
\]
for $\gamma>0$ and $N<\infty$ depending only on $d,\delta,K$.
Hence $u_j(0,0)\ge c_*:=(3|B_1|/(16N))^{1/\gamma}>0$ for every $j$.
Comparison with $0$ and $2-s$ gives $0\le u_j\le2-s$.

Up to $\tau$, the pair consisting of half the covariance density of $Y$
and its drift is admissible in \eqref{eq:occupation-bellman}.
Apply It\^o's formula to $u_j(s+\varepsilon,Y_s)$ up to
$\tau_\varepsilon:=\tau\wedge(2-2\varepsilon)\wedge
\inf\{s\in[0,2]:|Y_s|\ge1-\varepsilon\}$.
Taking expectations and passing to the limit as $\varepsilon\downarrow0$
by bounded convergence gives
\[
 \mathbb E^{\mathbb P}\int_0^\tau f_j(s,Y_s)\,ds
 \ge u_j(0,0)-\mathbb E^{\mathbb P}u_j(\tau,Y_\tau)
 \ge c_*-2\mathbb P(\zeta\le\rho).
\]
The last inequality uses the boundary data and \eqref{eq:occupation-centered-process}.
Let $j\to\infty$ by dominated convergence. Since $H\subset F$ and
$m_s=x_0$ for $s\ge1$, we obtain
\[
 \mathbb E^{\mathbb P}\int_0^\rho\mathbf1_\Gamma(t-v,X_v)\,dv
 \ge4r^2\mathbb E^{\mathbb P}\int_0^\tau\mathbf1_H(s,Y_s)\,ds
 \ge4r^2\bigl(c_*-2\mathbb P(\zeta\le\rho)\bigr).
\]
The claim follows from \eqref{eq:holder-killing-error} with $p=\min\{1/2,c_*/2\}$.
\end{proof}

We next use Proposition~\ref{prop:holder-occupation-killing} to bound the
oscillation of $u$ on the cylinders in \eqref{eq:occupation-cylinders}
under the following martingale condition.

\begin{lemma}\label{lem:holder-oscillation}
Let $u:[0,\infty)\times D\to\mathbb R$ be jointly Borel and suppose
$f:=u(0,\cdot)$ is bounded. Assume that for every $t>0$ and $x\in D$ there
exists $\mathbb P^{t,x}\in\mathcal P_x(G)$ under which
\begin{equation}\label{eq:oscillation-orbit-martingale}
Y_s:=u(t-s,X_s)\mathbf1_{\{s<\zeta\}},\qquad 0\le s\le t,
\end{equation}
is a bounded martingale.
Fix $(t_0,x_0)$ and $R>0$ with
$\overline{Q_{4R}(t_0,x_0)}\subset(0,\infty)\times D$.
Write $\overline u_r=\sup_{Q_r(t_0,x_0)}u$, $\underline u_r=\inf_{Q_r(t_0,x_0)}u$,
$\omega(r)=\overline u_r-\underline u_r$, and
$L=\sup_{Q_{4R}(t_0,x_0)}|u|$.
With $k$ as in \eqref{eq:holder-coefficient-bounds} and $p$ as in
Proposition~\ref{prop:holder-occupation-killing},
\begin{equation}\label{eq:holder-oscillation-decay}
\omega(r)\le\vartheta\omega(4r)+NkLr^2,\qquad
\vartheta:=\frac{1-p}{1-p/2}<1,\quad N:=\frac{24}{1-p/2},
\qquad 0<r\le R .
\end{equation}
\end{lemma}

\begin{proof}
Taking expectations in \eqref{eq:oscillation-orbit-martingale} gives
\begin{equation}\label{eq:orbit-terminal-expectation}
 u(t,x)=\mathbb E^{\mathbb P^{t,x}}
 [f(X_t)\mathbf1_{\{t<\zeta\}}],
\end{equation}
so $|u|\le\|f\|_\infty$.
Fix $0<r\le R$ and set $\mu=(\overline u_r+\underline u_r)/2$.
Since replacing $u$ by $-u$ preserves $L$ and $\omega$, we may assume
that $\Gamma:=A_r(t_0,x_0)\cap\{u\le\mu\}$ satisfies
$|\Gamma|\ge|A_r(t_0,x_0)|/2$.

Fix $(t,x)\in Q_r(t_0,x_0)$ and write $\mathbb P=\mathbb P^{t,x}$.
With $h=8r^2<t$ and $\rho$ from Proposition~\ref{prop:holder-occupation-killing},
put $\rho_n=h2^{-n}\lceil 2^n\rho/h\rceil\downarrow\rho$.
Since the martingale in \eqref{eq:oscillation-orbit-martingale} need not
be right-continuous, we sample it at the finite-valued stopping times
$s\wedge\rho_n$.
Integrating over $s\in[0,h]$ and applying Fubini's theorem gives
\[
 hu(t,x)
 =\int_0^h\mathbb E^{\mathbb P}[Y_{s\wedge\rho_n}]\,ds
 =\mathbb E^{\mathbb P}\left[
 \int_0^{\rho_n}Y_s\,ds+(h-\rho_n)Y_{\rho_n}\right].
\]
On $\{\rho<\zeta\}$, we have $X_\rho\in\overline{B_{2r}(x_0)}$,
so continuity before killing and $\rho_n\le h$ give
$(t-\rho_n,X_{\rho_n})\in Q_{4r}(t_0,x_0)$ for all sufficiently large $n$.
On $\{\zeta\le\rho\}$, $Y_{\rho_n}=0$ for every $n$.
Thus dominated convergence for the integral and the reverse Fatou
inequality for the bounded terminal term yield
\[
\begin{aligned}
 hu(t,x)
 &\le\mathbb E^{\mathbb P}\left[
 \int_0^\rho Y_s\,ds
 +(h-\rho)\overline u_{4r}\mathbf1_{\{\rho<\zeta\}}\right]\\
 &\le h\overline u_{4r}
 -(\overline u_{4r}-\mu)\mathbb E^{\mathbb P}
 \int_0^\rho\mathbf1_\Gamma(t-s,X_s)\,ds
 +hL\mathbb P(\zeta\le\rho).
\end{aligned}
\]
By Proposition~\ref{prop:holder-occupation-killing},
\eqref{eq:holder-killing-error} and $0\le\overline u_{4r}-\mu\le2L$,
\[
 u(t,x)\le(1-p)\overline u_{4r}+p\mu+24kLr^2.
\]
Taking the supremum over $Q_r(t_0,x_0)$ and using
$\underline u_r\ge\underline u_{4r}$ gives
\eqref{eq:holder-oscillation-decay}.
\end{proof}

The following proposition uses Lemma~\ref{lem:holder-oscillation} to derive a local H\"older estimate for $u$ at positive times. 
It also establishes joint continuity of $u$ up to time zero when $f=u(0,\cdot)\in C_b(D)$.

\begin{proposition}\label{prop:orbit-regularity}
Let $G,u,f$ satisfy the hypotheses of Lemma~\ref{lem:holder-oscillation}.
\begin{enumerate}[resultparts]
\item\label{part:orbit-regularity-i} For each compact $K\Subset D$ and $0<\varepsilon<T<\infty$,
there are $\gamma_{\mathrm H}\in(0,1)$ and $N_{K,\varepsilon,T}<\infty$
such that
\begin{equation}\label{eq:local-holder-estimate}
|u(t,x)-u(s,y)|\le N_{K,\varepsilon,T}\|f\|_\infty
\bigl(|x-y|^{\gamma_{\mathrm H}}+|t-s|^{\gamma_{\mathrm H}/2}\bigr)
\end{equation}
for $x,y\in K$ and $s,t\in[\varepsilon,T]$.
\item\label{part:orbit-regularity-ii} If $f\in C_b(D)$, then $u$ is jointly continuous on
$[0,\infty)\times D$ and $u(h,\cdot)\to f$ locally uniformly as
$h\downarrow0$.
\end{enumerate}
\end{proposition}

\begin{proof}
For part~\ref{part:orbit-regularity-i}, choose $R>0$ with
$16R^2<\varepsilon$ and a compact set $K'\Subset D$ containing
$\overline B_{4R}(x)$ for every $x\in K$.
Put $L_*=\sup_{[0,T]\times K'}|u|$.
Since the bounds in \eqref{eq:holder-coefficient-bounds} hold
uniformly on $K'$, the constants in Lemma~\ref{lem:holder-oscillation}
can be chosen uniformly over centers in $[\varepsilon,T]\times K$.

Choose $\gamma_{\mathrm H}\in(0,1)$ such that
$4^{\gamma_{\mathrm H}}\vartheta<1$.
Dividing \eqref{eq:holder-oscillation-decay} by
$r^{\gamma_{\mathrm H}}$ and iterating until the radius exceeds
$R$, we obtain
\[
 \omega(r)\le CL_*r^{\gamma_{\mathrm H}},
 \qquad 0<r\le R,
\]
uniformly over these centers, since $\omega(4R)\le2L_*$.
For $d_0:=|x-y|+|t-s|^{1/2}$ with $0<2d_0\le R$,
apply this estimate to $Q_{2d_0}(\max\{s,t\},x)$.
For $2d_0>R$, use $|u|\le L_*$.
This proves \eqref{eq:local-holder-estimate} with $L_*$
in place of $\|f\|_\infty$, hence also as stated by
\eqref{eq:orbit-terminal-expectation}.

For part~\ref{part:orbit-regularity-ii}, fix $f\in C_b(D)$, $x\in D$
and $\varepsilon>0$. Choose $r>0$ so that $B_r(x)\Subset D$ and
$|f(z)-f(x)|\le\varepsilon$ on $B_r(x)$.
Take $0\le\chi\le1$ in $C_c^\infty(B_r(x))$ with $\chi=1$ on $B_{r/2}(x)$,
and set $\tau=\inf\{s\ge0:X_s\notin B_r(x)\}$.
For $y\in B_{r/2}(x)$ and $\mathbb P\in\mathcal P_y(G)$, It\^o's formula
and \eqref{eq:generic-killing-compensator}--\eqref{eq:generic-live-characteristics} give
\[
 \mathbb P(\tau>t)
 \ge \mathbb E^{\mathbb P}\!\left[\chi(X_{t\wedge\tau})
                 \mathbf1_{\{t\wedge\tau<\zeta\}}\right]
 =1+\mathbb E^{\mathbb P}\!\int_0^{t\wedge\tau}L^{\xi_s}\chi(X_s)\,ds
 \ge 1-Ct,
\]
where $C$ is independent of $y$ and $\mathbb P$ by
Lemma~\ref{lem:support-correspondence-properties}.
Applying this bound to $\mathbb P^{t,y}$ in \eqref{eq:orbit-terminal-expectation}
gives $|u(t,y)-f(x)|\le\varepsilon+2\|f\|_\infty Ct$.
Thus $u(t,y)\to f(x)$ as $(t,y)\to(0,x)$.
Together with part~\ref{part:orbit-regularity-i}, this proves
joint continuity and hence locally uniform convergence at time zero.
\end{proof}

We now apply Proposition~\ref{prop:orbit-regularity} to the valuation orbits.

\begin{corollary}\label{cor:semigroup-regularity}
Suppose that Assumptions~\ref{ass:local-specification} and~\ref{ass:long-term} hold.
\begin{enumerate}[resultparts]
\item\label{part:regularity-holder}
For every compact $K\Subset D$ and every $0<\varepsilon<T<\infty$,
there exist $\gamma_{\mathrm H}\in(0,1)$ and $N_{K,\varepsilon,T}<\infty$
such that
\begin{equation}\label{eq:bounded-local-holder}
|\mathcal T_t f(x)-\mathcal T_s f(y)|
\le N_{K,\varepsilon,T}\|f\|_\infty
\bigl(|x-y|^{\gamma_{\mathrm H}}+|t-s|^{\gamma_{\mathrm H}/2}\bigr)
\end{equation}
for all $f\in\operatorname{USC}_b(D)$, $x,y\in K$, and
$s,t\in[\varepsilon,T]$. In particular, $\mathcal T_t$ maps
$\operatorname{USC}_b(D)$ into $C_b(D)$ for every $t>0$.
\item\label{part:regularity-feller}
The semigroup $\mathcal T$ is $C_b$-Feller. For each $f\in C_b(D)$,
the map $(t,x)\mapsto\mathcal T_t f(x)$ is jointly continuous on
$[0,\infty)\times D$, and $\mathcal T_t f\to f$ locally uniformly on
$D$ as $t\downarrow0$.
\item\label{part:regularity-weighted}
For each $\theta\in(0,1)$ and $f\in\operatorname{USC}_{V^\theta}(D)$,
\begin{equation}\label{eq:weighted-local-holder}
|\mathcal T_t f(x)-\mathcal T_s f(y)|
\le N'_{K,\varepsilon,T}\|f\|_{V^\theta}
\bigl(|x-y|^{\gamma_{\mathrm H}}+|t-s|^{\gamma_{\mathrm H}/2}\bigr)
\end{equation}
on the same sets as in \eqref{eq:bounded-local-holder}, with the same
exponent and a constant independent of $f$. For $f\in C_{V^\theta}(D)$
the orbit is jointly continuous on $[0,\infty)\times D$.
\end{enumerate}
\end{corollary}

\begin{proof}
By Proposition~\ref{prop:upper-generating-function} and \eqref{eq:geometric-lyapunov},
the upper generating function $G$ of $\mathcal T$ satisfies \ref{G1}--\ref{G3}
and \eqref{eq:preliminary-lyapunov} with $\Xi=V$ and $C_\Xi=C$.
Assumption~\ref{ass:long-term}\ref{ass:local-specification-local-ellipticity}
gives the required local uniform ellipticity.
For $f\in\operatorname{USC}_b(D)$, put $u(s,y)=\mathcal T_s f(y)$.
By \ref{V2} and \ref{V4}, $|u|\le\|f\|_\infty$ and $u$ is jointly upper
semicontinuous, hence jointly Borel.

For each $t>0$ and $x\in D$, choose $\mathbb P^{t,x}\in\mathcal R_x^{\mathcal T}$
attaining the maximum in \eqref{eq:valuation-representation}.
By Proposition~\ref{prop:representation}\ref{item:structure-representation},
$\mathbb P^{t,x}\in\mathcal P_x(G)$.
By Proposition~\ref{prop:weighted-extension}\ref{itm:extended-orbit} with $R=t$,
$Y$ in \eqref{eq:oscillation-orbit-martingale} is a bounded martingale under
$\mathbb P^{t,x}$. Proposition~\ref{prop:orbit-regularity} now gives
\ref{part:regularity-holder} and \ref{part:regularity-feller}.

For part~\ref{part:regularity-weighted}, fix $\theta\in(0,1)$ and
$f\in\operatorname{USC}_{V^\theta}(D)$. Put $f_m=(-m)\vee(f\wedge m)$.
By \eqref{eq:valuation-representation} and \eqref{eq:weight-moments},
\[
 \sup_{(t,x)\in[0,T]\times K'}|\mathcal T_t f_m(x)|
 \le e^{\theta CT}\|f\|_{V^\theta}\sup_{K'}V^\theta,
\]
where $K'$ is as in the proof of Proposition~\ref{prop:orbit-regularity}\ref{part:orbit-regularity-i}.
There we proved \eqref{eq:local-holder-estimate} with the supremum on
the left in place of $\|f_m\|_\infty$. In particular, we may take
$N'_{K,\varepsilon,T}=N_{K,\varepsilon,T}e^{\theta CT}\sup_{K'}V^\theta$
independently of $m$. By \eqref{eq:weighted-truncation},
$\mathcal T_t f_m(x)\to\mathcal T_t f(x)$ uniformly on $[0,T]\times K$.
This proves \eqref{eq:weighted-local-holder} and, by
\ref{part:regularity-feller} applied to $f_m$, joint continuity up to time
zero for $f\in C_{V^\theta}(D)$.
\end{proof}

We conclude the subsection with strong continuity in the weighted norm.

\begin{proposition}\label{prop:weighted-continuity}
Under Assumptions~\ref{ass:local-specification} and~\ref{ass:long-term},
fix $\theta\in(0,1)$.
\begin{enumerate}[resultparts]
\item\label{part:weighted-continuity-full}
Each $\mathcal T_t$ preserves $C_{V^\theta}(D)$ and satisfies
\eqref{eq:weighted-extension-growth} with $\eta=\theta$ on this space.
\item\label{part:weighted-continuity-vanishing}
The restriction to $C_{V^\theta,0}(D)$ is a strongly continuous semigroup.
For every $f$ in this space and $t\ge0$,
\begin{equation}\label{eq:original-weighted-strong-continuity}
\lim_{\substack{s\to t\\s\ge0}}
\|\mathcal T_s f-\mathcal T_t f\|_{V^\theta}=0.
\end{equation}
\end{enumerate}
\end{proposition}

\begin{proof}
Part~\ref{part:weighted-continuity-full} follows from
Corollary~\ref{cor:semigroup-regularity}\ref{part:regularity-weighted}
and \eqref{eq:weighted-extension-growth}.
For $g\in C_c(D)$, \ref{V2} and properness of $V^\theta$ give
$\mathcal T_tg\in C_{V^\theta,0}(D)$ and
$|\mathcal T_sg-\mathcal T_tg|/V^\theta\le2\|g\|_\infty/R$ on $\{V^\theta>R\}$.
On $\{V^\theta\le R\}$, Corollary~\ref{cor:semigroup-regularity}\ref{part:regularity-feller}
gives uniform convergence as $s\to t$. Letting $R\to\infty$ proves
continuity in $\|\cdot\|_{V^\theta}$ for $g$.
By \eqref{eq:weighted-spaces}, $C_{V^\theta,0}(D)$ is the closure of
$C_c(D)$ in this norm. Thus \eqref{eq:weighted-extension-growth}, uniformly
on finite time intervals, extends both assertions to $C_{V^\theta,0}(D)$.
\end{proof}

\section{A model-free Hansen--Scheinkman decomposition}
\label{sec:long-term-decomposition}

Recall that Definition~\ref{def:valuation} characterizes the dynamic sublinear valuation $\mathcal T$ axiomatically, without specifying an underlying stochastic model.
Under Assumptions~\ref{ass:local-specification} and~\ref{ass:long-term}, we establish a long-term decomposition for $\mathcal T$ analogous to that obtained by \citet{hansen2009long} in the linear setting.

Throughout this section, we fix a reference point $x_\circ\in D$ and write $C_{V^\theta}(D)_\pm:=\{f\in C_{V^\theta}(D):\pm f\ge0\}$.
The constants $C,\alpha,\beta$, the functions $V,\psi$, and the compact set $K_V$ are as in \eqref{eq:geometric-lyapunov}--\eqref{eq:lower-lyapunov-test}.

\subsection{Existence of positive and negative eigenpairs}
\label{subsec:critical-eigenpair}

In the linear setting studied by \citet{hansen2009long} and \citet{qin2017long}, changing the sign of an eigenfunction preserves its eigenvalue.
For a sublinear valuation, however, $\mathcal T_t(-g)$ need not equal $-\mathcal T_t g$.
We therefore seek a positive eigenpair $(\lambda_{\mathcal T},\phi_{\mathcal T})$ and a negative eigenpair $(\lambda_{\mathcal T}^-,\phi_{\mathcal T}^-)$ in $\mathbb R\times C_{V^\theta,0}(D)$ satisfying
\begin{equation}\label{eq:original-critical-eigenpair}
\begin{aligned}
 \phi_{\mathcal T}&>0, & \phi_{\mathcal T}(x_\circ)&=1, &
 \mathcal T_t\phi_{\mathcal T}&=e^{-\lambda_{\mathcal T}t}\phi_{\mathcal T},\\
 \phi_{\mathcal T}^-&<0, & \phi_{\mathcal T}^-(x_\circ)&=-1, &
 \mathcal T_t\phi_{\mathcal T}^-&=e^{-\lambda_{\mathcal T}^-t}\phi_{\mathcal T}^-,
\end{aligned}
\qquad t\ge0.
\end{equation}
For $\theta\in(0,1)$ and $g\in C_{V^\theta}(D)$, write $\underline{\mathcal T}_t g:=-\mathcal T_t(-g)$.
The second line of \eqref{eq:original-critical-eigenpair} holds if and only if
$(\lambda_{\mathcal T}^-,-\phi_{\mathcal T}^-)$ is a normalized positive eigenpair of $\underline{\mathcal T}$.
We can therefore carry out both constructions on the cone $C_{V^\theta}(D)_+$.

\begin{lemma}\label{lem:spectral-lyapunov-bounds}
Under Assumptions~\ref{ass:local-specification} and~\ref{ass:long-term},
the following bounds hold for every $t\ge0$.
\begin{enumerate}[resultparts]
\item\label{itm:spectral-test-lower-bound}
For $\psi$ and $\beta$ as in \eqref{eq:lower-lyapunov-test},
$\underline{\mathcal T}_t\psi\ge e^{-\beta t}\psi$.
\item\label{itm:spectral-weight-moment}
For $V$, $C$, and $\alpha$ as in \eqref{eq:geometric-lyapunov} and $\theta\in(0,1)$,
\begin{equation}\label{eq:spectral-weight-moment}
 0\le\underline{\mathcal T}_t V^\theta\le\mathcal T_t V^\theta
 \le e^{-\theta\alpha t}V^\theta+\frac C\alpha(1-e^{-\theta\alpha t}) .
\end{equation}
\end{enumerate}
\end{lemma}

\begin{proof}
Fix $x\in D$. By Proposition~\ref{prop:representation}\ref{item:structure-representation},
$\mathcal R_x^{\mathcal T}\subseteq\mathcal P_x(G)$.
For part~\ref{itm:spectral-test-lower-bound}, \eqref{eq:lower-lyapunov-test} gives
$L^\xi\psi(y)+\beta\psi(y)\ge0$ for every $y\in D$ and $\xi\in\mathfrak A_G(y)$.
By \eqref{eq:generic-killing-compensator}--\eqref{eq:generic-live-characteristics},
$e^{\beta t}\psi(X_t)\mathbf1_{\{t<\zeta\}}$ stopped at $\tau_n$ is a submartingale
under each $\mathbb P\in\mathcal R_x^{\mathcal T}$.
To remove the stops, note that the predictable process
$\mathbf1_{\{X_{r-}=\Delta\}}$ vanishes for $0<r<\zeta$.
Thus, for every $s\ge0$, $y\in D$ and $\mathbb P\in\mathcal P_{s,y}(G)$,
\eqref{eq:generic-killing-compensator} gives
\begin{equation}\label{eq:lifetime-properties}
 \mathbb P(X_{\zeta-}=\Delta,\,\zeta<\infty)
 =\mathbb E^{\mathbb P}\!\int_{(0,\infty)}
    \mathbf1_{\{X_{r-}=\Delta\}}\,dA_r^{\mathbb P}=0.
\end{equation}
Hence on $\{\zeta<\infty\}$ the path before $\zeta$ almost surely has
compact closure in $D$, so $\tau_n=\zeta$ eventually.
On $\{t<\zeta\}$ we have $\tau_n>t$ eventually by continuity.
Since $0\le\psi\le1$, we may now let $n\to\infty$ by bounded convergence.
Taking expectations and applying Proposition~\ref{prop:representation}\ref{item:structure-representation} to $-\psi$, we obtain
\[
\underline{\mathcal T}_t\psi(x)
=\inf_{\mathbb P\in\mathcal R_x^{\mathcal T}}
  \mathbb E^{\mathbb P}[\psi(X_t)\mathbf1_{\{t<\zeta\}}]
\ge e^{-\beta t}\psi(x).
\]

For part~\ref{itm:spectral-weight-moment}, Proposition~\ref{prop:weighted-extension}
allows us to apply \eqref{eq:valuation-representation} to $V^\theta$.
The first two inequalities follow from $V^\theta\ge0$ and \ref{V1}.
The last follows by taking the maximum over $\mathbb P\in\mathcal R_x^{\mathcal T}$ in the first
inequality in Lemma~\ref{lem:lyapunov-moments}\ref{itm:lyapunov-moment} with $\eta=\theta$.
\end{proof}

Let $\chi$ denote the Kuratowski measure of noncompactness in
$C_{V^\theta}(D)$. For a bounded set $S$, $\chi(S)$ is the infimum of
the numbers $d>0$ for which $S$ has a finite cover by sets of
$\|\cdot\|_{V^\theta}$-diameter at most $d$.

\begin{lemma}\label{lem:weighted-noncompactness}
Suppose that Assumptions~\ref{ass:local-specification} and~\ref{ass:long-term} hold.
For every bounded set $S\subset C_{V^\theta}(D)$, every $t>0$ and
$\mathcal U\in\{\mathcal T,\underline{\mathcal T}\}$,
\begin{equation}\label{eq:weighted-noncompactness}
\chi(\mathcal U_t S)
\le e^{-\theta\alpha t}\chi(S).
\end{equation}
\end{lemma}

\begin{proof}
Fix $d>\chi(S)$ and cover $S$ by finitely many subsets of
$\|\cdot\|_{V^\theta}$-diameter at most $d$. If $f,g$ belong to the
same subset, then $|f-g|\le dV^\theta$. We first consider $\mathcal U=\mathcal T$.
By \ref{V1} in Proposition~\ref{prop:weighted-extension},
$|\mathcal T_t f-\mathcal T_t g|\le d\,\mathcal T_t V^\theta$.
Thus Lemma~\ref{lem:spectral-lyapunov-bounds}\ref{itm:spectral-weight-moment} gives
\begin{equation}\label{eq:weighted-image-diameter}
\frac{|\mathcal T_t f(x)-\mathcal T_t g(x)|}{V(x)^\theta}
\le d\left(e^{-\theta\alpha t}
+\frac{C(1-e^{-\theta\alpha t})}{\alpha V(x)^\theta}\right).
\end{equation}
Given $\varepsilon>0$, choose $R$ sufficiently large that the
second term on the right of \eqref{eq:weighted-image-diameter}
is at most $\varepsilon$ whenever $V(x)^\theta>R$.
The set $\{V^\theta\le R\}$ is compact. 
By \eqref{eq:weighted-extension-growth}, the functions $\mathcal T_t f/V^\theta$, $f\in S$, are uniformly bounded.
By Corollary~\ref{cor:semigroup-regularity}\ref{part:regularity-weighted}, the functions $\mathcal T_t f$, $f\in S$,
are equicontinuous on $\{V^\theta\le R\}$. They are uniformly bounded there
by \eqref{eq:weighted-extension-growth}, so division by $V^\theta\ge1$
preserves equicontinuity on this compact set.
Arzel\`a--Ascoli gives a
finite refinement of each subset in the preceding cover such
that its image has diameter at most $\varepsilon$ on
$\{V^\theta\le R\}$. By \eqref{eq:weighted-image-diameter}, each
refined image has global $\|\cdot\|_{V^\theta}$-diameter at most
$de^{-\theta\alpha t}+\varepsilon$. Thus
\[
\chi(\mathcal T_t S)
\le de^{-\theta\alpha t}+\varepsilon.
\]
Letting $\varepsilon\downarrow0$ and then
$d\downarrow\chi(S)$ proves the bound for $\mathcal T_t$.
Since $\chi(-S)=\chi(S)$, applying this bound to $-S$ gives
$\chi(\underline{\mathcal T}_t S)=\chi(\mathcal T_t(-S))\le e^{-\theta\alpha t}\chi(S)$.
\end{proof}

We next show that, for every $t>0$, both $\mathcal T_t$ and $\underline{\mathcal T}_t$ map nonzero elements of $C_{V^\theta}(D)_+$ to strictly positive functions on $D$.

\begin{lemma}\label{lem:local-positivity}
Under Assumptions~\ref{ass:local-specification} and~\ref{ass:long-term},
for every $x\in D$, $t>0$ and nonempty open set $B\subset D$,
\[
 -\mathcal T_t(-\mathbf1_B)(x)
 =\inf_{\mathbb P\in\mathcal R_x^{\mathcal T}}
   \mathbb P(X_t\in B,\,t<\zeta)>0.
\]
In particular, $\mathcal T_tg\ge\underline{\mathcal T}_t g>0$ on $D$
for every $t>0$ and every nonzero $g\in C_{V^\theta}(D)_+$.
\end{lemma}

\begin{proof}
The equality follows from Proposition~\ref{prop:representation}\ref{item:structure-representation}
since $-\mathbf1_B\in\operatorname{USC}_b(D)$.
Fix $y\in B$ and let $\gamma_s=x+s(y-x)/t$ for $0\le s\le t$.
By convexity, choose $r>0$ so that the closed $r$-neighborhood of the segment lies in $D$ and $\overline B_r(y)\subset B$.
For $w=z-\gamma_s$, put $u=r^2-|w|^2$ and $F(s,z)=(u^+)^3$.
For $\xi=(c,b,a)\in\mathfrak A_G(z)$ and $u>0$,
\[
 (\partial_s+L^\xi)F
 =cu^3+\bigl[6w\cdot(\dot\gamma_s-b)-3\operatorname{tr}a\bigr]u^2
   +12u\,w^\top aw .
\]
On this compact neighborhood the coefficients are bounded by Lemma~\ref{lem:support-correspondence-properties} and $w^\top aw\ge\nu|w|^2$ for some $\nu>0$ by Assumption~\ref{ass:long-term}\ref{ass:local-specification-local-ellipticity}. Since $|w|^2=r^2-u$, the last term dominates uniformly as $u\downarrow0$. Away from $u=0$ on $\{u>0\}$, division by $u^3$ gives a uniform lower bound. Thus $(\partial_s+L^\xi)F\ge-\kappa F$ for some $\kappa\ge0$, also where $u\le0$ since $F\in C^{1,2}$.
By \eqref{eq:generic-killing-compensator}--\eqref{eq:generic-live-characteristics} and the localization in Lemma~\ref{lem:spectral-lyapunov-bounds}\ref{itm:spectral-test-lower-bound},
$e^{\kappa s}F(s,X_s)\mathbf1_{\{s<\zeta\}}$ is a submartingale under each $\mathbb P\in\mathcal R_x^{\mathcal T}$.
As $F(0,x)=r^6$ and $F(t,\cdot)\le r^6\mathbf1_B$, the infimum is at least $e^{-\kappa t}$.

For $g$ as in the last assertion, choose $\varepsilon>0$ and a nonempty
open ball $B\subset D$ such that $g\ge\varepsilon\mathbf1_B$.
By \ref{V1} and Proposition~\ref{prop:weighted-extension},
$\mathcal T_tg\ge\underline{\mathcal T}_t g\ge-\varepsilon\mathcal T_t(-\mathbf1_B)>0$.
\end{proof}

We now combine Lemmas~\ref{lem:spectral-lyapunov-bounds}--\ref{lem:local-positivity} to construct both eigenpairs in \eqref{eq:original-critical-eigenpair}.

\begin{proposition}
\label{prop:critical-eigenpair-existence}
Suppose that Assumptions~\ref{ass:local-specification} and~\ref{ass:long-term} hold.
For each $\theta\in(\beta/\alpha,1)$, there exist a positive eigenpair
$(\lambda_{\mathcal T},\phi_{\mathcal T})$ and a negative eigenpair
$(\lambda_{\mathcal T}^-,\phi_{\mathcal T}^-)$ in $\mathbb R\times C_{V^\theta,0}(D)$
satisfying \eqref{eq:original-critical-eigenpair} with the following properties.
\begin{enumerate}[resultparts]
\item\label{itm:critical-eigenpair-existence}
Both $\phi_{\mathcal T}$ and $\phi_{\mathcal T}^-$ are locally H\"older continuous.
\item\label{itm:critical-eigenpair-bounds}
The eigenvalues satisfy
\begin{equation}\label{eq:spectral-growth-bounds}
0\le\lambda_{\mathcal T}\le\lambda_{\mathcal T}^-\le\beta<\theta\alpha.
\end{equation}
\item\label{itm:critical-eigenpair-growth}
For $(\mathcal U,\lambda)=(\mathcal T,\lambda_{\mathcal T})$ or
$(\underline{\mathcal T},\lambda_{\mathcal T}^-)$, we have
\begin{equation}\label{eq:auxiliary-weighted-critical-growth}
\lambda
=-\lim_{t\to\infty}\frac1t\log(\mathcal U_t V^\theta)(x)
=-\lim_{t\to\infty}\frac1t\log
\|\mathcal U_t V^\theta\|_{V^\theta},
\end{equation}
where the first limit is locally uniform in $x$.
\end{enumerate}
\end{proposition}

\begin{proof}
Let $\mathcal U$ denote either $\mathcal T$ or $\underline{\mathcal T}$.
By \ref{V1} and~\ref{V5} in Proposition~\ref{prop:weighted-extension},
both are order-preserving, positively homogeneous semigroups on $C_{V^\theta}(D)_+$.
The continuity properties in Proposition~\ref{prop:weighted-continuity}
hold for $\underline{\mathcal T}$ as well, since $\underline{\mathcal T}_t g=-\mathcal T_t(-g)$.

Put $M(t):=\|\mathcal U_t V^\theta\|_{V^\theta}$.
Since $0\le\psi\le1\le V^\theta$, we have
$\underline{\mathcal T}_t\psi\le\underline{\mathcal T}_t V^\theta\le\mathcal U_t V^\theta\le\mathcal T_t V^\theta$
by monotonicity and Lemma~\ref{lem:spectral-lyapunov-bounds}\ref{itm:spectral-weight-moment}.
Thus both parts of Lemma~\ref{lem:spectral-lyapunov-bounds} and $\psi\not\equiv0$ yield
\begin{equation}\label{eq:spectral-norm-bounds}
0<e^{-\beta t}\|\psi\|_{V^\theta}
\le M(t)
\le e^{-\theta\alpha t}
+\frac C\alpha(1-e^{-\theta\alpha t}).
\end{equation}
Since $\mathcal U_t V^\theta\le M(t)V^\theta$, we have
$\mathcal U_{s+t}V^\theta=\mathcal U_s(\mathcal U_tV^\theta)\le M(t)\mathcal U_sV^\theta$.
Taking the weighted norm gives $M(s+t)\le M(s)M(t)$.
By \eqref{eq:spectral-norm-bounds}, $\log M$ is bounded on finite time intervals.
The continuous-time subadditive argument, obtained by writing $t=ns+r$ with $0\le r<s$, gives
\begin{equation}\label{eq:spectral-norm-growth}
\lambda:=-\lim_{t\to\infty}\frac1t\log M(t)
=-\inf_{s>0}\frac1s\log M(s).
\end{equation}
Write $\lambda_{\mathcal T}$ and $\lambda_{\mathcal T}^-$ for the values of $\lambda$
corresponding to $\mathcal T$ and $\underline{\mathcal T}$, respectively.
By \eqref{eq:spectral-norm-bounds}, both lie in $[0,\beta]$.
Since $\underline{\mathcal T}_t V^\theta\le\mathcal T_t V^\theta$,
\eqref{eq:spectral-norm-growth} gives $\lambda_{\mathcal T}\le\lambda_{\mathcal T}^-$.
Together with $\theta>\beta/\alpha$, this proves part~\ref{itm:critical-eigenpair-bounds}.

Fix $\delta>0$. We first show that
$\mathcal U_\delta\colon C_{V^\theta}(D)_+\to C_{V^\theta}(D)_+$
has a nonzero eigenfunction in $C_{V^\theta,0}(D)$ with eigenvalue
$e^{-\delta\lambda}$.
The map $\mathcal U_\delta$ is continuous on the complete cone $C_{V^\theta}(D)_+$.
Since $V^\theta$ is an order unit of norm one,
\[
\sup_{0\le f\le V^\theta}\|\mathcal U_\delta^n f\|_{V^\theta}
=\|\mathcal U_{n\delta}V^\theta\|_{V^\theta}
=M(n\delta),
\]
where the supremum is over $f\in C_{V^\theta}(D)_+$.
By \eqref{eq:spectral-norm-growth} and part~\ref{itm:critical-eigenpair-bounds},
the Bonsall cone spectral radius of $\mathcal U_\delta$ is therefore
\begin{equation}\label{eq:spectral-cone-radius}
r(\delta)=\lim_{n\to\infty}M(n\delta)^{1/n}
=e^{-\delta\lambda}>e^{-\theta\alpha\delta}.
\end{equation}
Choose $e^{-\theta\alpha\delta}<\mu<r(\delta)$.
For every bounded $S\subset C_{V^\theta}(D)_+$,
Lemma~\ref{lem:weighted-noncompactness} gives
\[
\chi(\mu^{-1}\mathcal U_\delta S)
\le \mu^{-1}e^{-\theta\alpha\delta}\chi(S),
\qquad \mu^{-1}e^{-\theta\alpha\delta}<1.
\]
Applying \citet[Corollary~4.6]{MalletParetNussbaum2010} with both cones
equal to $C_{V^\theta}(D)_+$, we obtain $u\in C_{V^\theta}(D)_+$ with
$\|u\|_{V^\theta}=1$ and $\mathcal U_\delta u=e^{-\delta\lambda}u$.

To see that $u\in C_{V^\theta,0}(D)$, iterate the identity $\mathcal U_\delta u=e^{-\delta\lambda}u$ and use
$0\le u\le V^\theta$ to get
\[
0\le u=e^{n\delta\lambda}\mathcal U_{n\delta}u
\le e^{n\delta\lambda}\mathcal U_{n\delta}V^\theta, \qquad n\ge1.
\]
Dividing by $V^\theta$ and applying Lemma~\ref{lem:spectral-lyapunov-bounds}\ref{itm:spectral-weight-moment},
we obtain, for every $n\ge1$,
\begin{align}\label{eq:eigenfunction-tailestimates}
0\le \limsup_{V(x)\to\infty}\frac{u(x)}{V(x)^\theta}
\le e^{-n\delta(\theta\alpha-\lambda)}.
\end{align}
Since $\theta\alpha-\lambda>0$ by part~\ref{itm:critical-eigenpair-bounds}, letting $n\to\infty$ shows that $u(x)/V(x)^\theta\to0$ as $V(x)\to\infty$.
Properness of $V$ then gives $u/V^\theta\in C_0(D)$, so $u\in C_{V^\theta,0}(D)$.

For $j\ge0$, set $\delta_j:=2^{-j}$ and define
\begin{equation}\label{eq:dyadic-spectral-profiles}
E_j:=\bigl\{u\in C_{V^\theta,0}(D):
u\ge0,\ \|u\|_{V^\theta}=1,\ 
\mathcal U_{\delta_j}u=e^{-\delta_j\lambda}u\bigr\}.
\end{equation}
Each $E_j$ is nonempty by the fixed-time construction and closed by
Proposition~\ref{prop:weighted-continuity}\ref{part:weighted-continuity-full}.
For $u\in E_j$, iteration gives $\mathcal U_1u=e^{-\lambda}u$.
Consequently, Lemma~\ref{lem:weighted-noncompactness} yields
\[
 \chi(E_j)=e^{\lambda}\chi(\mathcal U_1 E_j)
 \le e^{\lambda-\theta\alpha}\chi(E_j).
\]
Since $\lambda<\theta\alpha$ and $E_j$ is bounded, $\chi(E_j)=0$.
Thus $E_j$ is compact.
Since $\delta_j=2\delta_{j+1}$, the semigroup property and positive homogeneity give
$E_{j+1}\subseteq E_j$. We may therefore fix $v\in\bigcap_{j\ge0}E_j$.

By \eqref{eq:dyadic-spectral-profiles},
$\mathcal U_t v=e^{-t\lambda}v$ for every nonnegative
dyadic rational $t$. Since $v\in C_{V^\theta,0}(D)$, Proposition~\ref{prop:weighted-continuity}\ref{part:weighted-continuity-vanishing} extends this identity to all $t\ge0$. 
Since $v\ge0$ and $\|v\|_{V^\theta}=1$, Lemma~\ref{lem:local-positivity}
gives $e^{-\lambda}v(x)=\mathcal U_1v(x)>0$ for every $x\in D$.
Set $\phi:=v/v(x_\circ)$. By positive homogeneity, $\mathcal U_t \phi=e^{-\lambda t}\phi$ for all $t\ge0$.
Taking $\phi_{\mathcal T}=\phi$ for $\mathcal U=\mathcal T$ and
$\phi_{\mathcal T}^-=-\phi$ for $\mathcal U=\underline{\mathcal T}$ gives
\eqref{eq:original-critical-eigenpair}.

For part~\ref{itm:critical-eigenpair-existence}, apply
Corollary~\ref{cor:semigroup-regularity}\ref{part:regularity-weighted}
to $\mathcal T_1\phi_{\mathcal T}$ and $\mathcal T_1\phi_{\mathcal T}^-$
and use \eqref{eq:original-critical-eigenpair}.
Finally, applying $\mathcal U_t$ to $\phi/\|\phi\|_{V^\theta}\le V^\theta$ gives
\begin{equation}\label{eq:T_t(Vtheta)bound}
e^{-t\lambda}\frac{\phi(x)}{\|\phi\|_{V^\theta}}
\le (\mathcal U_tV^\theta)(x)
\le M(t)V(x)^\theta.
\end{equation}
On each compact $K\Subset D$, $\phi$ has a positive minimum and $V^\theta$ has a finite maximum.
Taking logarithms in \eqref{eq:T_t(Vtheta)bound}, dividing by $t$, and using
\eqref{eq:spectral-norm-growth} proves part~\ref{itm:critical-eigenpair-growth}, with the first limit uniform on $K$.
\end{proof}

\subsection{Eigenfunction normalization and weighted contraction}
\label{subsec:normalization-contraction}

For the remainder of this section, suppose that Assumptions~\ref{ass:local-specification} and~\ref{ass:long-term} hold.
Fix $\theta\in(\beta/\alpha,1)$ and let $(\lambda,\phi)$ be either of the two
eigenpairs in \eqref{eq:original-critical-eigenpair} given by
Proposition~\ref{prop:critical-eigenpair-existence}.
To treat both signs of $\phi$ together, we normalize $\mathcal T$ by
$|\phi|$, since multiplication by a positive continuous function preserves
upper semicontinuity. For $t\ge0$, define
\begin{equation}\label{eq:weighted-normalization}
 F_t^\phi g:=\frac{e^{\lambda t}}{|\phi|}\mathcal T_t(|\phi|g),
 \qquad g\in\operatorname{USC}_{V^\theta/|\phi|}(D).
\end{equation}
Since $|\phi|/V^\theta\in C_0(D)$, the weight $V^\theta/|\phi|$ has compact
sublevel sets and is bounded away from zero. Moreover,
$\bigl\|\,|\phi|g\bigr\|_{V^\theta}=\|g\|_{V^\theta/|\phi|}$.

\begin{proposition}\label{prop:weighted-normalization}
For either eigenpair in \eqref{eq:original-critical-eigenpair}, the family
$F^\phi=(F_t^\phi)_{t\ge0}$ in \eqref{eq:weighted-normalization} has the following properties.
\begin{enumerate}[resultparts]
\item\label{itm:normalized-semigroup}
On $\operatorname{USC}_{V^\theta/|\phi|}(D)$, $F_0^\phi=\mathrm{Id}$ and $F^\phi$ satisfies \ref{V1} and \ref{V5}. 
Moreover, for every $t\ge0$,
\[
 F_t^\phi 1=1\quad\text{if }\phi>0,\qquad
 F_t^\phi(-1)=-1\quad\text{if }\phi<0.
\]
\item\label{itm:normalized-continuity}
For every $g\in\operatorname{USC}_{V^\theta/|\phi|}(D)$, the map
$(t,x)\mapsto F_t^\phi g(x)$ is continuous on $(0,\infty)\times D$.
If $g\in C_{V^\theta/|\phi|}(D)$, it is continuous on $[0,\infty)\times D$.
\end{enumerate}
\end{proposition}

\begin{proof}
For $g\in\operatorname{USC}_{V^\theta/|\phi|}(D)$, we have
$|\phi|g\in\operatorname{USC}_{V^\theta}(D)$. By
Proposition~\ref{prop:weighted-extension}\ref{itm:weighted-axioms} and
\eqref{eq:weighted-normalization}, each $F_t^\phi$ maps
$\operatorname{USC}_{V^\theta/|\phi|}(D)$ into itself, $F_0^\phi g=g$, and \ref{V1} holds.
For $s,t\ge0$, positive
homogeneity and \ref{V5} for $\mathcal T$ give
\[
 F_s^\phi(F_t^\phi g)
 =\frac{e^{\lambda s}}{|\phi|}
   \mathcal T_s\!\left(e^{\lambda t}\mathcal T_t(|\phi|g)\right)
 =\frac{e^{\lambda(s+t)}}{|\phi|}\mathcal T_{s+t}(|\phi|g)
 =F_{s+t}^\phi g.
\]
Taking $g=\phi/|\phi|$ in \eqref{eq:weighted-normalization} and using
\eqref{eq:original-critical-eigenpair} proves the remaining assertion in
\ref{itm:normalized-semigroup}. Part~\ref{itm:normalized-continuity}
follows from Corollary~\ref{cor:semigroup-regularity}\ref{part:regularity-weighted}
applied to $|\phi|g$ and \eqref{eq:weighted-normalization}.
\end{proof}

We first examine how the sign of $\phi$ affects the total mass of the
measures representing $F_t^\phi$. In the estimate below,
$\theta\alpha>\lambda$ by Proposition~\ref{prop:critical-eigenpair-existence}\ref{itm:critical-eigenpair-bounds}.

\begin{lemma}\label{lem:critical-drift-bound}
For $x\in D$, $\mathbb P\in\mathcal R_x^{\mathcal T}$ and $t\ge0$, define
a measure on $D$ by its action on Borel functions $g$ with $\|g\|_{V^\theta/|\phi|}<\infty$,
\begin{equation}\label{eq:eigenfunction-weighted-measure}
 \nu_t^{\mathbb P}(g):=\frac{e^{\lambda t}}{|\phi(x)|}
 \mathbb E^{\mathbb P}\!\left[|\phi(X_t)|g(X_t)\mathbf1_{\{t<\zeta\}}\right].
\end{equation}
Then $\nu_t^{\mathbb P}$ is finite and positive. Its mass $\nu_t^{\mathbb P}(1)$
is nonincreasing from one for $\phi>0$ and nondecreasing from one for $\phi<0$.
In either case,
\begin{equation}\label{eq:eigenfunction-relative-moment}
 \nu_t^{\mathbb P}\!\left(\frac{V^\theta}{|\phi|}\right)
 \le e^{-(\theta\alpha-\lambda)t}\frac{V(x)^\theta}{|\phi(x)|}
 +\frac{\theta C(1-e^{-(\theta\alpha-\lambda)t})}
 {(\theta\alpha-\lambda)\min_{K_V}|\phi|}\max\{1,\nu_t^{\mathbb P}(1)\}.
\end{equation}
For each $t>0$ there exists $\mathbb P^0\in\mathcal R_x^{\mathcal T}$
with $\nu_s^{\mathbb P^0}(1)=1$ for every $s\in[0,t]$.
For each $g\in\operatorname{USC}_{V^\theta/|\phi|}(D)$ there also exists
$\mathbb P^*\in\mathcal R_x^{\mathcal T}$ such that
\begin{equation}\label{eq:two-finite-laws}
 F_t^\phi g(x)=\nu_s^{\mathbb P^*}(F_{t-s}^\phi g)
 =\max_{\mathbb P\in\mathcal R_x^{\mathcal T}}\nu_s^{\mathbb P}(F_{t-s}^\phi g)
 \ge\nu_s^{\mathbb P^0}(F_{t-s}^\phi g),\qquad 0\le s\le t .
\end{equation}
\end{lemma}

\begin{proof}
Finiteness follows from \eqref{eq:weight-moments}.
By Proposition~\ref{prop:weighted-extension}\ref{itm:extended-orbit},
\eqref{eq:recovered-structure} and \eqref{eq:original-critical-eigenpair},
the process $e^{\lambda s}\phi(X_s)\mathbf1_{\{s<\zeta\}}$ is a supermartingale
under every $\mathbb P\in\mathcal R_x^{\mathcal T}$.
Its expectation equals $\phi(x)\nu_s^{\mathbb P}(1)$, which gives the
asserted monotonicity.

Taking $\eta=\theta$ in \eqref{eq:integral-estimate-Veta}, using
$\mathbf1_{K_V}\le |\phi|/\min_{K_V}|\phi|$ and multiplying by $e^{\lambda t}/|\phi(x)|$ gives
\[
 \nu_t^{\mathbb P}\!\left(\frac{V^\theta}{|\phi|}\right)
 \le e^{-(\theta\alpha-\lambda)t}\frac{V(x)^\theta}{|\phi(x)|}
 +\frac{\theta C}{\min_{K_V}|\phi|}
 \int_0^t e^{-(\theta\alpha-\lambda)(t-s)}\nu_s^{\mathbb P}(1)\,ds .
\]
Since $\nu_s^{\mathbb P}(1)\le\max\{1,\nu_t^{\mathbb P}(1)\}$ for $s\le t$,
integration gives \eqref{eq:eigenfunction-relative-moment}.
By Proposition~\ref{prop:weighted-extension}\ref{itm:weighted-truncation-attainment},
choose $\mathbb P^0$ and $\mathbb P^*$ attaining the valuations of
$\phi$ and $|\phi|g$, respectively, at time $t$. Then
$\nu_t^{\mathbb P^0}(1)=1$ by \eqref{eq:original-critical-eigenpair}, hence
$\nu_s^{\mathbb P^0}(1)=1$ for $s\le t$. For $|\phi|g$ the process in
\eqref{eq:recovered-structure} is a martingale under $\mathbb P^*$
and a supermartingale under every admissible law in $\mathcal R_x^{\mathcal T}$.
Taking expectations at $s$ and multiplying by $e^{\lambda t}/|\phi(x)|$
gives \eqref{eq:two-finite-laws}.
\end{proof}

By \eqref{eq:two-finite-laws}, $I=\mathbb R$ if all the measures in
\eqref{eq:eigenfunction-weighted-measure} have mass one. Otherwise,
$I=[0,\infty)$ for $\phi>0$ and $I=(-\infty,0]$ for $\phi<0$.
To measure the distance from a payoff $g$ to the set of constants in $I$,
we introduce, for $\eta>0$, the weight
\begin{equation}\label{eq:distance-weight}
 w^\eta=1+\eta\frac{V^\theta}{|\phi|}.
\end{equation}
The resulting norm $\|\cdot\|_{w^\eta}$ is equivalent to
$\|\cdot\|_{V^\theta/|\phi|}$.

\begin{lemma}\label{lem:distance-fixed-constants}
Fix $\eta>0$ and let $w^\eta$ be given by \eqref{eq:distance-weight}.
For every $g\in\operatorname{USC}_{V^\theta/|\phi|}(D)$,
\begin{equation}\label{eq:distance-fixed-constants}
 d_I^\eta(g):=\inf_{c\in I}\|g-c\|_{w^\eta}
 =\max\left\{\sup_{x\ne y}\frac{|g(x)-g(y)|}{w^\eta(x)+w^\eta(y)},
       \ \sup_x\frac{\operatorname{dist}(g(x),I)}{w^\eta(x)}\right\}.
\end{equation}
Moreover, the infimum in \eqref{eq:distance-fixed-constants} is attained.
\end{lemma}

\Needspace{17\baselineskip}
\begin{proof}
Let $r$ denote the maximum in \eqref{eq:distance-fixed-constants}.
For every $c\in I$, the triangle inequality and
$\operatorname{dist}(g(x),I)\le |g(x)-c|$ bound both terms by
$\|g-c\|_{w^\eta}$. Since $0\in I$, we obtain
$r\le d_I^\eta(g)\le\|g\|_{w^\eta}<\infty$.
For the reverse inequality, we seek a single $c\in I$ such that
$|g(x)-c|\le rw^\eta(x)$ for every $x\in D$.
For each $x$, this inequality is equivalent to
\[
 c\in J_x:=[g(x)-rw^\eta(x),g(x)+rw^\eta(x)].
\]
By the definition of $r$,
\[
 |g(x)-g(y)|\le r\bigl(w^\eta(x)+w^\eta(y)\bigr),\qquad
 \operatorname{dist}(g(x),I)\le rw^\eta(x).
\]
The first inequality gives $J_x\cap J_y\ne\varnothing$ for all $x,y\in D$.
Since $I$ is closed, the second gives $J_x\cap I\ne\varnothing$ for every $x\in D$.
Thus the intervals $I$ and $J_x$, $x\in D$, intersect pairwise.
Every finite subfamily has a common point, since its largest left endpoint
is at most its smallest right endpoint.
The closed sets $I\cap J_x\cap J_{x_\circ}$, $x\in D$, therefore have
the finite intersection property in the compact interval $J_{x_\circ}$.
Hence there exists $c\in I\cap\bigcap_{x\in D}J_x$.
For this $c$, we have $d_I^\eta(g)\le\|g-c\|_{w^\eta}\le r$,
which proves both assertions.
\end{proof}

When $I=\mathbb R$, the second term in \eqref{eq:distance-fixed-constants} vanishes, and the formula reduces to the weighted oscillation identity in \citet[Lemma~2.1]{HairerMattingly2011Harris} and \citet[Lemma~2.4]{ZhaoZhao2026Weighted}.
In our setting, however, $I$ may be a half-line, in which case the second term is essential since the first vanishes even for constants outside $I$.

\paragraph*{Reduction to two cases}
Our goal is to show that $F_t^\phi g$ converges to a constant in $I$ as $t\to\infty$ for every payoff $g$ in the set
\begin{equation}\label{eq:second-domain}
 E=E(\phi):=\begin{cases}
 \operatorname{USC}_{V^\theta/|\phi|}(D), & \lambda=\lambda_{\mathcal T},\\
 \{g\in\operatorname{USC}_{V^\theta/|\phi|}(D): e^{-(\lambda-\lambda_{\mathcal T})t}
       \|F_t^\phi g\|_{V^\theta/|\phi|}\to0\}, & \lambda>\lambda_{\mathcal T}.
 \end{cases}
\end{equation}
When $\lambda>\lambda_{\mathcal T}$, boundedness of $(F_t^\phi g)_{t\ge0}$
implies $g\in E$. By \eqref{eq:weighted-normalization}, the condition in the
second line of \eqref{eq:second-domain} is equivalent to
$e^{\lambda_{\mathcal T}t}\mathcal T_t(|\phi|g)\to0$ in $\|\cdot\|_{V^\theta}$.
For either eigenpair, positive homogeneity and \ref{V5} in
Proposition~\ref{prop:weighted-normalization}\ref{itm:normalized-semigroup}
imply that $E$ is closed under nonnegative scaling and invariant under $F^\phi$.

The main step in proving exponential convergence in $\|\cdot\|_{V^\theta/|\phi|}$
is to find, for each sufficiently small $\eta>0$, a time $T\ge2$ and
a constant $q\in(0,1)$ such that
\begin{align}\label{eq:distance_contraction_constant}
 d_I^\eta(F_T^\phi g)\le qd_I^\eta(g)\qquad\text{for every }g\in E.
\end{align}
For $\eta>0$, set
\[
 b^\eta:=1+\frac{\eta\theta C}{(\theta\alpha-\lambda)\min_{K_V}|\phi|}.
\]
Given $g\in E$, choose $c\in I$ with $\|g-c\|_{w^\eta}=d_I^\eta(g)$
by Lemma~\ref{lem:distance-fixed-constants}. We distinguish two cases
according to whether
\begin{equation}\label{eq:allowed-centers}
 |c|\ge b^\eta\|g-c\|_{w^\eta}.
\end{equation}
If \eqref{eq:allowed-centers} holds, we estimate both terms in
\eqref{eq:distance-fixed-constants} for $F_T^\phi g$ directly.
Otherwise, we use uniform convergence on bounded subsets of $E$.
Since $I$ is closed under nonnegative scaling, $d_I^\eta$ is positively
homogeneous by \eqref{eq:distance-fixed-constants}. Thus scaling $g$ and $c$
by the same positive factor preserves the minimizing property of $c$
and leaves \eqref{eq:allowed-centers} unchanged.

\paragraph*{Case 1. Estimates under \eqref{eq:allowed-centers}}
Suppose first that \eqref{eq:allowed-centers} holds.
To obtain an upper bound on $|F_t^\phi g-c|$, we introduce the convex combination
\begin{equation}\label{eq:weighted-envelope}
 U_t^\eta=e^{-(\theta\alpha-\lambda)t}w^\eta
 +\bigl(1-e^{-(\theta\alpha-\lambda)t}\bigr)b^\eta,
 \qquad \eta>0,\quad t\ge0.
\end{equation}

\begin{lemma}\label{lem:compact-improvement}
Let $\eta>0$. Suppose that $g\in\operatorname{USC}_{V^\theta/|\phi|}(D)$
and $c\in I$ satisfy $\|g-c\|_{w^\eta}=1$ and \eqref{eq:allowed-centers}.
Then $|F_t^\phi g-c|\le U_t^\eta$ for $t\ge0$. For every nonempty compact $L\Subset D$
there exists $\delta_L>0$, independent of $\eta,c,g$ and $T$, such that for each $T\ge2$,
\begin{equation}\label{eq:compact-improvement}
 F_T^\phi g-c\le U_T^\eta-\delta_L\ \text{on }L
 \qquad\text{or}\qquad
 F_T^\phi g-c\ge-U_T^\eta+\delta_L\ \text{on }L .
\end{equation}
\end{lemma}

\begin{proof}
Fix $x\in D$ and $0\le s\le t$. By \eqref{eq:eigenfunction-relative-moment},
\eqref{eq:distance-weight} and \eqref{eq:weighted-envelope}, for every
$\mathbb P\in\mathcal R_x^{\mathcal T}$,
\[
 \nu_s^{\mathbb P}(w^\eta)-U_s^\eta(x)
 \le b^\eta\bigl(\nu_s^{\mathbb P}(1)-1\bigr)^+.
\]
The same bound holds with both $w^\eta$ and $U_s^\eta(x)$ replaced by $b^\eta$.
Taking the convex combination in \eqref{eq:weighted-envelope} at time $t-s$ gives
\[
 \nu_s^{\mathbb P}(U_{t-s}^\eta)-U_t^\eta(x)
 \le b^\eta\bigl(\nu_s^{\mathbb P}(1)-1\bigr)^+.
\]
By \eqref{eq:two-finite-laws}, $c\nu_s^{\mathbb P}(1)\le F_s^\phi c(x)=c$.
If $\nu_s^{\mathbb P}(1)>1$, then $c\le-b^\eta$ by \eqref{eq:allowed-centers}
and $\|g-c\|_{w^\eta}=1$. Hence $\nu_s^{\mathbb P}(c+U_{t-s}^\eta)\le c+U_t^\eta(x)$
in all cases. Since $\nu_s^{\mathbb P^0}(1)=1$, we also have
$\nu_s^{\mathbb P^0}(c-U_{t-s}^\eta)\ge c-U_t^\eta(x)$.
Combining these inequalities with \eqref{eq:two-finite-laws} yields
\begin{equation}\label{eq:two-sided-improvement}
 \begin{aligned}
 U_t^\eta(x)+c-F_t^\phi g(x)&\ge\nu_s^{\mathbb P^*}(U_{t-s}^\eta+c-F_{t-s}^\phi g),\\
 U_t^\eta(x)-c+F_t^\phi g(x)&\ge\nu_s^{\mathbb P^0}(U_{t-s}^\eta-c+F_{t-s}^\phi g).
 \end{aligned}
\end{equation}
Since $\|g-c\|_{w^\eta}=1$, we have $|g-c|\le w^\eta=U_0^\eta$.
Taking $s=t$ in \eqref{eq:two-sided-improvement}
therefore gives $|F_t^\phi g-c|\le U_t^\eta$, so both integrands are nonnegative.

To prove \eqref{eq:compact-improvement}, we first improve one of the two
bounds on a ball at time $T-1$. We then use the remaining unit of time
to extend the improvement to $L$.
Fix $z\in D$ and choose $R_0>0$ with $\overline B_{4R_0}(z)\subset D$
and $16R_0^2<1$. With $k$ from \eqref{eq:holder-coefficient-bounds} and
$p$ from Proposition~\ref{prop:holder-occupation-killing} for $R=R_0$,
choose $0<r\le R_0$ so that $8kr^2<p/2$.
For $t_0=T-1\ge1$, at least half of $A_r(t_0,z)$ in
\eqref{eq:occupation-cylinders} lies in $\{(t,y):F_t^\phi g(y)\le c\}$ or
$\{(t,y):F_t^\phi g(y)\ge c\}$. Both sets are Borel by
Proposition~\ref{prop:weighted-normalization}\ref{itm:normalized-continuity}.

In the first case, let $\Gamma$ be the intersection of the cylinder with the first set.
For $x\in B_r(z)$ integrate the first inequality in
\eqref{eq:two-sided-improvement} at $t=t_0$ over $s\in[0,8r^2]$
under the single law $\mathbb P^*$ chosen for $(t_0,x)$.
On $\Gamma$ we have $U_t^\eta+c-F_t^\phi g\ge1$. Up to the exit time in
Proposition~\ref{prop:holder-occupation-killing}, the factor in
\eqref{eq:eigenfunction-weighted-measure} is bounded below by
$d:=\min_{\overline B_{2r}(z)}|\phi|/\max_{\overline B_{2r}(z)}|\phi|>0$ since $\lambda\ge0$.
Thus, with $\rho$ as in that proposition,
\[
 8r^2(U_{t_0}^\eta+c-F_{t_0}^\phi g)(x)
 \ge d\,\mathbb E^{\mathbb P^*}\!\int_0^\rho
        \mathbf1_\Gamma(t_0-s,X_s)\,ds
 \ge 8r^2d(p-8kr^2).
\]
Hence $U_{t_0}^\eta+c-F_{t_0}^\phi g\ge dp/2$ throughout $B_r(z)$.
In the second case, the second inequality in \eqref{eq:two-sided-improvement}
under $\mathbb P^0$ gives $U_{t_0}^\eta-c+F_{t_0}^\phi g\ge dp/2$ throughout $B_r(z)$.

For any open ball $J\Subset D$, Lemma~\ref{lem:local-positivity} and
Corollary~\ref{cor:semigroup-regularity} give
\begin{equation}\label{eq:uniform-ball-mass}
 \inf_{x\in L,\ \mathbb P\in\mathcal R_x^{\mathcal T}}\nu_1^{\mathbb P}(J)
 \ge \frac{e^\lambda\min_{\overline J}|\phi|}{\max_L |\phi|}
       \min_{x\in L}\bigl[-\mathcal T_1(-\mathbf1_J)(x)\bigr]>0.
\end{equation}
Taking $t=T$ and $s=1$ in \eqref{eq:two-sided-improvement} now gives
\eqref{eq:compact-improvement} with $\delta_L$ equal to $dp/2$ times
the infimum in \eqref{eq:uniform-ball-mass} for $J=B_r(z)$.
\end{proof}

We now use Lemma~\ref{lem:compact-improvement} to bound both terms in
\eqref{eq:distance-fixed-constants} for $F_T^\phi g$.

\begin{proposition}\label{prop:weighted-oscillation}
For every sufficiently small $\eta>0$, there exists $q_0\in(0,1)$ such that
\begin{equation}\label{eq:restricted-contraction}
 d_I^\eta(F_T^\phi g)\le q_0 d_I^\eta(g),\qquad T\ge2,
\end{equation}
whenever $g\in E$ and \eqref{eq:allowed-centers} holds for some $c\in I$
with $\|g-c\|_{w^\eta}=d_I^\eta(g)$.
\end{proposition}

\begin{proof}
Fix $T\ge2$. If $d_I^\eta(g)=0$, then $g=c$ and $F_T^\phi g=c$.
Otherwise, by positive homogeneity of $F_T^\phi$ and $d_I^\eta$,
we may scale $g$ and $c$ so that $\|g-c\|_{w^\eta}=d_I^\eta(g)=1$.
For the first term in \eqref{eq:distance-fixed-constants}, choose $R>0$ so large
that the compact set $L=\{V^\theta/|\phi|\le R\}$ is nonempty and
$2b^\eta<2+\eta R$ for every $\eta>0$. This is possible since
$(b^\eta-1)/\eta$ is independent of $\eta$.
If $w^\eta(x)+w^\eta(y)\ge2+\eta R$, Lemma~\ref{lem:compact-improvement}
and \eqref{eq:weighted-envelope} give
\[
 \frac{|F_T^\phi g(x)-F_T^\phi g(y)|}{w^\eta(x)+w^\eta(y)}
 \le\frac{U_T^\eta(x)+U_T^\eta(y)}{w^\eta(x)+w^\eta(y)}\le e^{-2(\theta\alpha-\lambda)}
 +\bigl(1-e^{-2(\theta\alpha-\lambda)}\bigr)\frac{2b^\eta}{2+\eta R}<1.
\]
Otherwise, $x,y\in L$ by \eqref{eq:distance-weight}. Since both $w^\eta$ and
$b^\eta$ are bounded by $1+\eta R$ on $L$, so is $U_T^\eta$ by
\eqref{eq:weighted-envelope}. Either alternative in \eqref{eq:compact-improvement} yields
\[
 \frac{|F_T^\phi g(x)-F_T^\phi g(y)|}{w^\eta(x)+w^\eta(y)}
 \le \frac{U_T^\eta(x)+U_T^\eta(y)-\delta_L}{w^\eta(x)+w^\eta(y)}
 \le 1+\eta R-\frac{\delta_L}{2}.
\]
Since $L$ is fixed, $\delta_L$ is independent of $\eta$ by
Lemma~\ref{lem:compact-improvement}. Thus the last bound is strictly less than
one for all sufficiently small $\eta>0$.

The second term in \eqref{eq:distance-fixed-constants} vanishes if $I=\mathbb R$.
If $I$ is a half-line, the distance from $c$ to its endpoint is
$|c|\ge b^\eta$ by \eqref{eq:allowed-centers}. Hence
Lemma~\ref{lem:compact-improvement} and \eqref{eq:weighted-envelope} give
\[
 \operatorname{dist}(F_T^\phi g(x),I)
 \le (U_T^\eta(x)-b^\eta)^+
 =e^{-(\theta\alpha-\lambda)T}(w^\eta(x)-b^\eta)^+
 \le e^{-2(\theta\alpha-\lambda)}w^\eta(x).
\]
Since $e^{-2(\theta\alpha-\lambda)}$ is smaller than the bound obtained for
$w^\eta(x)+w^\eta(y)\ge2+\eta R$, we may take $q_0$ in
\eqref{eq:restricted-contraction} to be the larger of the two bounds
for the first term.
\end{proof}

\paragraph*{Case 2. Estimates when \eqref{eq:allowed-centers} fails}
Set $N:=1+b^\eta\|1\|_{w^\eta}$.
For any $g\in E$ and $c\in I$ for which \eqref{eq:allowed-centers} fails, the triangle inequality gives
\[
 \|g\|_{w^\eta}\le \|g-c\|_{w^\eta}+|c|\|1\|_{w^\eta}
 \le N\|g-c\|_{w^\eta}.
\]
If $c$ attains the infimum in \eqref{eq:distance-fixed-constants}, then
$d_I^\eta(g)>0$ and $\|g/d_I^\eta(g)\|_{w^\eta}\le N$.
By positive homogeneity, \eqref{eq:distance_contraction_constant}
in this case follows once we show that
$d_I^\eta(F_t^\phi g)\to0$ as $t\to\infty$ uniformly over
$g\in E$ with $\|g\|_{w^\eta}\le N$.

\begin{lemma}\label{lem:orbit-estimates}
For either eigenpair in \eqref{eq:original-critical-eigenpair}, the following estimates hold.
\begin{enumerate}[resultparts]
\item\label{itm:orbit-lower-bound}
For every $g\in\operatorname{USC}_{V^\theta/|\phi|}(D)$ and $t\ge0$,
\begin{equation}\label{eq:second-lower-bound}
 F_t^\phi g\ge-\|g\|_{V^\theta/|\phi|}
 \left(e^{-(\theta\alpha-\lambda)t}\frac{V^\theta}{|\phi|}
 +\frac{\theta C(1-e^{-(\theta\alpha-\lambda)t})}
 {(\theta\alpha-\lambda)\min_{K_V}|\phi|}\right).
\end{equation}
\item\label{itm:positive-lipschitz}
There exists $M<\infty$ such that
\begin{equation}\label{eq:positive-lipschitz}
 \sup_{t\ge0} e^{\lambda_{\mathcal T}t}
 \|\mathcal T_tf-\mathcal T_tk\|_{V^\theta}\le M\|f-k\|_{V^\theta},
 \qquad f,k\in\operatorname{USC}_{V^\theta}(D).
\end{equation}
In particular, $E$ in \eqref{eq:second-domain} is closed in $\|\cdot\|_{V^\theta/|\phi|}$.
\item\label{itm:sign-advance}
For every nonzero $f\in C_{V^\theta}(D)$ with $\phi f\ge0$,
\begin{equation}\label{eq:sign-advance}
 \inf_{t\ge1} e^{\lambda t}|\mathcal T_tf(x_\circ)|>0.
\end{equation}
\end{enumerate}
\end{lemma}

\begin{proof}
Part~\ref{itm:orbit-lower-bound} follows from
\eqref{eq:eigenfunction-relative-moment}--\eqref{eq:two-finite-laws} with $\mathbb P^0$.
For the positive eigenpair, $\nu_t^{\mathbb P}(1)\le1$ and
$\inf_D(V^\theta/\phi_{\mathcal T})>0$.
Comparing $f/\phi_{\mathcal T}$ and $k/\phi_{\mathcal T}$ under the same law
in \eqref{eq:two-finite-laws} therefore yields the bound in
part~\ref{itm:positive-lipschitz} by \eqref{eq:weighted-normalization}
and \eqref{eq:eigenfunction-relative-moment}.
Applied to $|\phi|g$ and $|\phi|k$, this bound shows that the limit condition in
\eqref{eq:second-domain} is preserved under convergence in $\|\cdot\|_{V^\theta/|\phi|}$.
To prove part~\ref{itm:sign-advance}, note that $F_1^\phi(f/|\phi|)$ is continuous and has the strict sign of
$\phi$ by \eqref{eq:weighted-normalization}, Lemma~\ref{lem:local-positivity}
and Proposition~\ref{prop:weighted-normalization}\ref{itm:normalized-continuity}.
At $x_\circ$, \eqref{eq:eigenfunction-relative-moment} and Markov's inequality give
a compact set $L\Subset D$ with
$\nu_t^{\mathbb P}(L)\ge1/2$ whenever $\nu_t^{\mathbb P}(1)\ge1$.
Using $\mathbb P^0$ for $\phi>0$ and all laws for $\phi<0$ in
\eqref{eq:two-finite-laws} at time $t+1$ with $s=t$ gives
\[
 e^{\lambda(t+1)}|\mathcal T_{t+1}f(x_\circ)|
 =|F_{t+1}^\phi(f/|\phi|)(x_\circ)|
 \ge\tfrac12\min_L|F_1^\phi(f/|\phi|)|>0,\qquad t\ge0.
\]
This completes the proof.
\end{proof}

We next show that every $g\in E$ has a bounded orbit.

\begin{lemma}\label{lem:second-boundedness}
Let $E$ be given by \eqref{eq:second-domain}.
\begin{enumerate}[resultparts]
\item\label{itm:orbit-compactness}
Let $t_n>0$ tend to infinity and let $g_n\in\operatorname{USC}_{V^\theta/|\phi|}(D)$.
If $\sup_n\sup_{0\le s\le t_n}\|F_s^\phi g_n\|_{V^\theta/|\phi|}<\infty$,
then $(F_{t_n}^\phi g_n)_{n\ge1}$ is relatively compact in $C_{V^\theta/|\phi|}(D)$.
\item\label{itm:orbit-bound}
There exists $M_0<\infty$ such that
\begin{equation}\label{eq:second-boundedness}
 \sup_{t\ge0}\|F_t^\phi g\|_{V^\theta/|\phi|}\le M_0\|g\|_{V^\theta/|\phi|},\qquad g\in E .
\end{equation}
\item\label{itm:orbit-stability}
For every $\eta>0$ there exists $M_1<\infty$ such that
\begin{equation}\label{eq:second-stability}
 \|F_t^\phi g-c\|_{w^\eta}\le M_1\|g-c\|_{w^\eta},\qquad g\in E,\quad c\in I,\quad t\ge0.
\end{equation}
\end{enumerate}
\end{lemma}

\begin{proof}
Denote the supremum in \ref{itm:orbit-compactness} by $M$.
Fix $r>0$. For $t_n>r$, Proposition~\ref{prop:weighted-normalization}
gives $F_{t_n}^\phi g_n=F_r^\phi(F_{t_n-r}^\phi g_n)$ and continuity of $F_{t_n-r}^\phi g_n$.
Since deleting finitely many terms does not change $\chi$,
\eqref{eq:weighted-normalization} and Lemma~\ref{lem:weighted-noncompactness} give
\[
 \chi(\{|\phi|F_{t_n}^\phi g_n:n\ge1\})
 \le e^{-(\theta\alpha-\lambda)r}
 \chi(\{|\phi|F_{t_n-r}^\phi g_n:t_n>r\})
 \le 2Me^{-(\theta\alpha-\lambda)r}.
\]
Letting $r\to\infty$ and using
$\bigl\|\,|\phi|v\bigr\|_{V^\theta}=\|v\|_{V^\theta/|\phi|}$
proves \ref{itm:orbit-compactness}.

For $\lambda=\lambda_{\mathcal T}$, \eqref{eq:second-boundedness} follows
from Lemma~\ref{lem:orbit-estimates}\ref{itm:positive-lipschitz}
with $f=|\phi|g$ and $k=0$.
Suppose $\lambda>\lambda_{\mathcal T}$.
If \eqref{eq:second-boundedness} failed, we could choose $g_n\in E$
with $\|g_n\|_{V^\theta/|\phi|}=1$ and times $t_n$ such that
\[
 r_n:=\|F_{t_n}^\phi g_n\|_{V^\theta/|\phi|}\longrightarrow\infty,\qquad
 \sup_{0\le s\le t_n}\|F_s^\phi g_n\|_{V^\theta/|\phi|}\le2r_n .
\]
Indeed, take values within a factor of two of the suprema over finite
intervals. By \eqref{eq:weighted-extension-growth}, these suprema are
uniformly bounded on every fixed interval, so $t_n\to\infty$.
Applying \ref{itm:orbit-compactness} to $g_n/r_n$ gives a subsequential limit $v$
of $F_{t_n}^\phi g_n/r_n$ in $C_{V^\theta/|\phi|}(D)$. Then $\|v\|_{V^\theta/|\phi|}=1$.
Lemma~\ref{lem:orbit-estimates}\ref{itm:orbit-lower-bound} gives $v\ge0$,
and $v\in E$ by invariance and Lemma~\ref{lem:orbit-estimates}\ref{itm:positive-lipschitz}.
Thus $e^{\lambda_{\mathcal T}t}\mathcal T_t(|\phi|v)\to0$ in $\|\cdot\|_{V^\theta}$
by \eqref{eq:second-domain}, contradicting Lemma~\ref{lem:orbit-estimates}\ref{itm:sign-advance}
for the positive eigenpair and $f=|\phi|v$.

Finally, fix $\eta>0$ and $c\in I$. If $g=c$, then $F_t^\phi g=c$.
Otherwise, scaling $g$ and $c$ by the same positive factor reduces
\eqref{eq:second-stability} to the case $\|g-c\|_{w^\eta}=1$.
If \eqref{eq:allowed-centers} holds, Lemma~\ref{lem:compact-improvement} and
the convex combination in \eqref{eq:weighted-envelope} give
\[
 \sup_{t\ge0}\|F_t^\phi g-c\|_{w^\eta}
 \le\sup_{t\ge0}\|U_t^\eta\|_{w^\eta}
 \le\max\{1,b^\eta\|1\|_{w^\eta}\}.
\]
If \eqref{eq:allowed-centers} fails, then
$\|c\|_{w^\eta}=|c|\|1\|_{w^\eta}\le b^\eta\|1\|_{w^\eta}=N-1$
and $\|g\|_{w^\eta}\le N$.
Thus \eqref{eq:second-stability} follows from \eqref{eq:second-boundedness}
and the equivalence of $\|\cdot\|_{w^\eta}$ and $\|\cdot\|_{V^\theta/|\phi|}$.
\end{proof}

We now prove \eqref{eq:distance_contraction_constant} when
\eqref{eq:allowed-centers} fails.

\begin{proposition}\label{prop:second-uniform}
Fix $\eta>0$. For any $q_1\in(0,1)$ there is $T_1=T_1(N,q_1)\ge2$
such that
\begin{equation}\label{eq:second-contraction}
 d_I^\eta(F_T^\phi g)\le q_1 d_I^\eta(g),\qquad T\ge T_1,
\end{equation}
whenever $g\in E$ and \eqref{eq:allowed-centers} fails for some $c\in I$
with $\|g-c\|_{w^\eta}=d_I^\eta(g)$.
\end{proposition}

\begin{proof}
We first show that for every $R>0$,
\begin{align}\label{eq:uniformconvergence_distance_constant}
 \lim_{t\to\infty}\sup_{g\in E,\,\|g\|_{w^\eta}\le R}d_I^\eta(F_t^\phi g)=0.
\end{align}
If this fails, choose $g_n\in E$ with $\|g_n\|_{w^\eta}\le R$, times $t_n\to\infty$
and $\epsilon>0$ such that $d_I^\eta(F_{t_n}^\phi g_n)\ge\epsilon$.
By \ref{V5} in Proposition~\ref{prop:weighted-normalization}\ref{itm:normalized-semigroup}
and \eqref{eq:second-stability}, for $0\le s\le t_n$,
\[
 \epsilon\le d_I^\eta(F_{t_n}^\phi g_n)
 =d_I^\eta\bigl(F_{t_n-s}^\phi(F_s^\phi g_n)\bigr)
 \le M_1d_I^\eta(F_s^\phi g_n).
\]
Let $\mathcal O$ consist of all limits in $C_{V^\theta/|\phi|}(D)$ of
$F_{s_j}^\phi g_{n_j}$ with $n_j,s_j\to\infty$ and $s_j\le t_{n_j}$.
Then $d_I^\eta(v)\ge\epsilon/M_1$ for every $v\in\mathcal O$.
By Lemma~\ref{lem:second-boundedness}\ref{itm:orbit-compactness}--\ref{itm:orbit-bound},
the sequence $(F_{t_n}^\phi g_n)$ has a convergent subsequence, so $\mathcal O$ is nonempty.
To prove compactness, let $(v_j)$ be a sequence in $\mathcal O$.
For each $j$, choose $n_j\ge j$ and $j\le s_j\le t_{n_j}$ such that
\[
 \|v_j-F_{s_j}^\phi g_{n_j}\|_{V^\theta/|\phi|}<1/j.
\]
By the same lemma, $(F_{s_j}^\phi g_{n_j})$ has a subsequence converging
to an element of $\mathcal O$, and so does $(v_j)$.
Hence $\mathcal O$ is a compact set.
Now, for $v\in\mathcal O$ and $s>0$, choose $F_{s_j}^\phi g_{n_j}\to v$ as above.
By the same lemma, a subsequence of $F_{s_j-s}^\phi g_{n_j}$
converges to some $z_s\in\mathcal O$. By \eqref{eq:weighted-normalization}
and \eqref{eq:weighted-extension-growth}, $F_s^\phi$ is continuous in the weighted norm.
Passing to the limit in $F_{s_j}^\phi g_{n_j}=F_s^\phi(F_{s_j-s}^\phi g_{n_j})$
therefore gives $v=F_s^\phi z_s$.

We will show that $\mathcal O$ contains a constant in $I$.
Since $\mathcal O$ is bounded, applying Lemma~\ref{lem:orbit-estimates}\ref{itm:orbit-lower-bound} to
$z_s$ and letting $s\to\infty$ gives a common lower bound on $D$ for
all $v\in\mathcal O$. For $\varepsilon>0$, minimize
\[
 v(x)+\varepsilon\frac{V(x)^\theta}{|\phi(x)|}
 \qquad\text{over }(v,x)\in\mathcal O\times D.
\]
The common lower bound and compact sublevel sets of $V^\theta/|\phi|$
reduce the minimization to a compact set on which evaluation is jointly
continuous. At a minimizer $(v,x)$ with minimum value $m_\varepsilon$,
write $v=F_1^\phi z$ with $z\in\mathcal O$. Since
$z\ge m_\varepsilon-\varepsilon V^\theta/|\phi|$, \eqref{eq:two-finite-laws} gives
\[
 m_\varepsilon-\varepsilon\frac{V(x)^\theta}{|\phi(x)|}
 =v(x)\ge\nu_1^{\mathbb P^0}(z)
 \ge m_\varepsilon-\varepsilon\nu_1^{\mathbb P^0}\!\left(\frac{V^\theta}{|\phi|}\right).
\]
Consequently, by \eqref{eq:eigenfunction-relative-moment} and
$\nu_1^{\mathbb P^0}(1)=1$,
\[
 \frac{V(x)^\theta}{|\phi(x)|}\le
 \nu_1^{\mathbb P^0}\!\left(\frac{V^\theta}{|\phi|}\right)
 \quad\Longrightarrow\quad
 \frac{V(x)^\theta}{|\phi(x)|}\le
 \frac{\theta C}{(\theta\alpha-\lambda)\min_{K_V}|\phi|}.
\]
The minimizers therefore lie in a common compact set.
Along a subsequence as $\varepsilon\downarrow0$, they converge to
$(v_*,x_*)$ attaining the minimum $m=v_*(x_*)$ of $v(x)$ over $\mathcal O\times D$.

Fix $s>0$ and write $v_*=F_s^\phi z_s$ with $z_s\in\mathcal O$.
Since $z_s\ge m$ and $\nu_s^{\mathbb P^0}(1)=1$,
\eqref{eq:two-finite-laws} gives
\[
 m=v_*(x_*)=F_s^\phi z_s(x_*)
 \ge\nu_s^{\mathbb P^0}(z_s)\ge m.
\]
By Lemma~\ref{lem:local-positivity} and
\eqref{eq:eigenfunction-weighted-measure},
$\nu_s^{\mathbb P^0}$ has full support on $D$.
Thus continuity of $z_s$ implies $z_s\equiv m$.
In particular, the constant function $m$ belongs to $\mathcal O$, and $F_s^\phi m=F_s^\phi z_s=v_*$.
Since $s>0$ was arbitrary and $m\in C_{V^\theta/|\phi|}(D)$,
letting $s\downarrow0$ gives $v_*\equiv m$ by
Proposition~\ref{prop:weighted-normalization}\ref{itm:normalized-continuity}.
Hence $F_s^\phi m=m$ for every $s\ge0$, so $m\in I$ by definition.
This contradicts $d_I^\eta(m)\ge\epsilon/M_1$ and proves
\eqref{eq:uniformconvergence_distance_constant}.
Taking $R=N$ now yields \eqref{eq:second-contraction} by the reduction
at the beginning of Case~2.
\end{proof}

Combining Propositions~\ref{prop:weighted-oscillation} and~\ref{prop:second-uniform}
with $q_1=q_0$, we obtain \eqref{eq:distance_contraction_constant}
for $q=q_0$ and every $T\ge T_1$.

\subsection{The long-term decomposition}
\label{subsec:critical-convergence}

We prove weighted convergence for general payoffs and identify the exact
long-term discount rates of nonzero continuous payoffs that do not change sign.
For $f\in\operatorname{USC}_{V^\theta}(D)$, write
\begin{equation}\label{eq:both-limits}
 \mathcal C(f)=\lim_{t\to\infty}e^{\lambda_{\mathcal T}t}\mathcal T_tf(x_\circ),
 \qquad
 \mathcal C^-(f)=\lim_{t\to\infty}e^{\lambda_{\mathcal T}^-t}\mathcal T_tf(x_\circ)
\end{equation}
whenever the limits exist.

\begin{lemma}\label{lem:limiting-functionals}
The limits in \eqref{eq:both-limits} exist for every $f\in\operatorname{USC}_{V^\theta}(D)$ and define monotone sublinear functionals $\mathcal C$ and $\mathcal C^-$ with values in $\mathbb R$ and $(-\infty,+\infty]$, respectively. 
Moreover,
\begin{equation}\label{eq:strict-limit-signs}
 \begin{aligned}
 \mathcal C(f)&>0 &&\text{for }0\ne f\in C_{V^\theta}(D)_+,\\
 -\infty<\mathcal C^-(f)&<0 &&\text{for }0\ne f\in\operatorname{USC}_{V^\theta}(D)
 \text{ with }f\le0.
 \end{aligned}
\end{equation}
The two eigenpairs in \eqref{eq:original-critical-eigenpair} and the functionals $\mathcal C$ and $\mathcal C^-$ have the following properties.
\begin{enumerate}[resultparts]
\item\label{itm:coincident-limits}
If $\lambda_{\mathcal T}^-=\lambda_{\mathcal T}$, then
$\phi_{\mathcal T}^-=-\phi_{\mathcal T}$ and $\mathcal C^-=\mathcal C$.
\item\label{itm:negative-domain}
If $\lambda_{\mathcal T}^->\lambda_{\mathcal T}$, then
$\mathcal C(f)\ge0$ for every $f\in\operatorname{USC}_{V^\theta}(D)$ and
\begin{equation}\label{eq:negative-finiteness}
 \mathcal C^-(f)<\infty
 \quad\Longleftrightarrow\quad
 \sup_{t\ge0}e^{\lambda_{\mathcal T}^-t}\|\mathcal T_tf\|_{V^\theta}<\infty
 \quad\Longleftrightarrow\quad\mathcal C(f)=0.
\end{equation}
In particular, by \eqref{eq:strict-limit-signs}, every nonzero $f\le0$
satisfies all three conditions in \eqref{eq:negative-finiteness}.
\end{enumerate}
\end{lemma}

\begin{proof}
We first establish a convergence estimate common to
parts~\ref{itm:coincident-limits} and~\ref{itm:negative-domain}.
Fix either eigenpair $(\lambda,\phi)$ in \eqref{eq:original-critical-eigenpair}
and choose $\eta,T,q$ as in \eqref{eq:distance_contraction_constant}.
Suppose that $g=f/|\phi|\in E$. For any integer $n\ge0$ and $s,t\ge nT$,
apply \eqref{eq:second-stability} to $F_{nT}^\phi g$ at times $s-nT$
and $t-nT$ with the same $c\in I$. By \ref{V5} in
Proposition~\ref{prop:weighted-normalization}\ref{itm:normalized-semigroup}
and the invariance of $E$, minimizing over $c$ and iterating
\eqref{eq:distance_contraction_constant} give
\[
 \|F_t^\phi g-F_s^\phi g\|_{w^\eta}
 \le 2M_1d_I^\eta(F_{nT}^\phi g)
 \le 2M_1q^n\|g\|_{w^\eta}.
\]
Thus $F_t^\phi g$ is Cauchy in $\|\cdot\|_{w^\eta}$ and converges to a
constant $\ell\in I$ since $I$ is closed and $d_I^\eta(F_{nT}^\phi g)\to0$.
Letting $s\to\infty$ and taking $n=\lfloor t/T\rfloor$, we obtain
from \eqref{eq:weighted-normalization} and the equivalence of
$\|\cdot\|_{w^\eta}$ and $\|\cdot\|_{V^\theta/|\phi|}$ that
\begin{equation}\label{eq:normalized-orbit-convergence}
 \|e^{\lambda t}\mathcal T_tf-|\phi|\ell\|_{V^\theta}
 \le Ae^{-\rho t}\|f\|_{V^\theta},\qquad t\ge0,
\end{equation}
where $\rho=-T^{-1}\log q$ and $A>0$ is independent of $f$.
Since $|\phi(x_\circ)|=1$, $\ell$ is the corresponding limit
in \eqref{eq:both-limits}.

For the positive eigenpair, \eqref{eq:second-domain} ensures that
\eqref{eq:normalized-orbit-convergence} holds for every
$f\in\operatorname{USC}_{V^\theta}(D)$, so $\mathcal C$ is finite everywhere.
To prove part~\ref{itm:coincident-limits}, suppose that
$\lambda_{\mathcal T}^-=\lambda_{\mathcal T}$.
Then $\mathcal C^-=\mathcal C$ by \eqref{eq:both-limits}, and
\eqref{eq:original-critical-eigenpair} gives
$\mathcal C(\phi_{\mathcal T}^-)=-1$.
Applying \eqref{eq:normalized-orbit-convergence} for the positive eigenpair
with $f=\phi_{\mathcal T}^-$ yields
\[
 \|\phi_{\mathcal T}^-+\phi_{\mathcal T}\|_{V^\theta}
 \le Ae^{-\rho t}\|\phi_{\mathcal T}^-\|_{V^\theta},
 \qquad t\ge0.
\]
Letting $t\to\infty$ gives $\phi_{\mathcal T}^-=-\phi_{\mathcal T}$.

We turn to part~\ref{itm:negative-domain} and suppose that
$\lambda_{\mathcal T}^->\lambda_{\mathcal T}$.
Set $\phi=\phi_{\mathcal T}^-$ and $g=f/|\phi|$.
By \eqref{eq:weighted-normalization} and
\eqref{eq:normalized-orbit-convergence} for the positive eigenpair,
\[
 e^{-(\lambda_{\mathcal T}^--\lambda_{\mathcal T})t}|\phi|F_t^\phi g
 =e^{\lambda_{\mathcal T}t}\mathcal T_tf
 \longrightarrow \phi_{\mathcal T}\mathcal C(f)
 \quad\text{in }\|\cdot\|_{V^\theta}.
\]
Since Lemma~\ref{lem:orbit-estimates}\ref{itm:orbit-lower-bound}
bounds $F_t^\phi g(x_\circ)$ from below uniformly in $t$,
evaluating this convergence at $x_\circ$ gives $\mathcal C(f)\ge0$.
If $\mathcal C(f)>0$, then $F_t^\phi g(x_\circ)\to+\infty$,
so $\mathcal C^-(f)=+\infty$.
If $\mathcal C(f)=0$, the preceding convergence implies $g\in E$
by \eqref{eq:second-domain}. Hence
\eqref{eq:normalized-orbit-convergence} for the negative eigenpair
gives both the finiteness of $\mathcal C^-(f)$ and the uniform bound
in \eqref{eq:negative-finiteness}, proving the equivalences.

It remains to verify the asserted properties of the two functionals.
Having established the existence of both limits in \eqref{eq:both-limits},
we obtain monotonicity and sublinearity directly from \ref{V1}.
For continuous payoffs, \eqref{eq:strict-limit-signs} follows from
Lemma~\ref{lem:orbit-estimates}\ref{itm:sign-advance} and monotonicity.
For any nonzero nonpositive $f\in\operatorname{USC}_{V^\theta}(D)$,
upper semicontinuity yields a nonzero $u\in C_c(D)$ with $0\le u\le-f$.
Thus $-\infty<\mathcal C^-(f)\le\mathcal C^-(-u)<0$.
In particular, when $\lambda_{\mathcal T}^->\lambda_{\mathcal T}$,
every such $f$ satisfies all three conditions in
\eqref{eq:negative-finiteness}.
\end{proof}

The following theorem establishes the long-term asymptotics of $\mathcal T_t f$ in terms of the eigenpairs in \eqref{eq:original-critical-eigenpair}.

\begin{theorem}\label{thm:weighted-long-term-convergence}
There exist $A_+,\rho_+>0$ such that for every $f\in\operatorname{USC}_{V^\theta}(D)$,
\begin{equation}\label{eq:original-long-term-convergence}
 \|e^{\lambda_{\mathcal T}t}\mathcal T_tf-\phi_{\mathcal T}\mathcal C(f)\|_{V^\theta}
 \le A_+e^{-\rho_+t}\|f\|_{V^\theta},\qquad t\ge0.
\end{equation}
For the payoffs in \eqref{eq:strict-limit-signs}, the leading terms are as follows.
\begin{enumerate}[resultparts]
\item\label{itm:common-rate}
If $\lambda_{\mathcal T}^-=\lambda_{\mathcal T}$, nonnegative and nonpositive
payoffs share the same long-term discount rate $\lambda_{\mathcal T}$.
For both signs, the limit in
\eqref{eq:original-long-term-convergence} is a nonzero multiple of $\phi_{\mathcal T}$.
\item\label{itm:distinct-rates}
If $\lambda_{\mathcal T}^->\lambda_{\mathcal T}$, the limit in
\eqref{eq:original-long-term-convergence} is a positive multiple of
$\phi_{\mathcal T}$ for $f\ge0$. For $f\le0$, we have $\mathcal C(f)=0$,
and normalization at rate $\lambda_{\mathcal T}^-$ gives a positive multiple
of $\phi_{\mathcal T}^-$. More precisely,
\begin{equation}\label{eq:negative-weighted-limit}
 \|e^{\lambda_{\mathcal T}^-t}\mathcal T_tf+\phi_{\mathcal T}^-\mathcal C^-(f)\|_{V^\theta}
 \le A_-e^{-\rho_-t}\|f\|_{V^\theta},\qquad t\ge0,
\end{equation}
where $A_-,\rho_->0$ are independent of $f$.
\end{enumerate}
In either case, for $f$ as in \eqref{eq:strict-limit-signs} and the
eigenpair $(\lambda,\phi)$ of the same sign,
\begin{equation}\label{eq:payoff-logarithmic-growth}
 \phi\,\mathcal T_tf>0\quad(t>0),\qquad
 \lim_{t\to\infty}-t^{-1}\log|\mathcal T_tf(x)|=\lambda
 \quad\text{locally uniformly in }x\in D.
\end{equation}
\end{theorem}

\begin{proof}
As shown in the proof of Lemma~\ref{lem:limiting-functionals},
\eqref{eq:normalized-orbit-convergence} holds for the positive eigenpair
for every $f\in\operatorname{USC}_{V^\theta}(D)$, yielding
\eqref{eq:original-long-term-convergence}.
When $\lambda_{\mathcal T}^->\lambda_{\mathcal T}$, the same estimate
holds for the negative eigenpair whenever $\mathcal C(f)=0$,
and hence for every nonpositive $f$ by \eqref{eq:negative-finiteness}.
This gives \eqref{eq:negative-weighted-limit}.
The assertions concerning the leading terms in
parts~\ref{itm:common-rate} and~\ref{itm:distinct-rates} now follow from
\eqref{eq:strict-limit-signs} and
Lemma~\ref{lem:limiting-functionals}\ref{itm:coincident-limits}--\ref{itm:negative-domain}.

It remains to prove \eqref{eq:payoff-logarithmic-growth}.
The strict sign of $\mathcal T_tf$ follows from
Lemma~\ref{lem:local-positivity}, using $f\le-u$ as in the proof of
Lemma~\ref{lem:limiting-functionals} when $f\le0$.
In either case, the convergence in \eqref{eq:original-long-term-convergence}
or \eqref{eq:negative-weighted-limit} is locally uniform, and the limit
is bounded away from zero in absolute value on each compact subset of $D$.
Taking logarithms of the absolute values and dividing by $t$ gives
\eqref{eq:payoff-logarithmic-growth}.
\end{proof}

\begin{remark}\label{rem:second-eigenvalue}
If $\lambda_{\mathcal T}^->\lambda_{\mathcal T}$, then $\lambda_{\mathcal T}^-$
is the second smallest distinct real eigenvalue of $\mathcal T$ on
$\operatorname{USC}_{V^\theta}(D)$, even when eigenfunctions may change sign.
Indeed, for any signed payoff $f$ with $\mathcal C(f)\ne0$,
\eqref{eq:original-long-term-convergence} gives
$-t^{-1}\log|\mathcal T_tf(x)|\to\lambda_{\mathcal T}$.
If $\mathcal C(f)=0$, then \eqref{eq:negative-finiteness} gives
$\liminf_{t\to\infty}-t^{-1}\log|\mathcal T_tf(x)|\ge\lambda_{\mathcal T}^-$,
with $-\log0=+\infty$.
If also $\mathcal C^-(f)\ne0$, the limit exists and equals
$\lambda_{\mathcal T}^-$ by \eqref{eq:second-domain} and \eqref{eq:normalized-orbit-convergence}.
Thus, if $\mathcal T_tf=e^{-\mu t}f$ for all $t\ge0$, evaluation at any
$x$ with $f(x)\ne0$ gives $\mu=\lambda_{\mathcal T}$ or
$\mu\ge\lambda_{\mathcal T}^-$. Both rates are attained by \eqref{eq:original-critical-eigenpair}.
\end{remark}

As a consequence of Theorem~\ref{thm:weighted-long-term-convergence}, we obtain the uniqueness of the normalized positive and negative eigenfunctions in the weighted spaces.

\begin{corollary}\label{cor:critical-eigenpair-uniqueness}
Each eigenpair in \eqref{eq:original-critical-eigenpair} is unique in
$\mathbb R\times C_{V^\theta}(D)$ with the indicated sign and normalization.
\end{corollary}
\begin{proof}
For any such eigenfunction, \eqref{eq:payoff-logarithmic-growth} identifies
its eigenvalue. The normalization at $x_\circ$ then identifies the eigenfunction
by \eqref{eq:original-long-term-convergence} or \eqref{eq:negative-weighted-limit}.
\end{proof}

For the positive eigenpair in \eqref{eq:original-critical-eigenpair},
we write \eqref{eq:weighted-normalization} as
\begin{equation}\label{eq:critical-transform}
 \mathcal Q_t g:=F_t^{\phi_{\mathcal T}}g
 =\frac{e^{\lambda_{\mathcal T}t}}{\phi_{\mathcal T}}
   \mathcal T_t(\phi_{\mathcal T}g),
 \qquad g\in\operatorname{USC}_{V^\theta/\phi_{\mathcal T}}(D).
\end{equation}
For every $f\in\operatorname{USC}_{V^\theta}(D)$, \eqref{eq:original-long-term-convergence} and \eqref{eq:critical-transform} give
\begin{align}
 \mathcal T_t f
 &=e^{-\lambda_{\mathcal T}t}\phi_{\mathcal T}\,
   \mathcal Q_t(f/\phi_{\mathcal T}),\qquad t\ge0,
 \label{eq:original-exact-critical-factorization}\\
 \mathcal Q_t(f/\phi_{\mathcal T})
 &\longrightarrow\mathcal C(f)
 \quad\text{in }\|\cdot\|_{V^\theta/\phi_{\mathcal T}}
 \quad\text{as }t\to\infty.
 \label{eq:normalized-functional}
\end{align}
These properties motivate the following definition.

\begin{definition}\label{def:long-term-decomposition}
Let $\lambda\in\mathbb R$, $0<\phi\in C(D)$ with $\phi(x_\circ)=1$, and
let $\mathcal K=(\mathcal K_t)_{t\ge0}$ act on $\operatorname{USC}_{V^\theta/\phi}(D)$.
We call $(\lambda,\phi,\mathcal K)$ a \emph{long-term decomposition} of $\mathcal T$
if some nonzero \emph{limiting functional}
$\mathcal E:\operatorname{USC}_{V^\theta}(D)\to\mathbb R$ satisfies, for every
$f\in\operatorname{USC}_{V^\theta}(D)$,
\begin{equation}\label{eq:long-term-decomposition-identity}
 \mathcal T_tf=e^{-\lambda t}\phi\,\mathcal K_t(f/\phi)\ (t\ge0),\quad
 \mathcal K_t(f/\phi)\to\mathcal E(f)\ \text{locally uniformly as }t\to\infty.
\end{equation}
\end{definition}

The next corollary shows that the normalization $\phi(x_\circ)=1$ in Definition~\ref{def:long-term-decomposition} makes the long-term decomposition unique.

\begin{corollary}\label{cor:long-term-decomposition}\label{thm:critical-eigenpair}
The triple $(\lambda_{\mathcal T},\phi_{\mathcal T},\mathcal Q)$ in
\eqref{eq:critical-transform} is the unique long-term decomposition of
$\mathcal T$ on $\operatorname{USC}_{V^\theta}(D)$, with limiting functional $\mathcal C$.
\end{corollary}
\begin{proof}
Equations~\eqref{eq:original-exact-critical-factorization} and \eqref{eq:normalized-functional}
give existence since $\mathcal C(\phi_{\mathcal T})=1$ by
\eqref{eq:original-critical-eigenpair} and \eqref{eq:both-limits}.
In \eqref{eq:long-term-decomposition-identity}, $\lambda<\lambda_{\mathcal T}$
would give $\mathcal E=0$ by \eqref{eq:original-long-term-convergence},
while $\lambda>\lambda_{\mathcal T}$ would give divergence at $x_\circ$
for $f=\phi_{\mathcal T}$ by \eqref{eq:original-critical-eigenpair}.
Thus $\lambda=\lambda_{\mathcal T}$ and $\phi\mathcal E(f)=\phi_{\mathcal T}\mathcal C(f)$.
Evaluating at $x_\circ$ and then taking $f=\phi_{\mathcal T}$ gives
$\mathcal E=\mathcal C$ and $\phi=\phi_{\mathcal T}$.
Now \eqref{eq:long-term-decomposition-identity} gives $\mathcal K=\mathcal Q$.
\end{proof}

\section{Decomposition of a common stochastic discount factor}
\label{sec:residual-factors}

In Section~\ref{sec:long-term-decomposition}, we established the model-free Hansen--Scheinkman decomposition directly from the valuation semigroup $\mathcal T$, without specifying an underlying stochastic model.
We now start with a given family of probability measures and a common stochastic discount factor $\mathsf S$ that together represent $\mathcal T$ as in \eqref{eq:sdf-representation} below.
Our objective is to derive a decomposition of $\mathsf S$ from that of $\mathcal T$, thereby extending the time-homogeneous case of \citet{qin2017long} to markets with model uncertainty.

\subsection{Stochastic realizations of a dynamic sublinear valuation}
\label{subsec:sdf-realizations}

\begin{definition}\label{def:sdf-realization}
Let $\mathcal T$ be a dynamic sublinear valuation.
A tuple
\[
 (\Omega_*,\mathcal F,(\mathscr P_x)_{x\in D},(\mathcal F_t^0)_{t\ge0},
                 (\vartheta_t)_{t\ge0},X,\mathsf{S})
\]
is a \emph{stochastic realization} of $\mathcal T$ if the following conditions hold.
\begin{enumerate}[resultparts]
\item\label{itm:sdf-realization-space}
$(\Omega_*,\mathcal F)$ is a standard Borel space and $(\mathcal F_t^0)_{t\ge0}$
is a raw filtration of countably generated sub-$\sigma$-fields of $\mathcal F$.
\item
For each $x\in D$, $\mathscr P_x$ is a nonempty set of probability measures
on $(\Omega_*,\mathcal F)$ with $\mathbb P(X_0=x)=1$ for every
$\mathbb P\in\mathscr P_x$. The graph of $x\mapsto\mathscr P_x$ is analytic.
\item\label{itm:sdf-realization-processes}
The state $X$ and the discount factor $\mathsf{S}$ are adapted to $(\mathcal F_t^0)$
and take values in $\widehat D$ and $[0,\infty)$, respectively.
Set $\tau_{\mathrm{exp}}:=\lim_n\inf\{t\ge0:X_t\notin D_n\}$.
The state is continuous before $\tau_{\mathrm{exp}}$ and is absorbed at
$\Delta$ from $\tau_{\mathrm{exp}}$ onward. If $\tau_{\mathrm{exp}}<\infty$,
$X_t$ leaves every compact subset of $D$ as $t\uparrow\tau_{\mathrm{exp}}$.
The discount factor starts at one, is strictly positive and continuous before
$\tau_{\mathrm{exp}}$, and is zero thereafter. For every $t\ge0$ and $x\in D$,
$\sup_{\mathbb P\in\mathscr P_x}\mathbb E^{\mathbb P}[\mathsf{S}_t]\le1$.
\item\label{itm:sdf-realization-restarts}
For $s\ge0$, the shift $\vartheta_s:\Omega_*\to\Omega_*$ is measurable,
$\vartheta_0=\mathrm{id}$, and $\vartheta_{s+u}=\vartheta_u\circ\vartheta_s$
on $\{X_{s+u}\in D\}$ for $u\ge0$. On $\{X_s\in D\}$,
\begin{equation}\label{eq:sdf-shift}
 X_u\circ\vartheta_s=X_{s+u},\qquad
 \mathsf{S}_u\circ\vartheta_s=\mathsf{S}_{s+u}/\mathsf{S}_s,\qquad u\ge0 .
\end{equation}
Moreover, for each $x\in D$, $\mathbb P\in\mathscr P_x$, and deterministic $s\ge0$,
the following conditions hold in the raw filtration.
\begin{enumerate}[label=(\alph*),leftmargin=*]
\item The conditional law of $\vartheta_s$ under $\mathbb P$ given
$\mathcal F_s^0$ belongs to $\mathscr P_{X_s}$, $\mathbb P$-almost surely on
$\{X_s\in D\}$.
\item For every $\mathcal F_s^0$-measurable probability kernel $\nu$ with
$\nu(\omega)\in\mathscr P_{X_s(\omega)}$ for $\mathbb P$-almost every
$\omega$ in $\{X_s\in D\}$, there is a $\mathbb Q\in\mathscr P_x$ agreeing
with $\mathbb P$ on $\mathcal F_s^0$ whose conditional law of $\vartheta_s$
given $\mathcal F_s^0$ equals $\nu$ almost surely on that event.
\end{enumerate}
\item
For every $t\ge0$, $x\in D$, and $f\in\operatorname{USC}_b(D)$,
\begin{equation}\label{eq:sdf-representation}
 \mathcal T_t f(x)=\sup_{\mathbb P\in\mathscr P_x}\mathbb E^{\mathbb P}[\mathsf{S}_t f(X_t)] .
\end{equation}
Here and below, we extend state payoffs by zero at $\Delta$.
If a price is defined only when $X_t\in D$, we interpret any product involving that price as zero on $\{t\ge\tau_{\mathrm{exp}}\}$.
\end{enumerate}
\end{definition}

Fix a stochastic realization of $\mathcal T$ and $x\in D$.
For $\mathbb P\in\mathscr P_x$ and $s\ge0$, write
\[
\mathscr P_x(s,\mathbb P):=\{\mathbb Q\in\mathscr P_x:\mathbb Q=\mathbb P\text{ on }\mathcal F_s^0\},\qquad\mathcal F_s:=\bigcap_{u>s}\mathcal F_u^0.
\]
The following definition is motivated by \citet[Proposition~3.4]{soner2011martingale}
and \citet[Section~4]{nutzsoner2012superhedging}.

\begin{definition}\label{def:sdf-nonlinear-martingale}
Write
$\mathcal E^{\mathscr P_x}[Z]:=\sup_{\mathbb P\in\mathscr P_x}\mathbb E^{\mathbb P}[Z]$.
Consider a process $Y$ with $\mathcal E^{\mathscr P_x}[|Y_t|]<\infty$
for every $t\ge0$. For each $s\ge0$ and $\mathbb P\in\mathscr P_x$,
suppose that $Y_s$ has an $\mathcal F_s^0$-measurable version common to
all $\mathbb Q\in\mathscr P_x(s,\mathbb P)$.
We call $Y$ an \emph{$\mathcal E^{\mathscr P_x}$-martingale} if, for
every $\mathbb P\in\mathscr P_x$ and $0\le s\le t$,
\[
 \operatorname*{ess\,sup}_{\mathbb Q\in\mathscr P_x(s,\mathbb P)}
 \mathbb E^{\mathbb Q}[Y_t\mid\mathcal F_s^0]
 =Y_s,\qquad \mathbb P\text{-a.s.}
\]
An $\mathcal E^{\mathscr P_x}$-martingale $Y$ is \emph{symmetric} if
$-Y$ is also an $\mathcal E^{\mathscr P_x}$-martingale.
\end{definition}

Taking $\mathbb Q=\mathbb P$ in Definition~\ref{def:sdf-nonlinear-martingale}
shows that every $\mathcal E^{\mathscr P_x}$-martingale $Y$ admits a supermartingale
version in the raw filtration under each $\mathbb P\in\mathscr P_x$.
A process $Y$ satisfying the integrability and common version requirements
in Definition~\ref{def:sdf-nonlinear-martingale} is a symmetric
$\mathcal E^{\mathscr P_x}$-martingale if and only if it admits a martingale
version in the raw filtration under each such law.
For necessity, apply the preceding argument to $Y$ and $-Y$.
Conversely, the common version of $Y_s$ gives the defining equality for both $Y$ and $-Y$.
For an $\mathcal E^{\mathscr P_x}$-martingale $Y$ with right upper semicontinuous
paths, the supermartingale property extends to $(\mathcal F_s)$. For $0\le s<t$ and $s_j\downarrow s$ with $s<s_j<t$,
the reverse martingale convergence theorem gives
\[
 \mathbb E^{\mathbb P}[Y_t\mid\mathcal F_s]
 =\lim_{j\to\infty}\mathbb E^{\mathbb P}[Y_t\mid\mathcal F_{s_j}^0]
 \le\limsup_{j\to\infty}Y_{s_j}\le Y_s,\qquad\mathbb P\text{-a.s.}
\]

\begin{proposition}\label{prop:sdf-dynamic-valuation}
Fix a stochastic realization of a dynamic sublinear valuation $\mathcal T$.
For every $x\in D$, $t\ge0$ and $f\in\operatorname{USC}_b(D)$, the process
\[
 \bigl(\mathsf{S}_s\mathcal T_{t-s}f(X_s)\bigr)_{0\le s\le t}
\]
is an $\mathcal E^{\mathscr P_x}$-martingale.
\end{proposition}

\begin{proof}
The required integrability follows from
$|\mathsf{S}_s\mathcal T_{t-s}f(X_s)|\le\|f\|_\infty \mathsf{S}_s$
and Definition~\ref{def:sdf-realization}.
For $\mathbb P\in\mathscr P_x$ and $0\le r\le s\le t$, set $g=\mathcal T_{t-s}f$.
By \eqref{eq:sdf-shift} and \eqref{eq:sdf-representation}, the conditioning and
pasting argument in Step~3 of the proof of \citet[Theorem~2.3]{nutz2013constructing} gives
\[
 \operatorname*{ess\,sup}_{\mathbb Q\in\mathscr P_x(r,\mathbb P)}
 \mathbb E^{\mathbb Q}[\mathsf S_s g(X_s)\mid\mathcal F_r^0]
 =\mathsf S_r\mathcal T_{s-r}g(X_r)
 =\mathsf S_r\mathcal T_{t-r}f(X_r),\qquad\mathbb P\text{-a.s.},
\]
where the last equality follows from \ref{V5}.
\end{proof}

\subsection{The robust long bond and the robust long forward valuation}
\label{subsec:proof-long-bonds}

Throughout this subsection and Section~\ref{sec:pricing-applications}, suppose that
Assumptions~\ref{ass:local-specification} and~\ref{ass:long-term} hold and fix a
stochastic realization of $\mathcal T$ as in Definition~\ref{def:sdf-realization}.
Fix $\theta\in(\beta/\alpha,1)$ and let $(\lambda_{\mathcal T},\phi_{\mathcal T})$
be the positive eigenpair in \eqref{eq:original-critical-eigenpair}.

Both \eqref{eq:sdf-representation} and Proposition~\ref{prop:sdf-dynamic-valuation}
extend to $f\in\operatorname{USC}_{V^\theta}(D)$. Indeed, applying the proposition
to $V\wedge n$ at maturity $s$ and using \eqref{eq:valuation-representation},
\eqref{eq:weight-moments} with $\eta=1$ and conditional monotone convergence gives
\[
 \mathbb E^{\mathbb Q}[\mathsf S_s V(X_s)\mid\mathcal F_r^0]
 \le e^{C(s-r)}\mathsf S_r V(X_r),
 \qquad 0\le r\le s,\quad\mathbb Q\in\mathscr P_x.
\]
Taking expectations at $r=0$ gives the moment bound needed to pass to the limit
in \eqref{eq:sdf-representation} by \eqref{eq:weighted-truncation}.
Fix $\mathbb P\in\mathscr P_x$ and $0\le r\le s\le t$. Set
$g=\mathcal T_{t-s}f\in\operatorname{USC}_{V^\theta}(D)$
and apply Proposition~\ref{prop:sdf-dynamic-valuation}
to $g^{(m)}$ at maturity $s$. By the preceding bound and
\eqref{eq:weighted-extension-growth} with $\eta=1$, replacing $g^{(m)}$ by $g$
changes each side of the conditional identity by at most
$e^{C(s-r)}\mathsf S_r V(X_r)\|g-g^{(m)}\|_V$, uniformly over
$\mathbb Q\in\mathscr P_x(r,\mathbb P)$. This bound tends to zero by
\eqref{eq:weighted-truncation}, so \ref{V5} gives the assertion.

Fix $x\in D$ and a nonzero $f\in C_{V^\theta}(D)_+$.
For a claim paying $f(X_T)$ at maturity $T>0$, define its
\emph{normalized robust price} by
\begin{equation}\label{eq:finite-bond-ratios}
 B_t^{T,f}:=\frac{\mathcal T_{T-t}f(X_t)}{\mathcal T_Tf(x)}
              \mathbf1_{\{t<\tau_{\mathrm{exp}}\}},
 \qquad 0\le t\le T.
\end{equation}
The denominator is positive by Lemma~\ref{lem:local-positivity}.
For $f\equiv1$, \eqref{eq:finite-bond-ratios} is the normalized price of a zero-coupon
bond paying one unit on $\{T<\tau_{\mathrm{exp}}\}$.

\begin{corollary}\label{thm:maturity-limits}
For every nonzero $f\in C_{V^\theta}(D)_+$, the prices in
\eqref{eq:finite-bond-ratios} converge to the same process, the \emph{robust long bond},
\begin{equation}\label{eq:long-bond-limits}
 B_t^\infty:=e^{\lambda_{\mathcal T}t}
       \frac{\phi_{\mathcal T}(X_t)}{\phi_{\mathcal T}(x)}
       \mathbf1_{\{t<\tau_{\mathrm{exp}}\}},\qquad t\ge0.
\end{equation}
Along every state path starting at $x$ and for each $0\le h<\tau_{\mathrm{exp}}$,
\[
 \sup_{0\le t\le h}|B_t^{T,f}-B_t^\infty|
 =O\bigl(e^{-\rho_+(T-h)}\bigr)\qquad(T\to\infty),
\]
where $\rho_+$ is as in \eqref{eq:original-long-term-convergence}
and the implicit constant may depend on the path.
\end{corollary}
\begin{proof}
Fix $0\le h<\infty$ and take $T>h$. Write
$R_s=e^{\lambda_{\mathcal T}s}\mathcal T_s f-\mathcal C(f)\phi_{\mathcal T}$.
By \eqref{eq:strict-limit-signs} and \eqref{eq:original-long-term-convergence},
$e^{\lambda_{\mathcal T}T}\mathcal T_T f(x)\to
\mathcal C(f)\phi_{\mathcal T}(x)>0$.
Subtracting the two ratios and applying \eqref{eq:original-long-term-convergence} gives
\begin{align*}
 d_T(h)&:=\sup_{0\le t\le h}
 \left\|\frac{\mathcal T_{T-t}f}{\mathcal T_T f(x)}
 - e^{\lambda_{\mathcal T}t}\frac{\phi_{\mathcal T}}{\phi_{\mathcal T}(x)}
 \right\|_{V^\theta}\\
 &=\sup_{0\le t\le h}
 \frac{e^{\lambda_{\mathcal T}t}}{e^{\lambda_{\mathcal T}T}\mathcal T_T f(x)}
 \left\|R_{T-t}-R_T(x)\frac{\phi_{\mathcal T}}{\phi_{\mathcal T}(x)}\right\|_{V^\theta}
 =O\bigl(e^{-\rho_+(T-h)}\bigr).
\end{align*}
For $h<\tau_{\mathrm{exp}}$, \eqref{eq:finite-bond-ratios} and
\eqref{eq:long-bond-limits} give
$\sup_{t\le h}|B_t^{T,f}-B_t^\infty|\le d_T(h)\sup_{t\le h}V(X_t)^\theta$.
The last supremum is finite by continuity of $X$.
\end{proof}

For $0\le t\le T$ and a bounded $\mathcal F_t^0$-measurable random variable $Y$, we define the \emph{robust forward valuation} of a claim paying $Y$ units of $B_t^{T,f}$ at time $t$ by
\begin{equation}\label{eq:finite-forward-valuation}
 F_{x,t}^{T,f}(Y):=\sup_{\mathbb P\in\mathscr P_x}
       \mathbb E^{\mathbb P}[\mathsf{S}_t B_t^{T,f}Y].
\end{equation}
Set $N_t:=\mathsf S_t B_t^\infty$.
Since $\mathsf S$ is bounded on each $[0,h]$ with $h<\tau_{\mathrm{exp}}$, the deflated prices $\mathsf S_t B_t^{T,f}$ converge to $N_t$ uniformly on $[0,h]$ at the rate in Corollary~\ref{thm:maturity-limits}.
The following corollary shows that $N$ is an $\mathcal E^{\mathscr P_x}$-martingale.
It also identifies the limit of \eqref{eq:finite-forward-valuation} as $T\to\infty$ with the time-zero upper value of a claim paying $Y$ units of $B_t^\infty$ at time $t$.
We call this limit the \emph{robust long forward valuation}.

\begin{corollary}\label{thm:nonlinear-discount-factorization}
Fix $x\in D$ and a nonzero $f\in C_{V^\theta}(D)_+$. The following hold.
\begin{enumerate}[resultparts]
\item\label{itm:sdf-nonlinear-factorization}
The deflated long bond $N$ is an $\mathcal E^{\mathscr P_x}$-martingale and an
$(\mathcal F_t)$-supermartingale under every $\mathbb P\in\mathscr P_x$.
For each such $\mathbb P$ and $0\le s\le t$,
\begin{equation}\label{eq:sdf-conditional-bounds}
 -N_s\,\mathcal Q_{t-s}(-1)(X_s)
 \le \mathbb E^{\mathbb P}[N_t\mid\mathcal F_s]\le N_s,
 \qquad\mathbb P\text{-a.s.}
\end{equation}

\item\label{itm:sdf-forward-valuation-limit}
For every $0<h<\infty$, the valuations in \eqref{eq:finite-forward-valuation}
satisfy
\begin{equation}\label{eq:forward-valuation-limit}
 \begin{gathered}
 \sup_{0\le t\le h}\sup_{|Y|\le1}
 \bigl|F_{x,t}^{T,f}(Y)-F_{x,t}^\infty(Y)\bigr|
 =O\bigl(e^{-\rho_+(T-h)}\bigr)\qquad(T\to\infty),\\
 F_{x,t}^\infty(Y):=\sup_{\mathbb P\in\mathscr P_x}
     \mathbb E^{\mathbb P}[N_tY],
 \end{gathered}
\end{equation}
where for each $t$ the inner supremum ranges over
$\mathcal F_t^0$-measurable claims with $|Y|\le1$.
The implicit constant may depend on $x$, $f$, and $h$.

\item\label{itm:sdf-forward-state-payoffs}
On state payoffs, the robust long forward valuation agrees with the
normalized valuation semigroup $\mathcal Q$ defined in \eqref{eq:critical-transform}.
For every $g\in\operatorname{USC}_{V^\theta/\phi_{\mathcal T}}(D)$,
the formula for $F_{x,t}^\infty$ in \eqref{eq:forward-valuation-limit}
extends to $Y=g(X_t)$ and gives
\begin{equation}\label{eq:sdf-critical-representation}
 F_{x,t}^\infty(g(X_t))
 =\sup_{\mathbb P\in\mathscr P_x}\mathbb E^{\mathbb P}[N_tg(X_t)]
 =\mathcal Q_tg(x).
\end{equation}
\end{enumerate}
\end{corollary}

\begin{proof}
Apply Proposition~\ref{prop:sdf-dynamic-valuation} as extended above to
$\phi_{\mathcal T}$ and $-\phi_{\mathcal T}$ with maturity $t$.
For $\phi_{\mathcal T}$, multiplication by
$e^{\lambda_{\mathcal T}t}/\phi_{\mathcal T}(x)$ gives the
$\mathcal E^{\mathscr P_x}$-martingale $N$ by
\eqref{eq:original-critical-eigenpair} and \eqref{eq:long-bond-limits}.
For either sign, the process in Proposition~\ref{prop:sdf-dynamic-valuation}
has right upper semicontinuous paths by
\ref{V4} in Proposition~\ref{prop:weighted-extension}\ref{itm:weighted-axioms}
and Definition~\ref{def:sdf-realization}\ref{itm:sdf-realization-processes}. Thus the observation preceding
Proposition~\ref{prop:sdf-dynamic-valuation} gives the supermartingale
inequalities under each law in $(\mathcal F_s)$. Applying them between
$s$ and $t$ and using \eqref{eq:critical-transform} gives the upper and
lower bounds in \eqref{eq:sdf-conditional-bounds}, respectively, proving
part~\ref{itm:sdf-nonlinear-factorization}.

For part~\ref{itm:sdf-forward-valuation-limit}, take $T\ge h$ and use
$d_T(h)$ from the proof of Corollary~\ref{thm:maturity-limits}.
By \eqref{eq:finite-forward-valuation}, \eqref{eq:sdf-representation}
and \eqref{eq:weighted-extension-growth},
\[
 \sup_{0\le t\le h}\sup_{|Y|\le1}
 \bigl|F_{x,t}^{T,f}(Y)-F_{x,t}^\infty(Y)\bigr|
 \le d_T(h)\sup_{0\le t\le h}\mathcal T_t V^\theta(x)
 \le d_T(h)e^{\theta Ch}V(x)^\theta.
\]
The bound on $d_T(h)$ gives \eqref{eq:forward-valuation-limit}.
Finally, applying \eqref{eq:sdf-representation} to $\phi_{\mathcal T}g$
gives \eqref{eq:sdf-critical-representation} by \eqref{eq:long-bond-limits}
and \eqref{eq:critical-transform}, proving part~\ref{itm:sdf-forward-state-payoffs}.
\end{proof}

In the single-model setting of \citet{qin2017long}, \eqref{eq:forward-valuation-limit} with $f\equiv1$ recovers the convergence of the $T$-forward measures to the long forward measure in total variation on each $\mathcal F_t^0$.
Turning now to the stochastic discount factor, we substitute \eqref{eq:long-bond-limits} into $N=\mathsf S B^\infty$ to obtain the following robust HS decomposition.

\begin{corollary}\label{cor:robust-sdf-factorization}
The common stochastic discount factor satisfies
\begin{equation}\label{eq:nonlinear-discount-factorization}
 \mathsf{S}_t=\frac{N_t}{B_t^\infty}
    =e^{-\lambda_{\mathcal T}t}
      \frac{\phi_{\mathcal T}(x)}{\phi_{\mathcal T}(X_t)}N_t,
 \qquad 0\le t<\tau_{\mathrm{exp}}.
\end{equation}
\end{corollary}

\begin{remark}\label{rem:sdf-symmetry-rates}
For each $x\in D$, $N$ is symmetric if and only if
$\lambda_{\mathcal T}^-=\lambda_{\mathcal T}$.
Indeed, by Corollary~\ref{thm:nonlinear-discount-factorization}\ref{itm:sdf-nonlinear-factorization},
$N$ is a supermartingale starting at one under each law. Hence it is a martingale
under every law if and only if
\[
 -\mathcal Q_t(-1)(x)=\inf_{\mathbb P\in\mathscr P_x}\mathbb E^{\mathbb P}[N_t]=1
 \qquad\text{for all }t\ge0,
\]
where the first equality follows from \eqref{eq:sdf-critical-representation}.
If the eigenvalues coincide, the second equality follows from
Lemma~\ref{lem:limiting-functionals}\ref{itm:coincident-limits},
\eqref{eq:original-critical-eigenpair} and \eqref{eq:critical-transform}.
Otherwise, Lemma~\ref{lem:limiting-functionals}\ref{itm:negative-domain}
gives $\mathcal C(-\phi_{\mathcal T})=0$,
so \eqref{eq:normalized-functional} gives $\mathcal Q_t(-1)(x)\to0$.
\end{remark}

\section{Further decomposition of the nonlinear martingale}\label{sec:pricing-applications}

We retain the assumptions of Section~\ref{subsec:proof-long-bonds}.
Recall that the process $N$ in \eqref{eq:nonlinear-discount-factorization} determines the robust long forward valuation through \eqref{eq:forward-valuation-limit} but need not be a martingale under every model.
This section characterizes when $N$ admits a common factorization $N=Me^{-K}$ on $[0,\tau_{\mathrm{exp}})$, where $M$ is a strictly positive local martingale under each model and $K$ is nondecreasing.
It also determines when $M$ can serve as a density process for a change of measure under every model.

\subsection{Aggregation of the factors}
\label{subsec:lawwise-factors}

We first factor $N$ under each $\mathbb P\in\mathscr P_x$ separately,
using the usual $\mathbb P$-augmentation of $(\mathcal F_t)_{t\ge0}$.

\begin{proposition}\label{prop:sdf-model-factors}
For every $x\in D$ and $\mathbb P\in\mathscr P_x$ there is a unique
decomposition
\begin{equation}\label{eq:lawwise-product-decomposition}
 N_t=\mathsf{S}_tB_t^\infty=M_t^{\mathbb P}e^{-K_t^{\mathbb P}},
 \qquad M_0^{\mathbb P}=1,\quad K_0^{\mathbb P}=0,
 \qquad t<\tau_{\mathrm{exp}},
\end{equation}
where $M^{\mathbb P}$ is a strictly positive continuous local
$\mathbb P$-martingale and $K^{\mathbb P}$ is continuous, adapted and
nondecreasing. Uniqueness holds up to indistinguishability under
$\mathbb P$ before $\tau_{\mathrm{exp}}$.
\end{proposition}

\begin{proof}
Fix $\mathbb P\in\mathscr P_x$.
By Corollaries~\ref{thm:maturity-limits}
and~\ref{thm:nonlinear-discount-factorization}\ref{itm:sdf-nonlinear-factorization}, $N$ is a $\mathbb P$-supermartingale
that is strictly positive and continuous on $[0,\tau_{\mathrm{exp}})$.
On this interval, write its continuous Doob--Meyer decomposition as
\begin{equation}\label{eq:pair-doob-meyer}
 N=1+\mathcal M^{\mathbb P}-J^{\mathbb P},
\end{equation}
where $\mathcal M^{\mathbb P}$ is a local martingale and $J^{\mathbb P}$
is predictable and nondecreasing, both starting at zero.
By \eqref{eq:pair-doob-meyer}, the stochastic logarithm of $N$
is the sum of a continuous local martingale and a continuous nonincreasing
process. Taking its stochastic exponential gives \eqref{eq:lawwise-product-decomposition}.
Uniqueness follows from \citet[Proposition~B.1]{PerkowskiRuf2015Supermartingales},
applied locally before $\tau_{\mathrm{exp}}$.
\end{proof}

Write $\mathcal F_t^*:=\bigcap_{\mathbb P\in\mathscr P_x}(\mathcal F_t\vee\mathcal N^{\mathbb P})$, where $\mathcal N^{\mathbb P}$ consists of the subsets of $\mathcal F$-measurable $\mathbb P$-null sets.
We say that the factors \emph{aggregate} if there exist $(\mathcal F_t^*)$-adapted processes $M$ and $K$ that agree with $M^{\mathbb P}$ and $K^{\mathbb P}$ up to $\mathbb P$-indistinguishability before $\tau_{\mathrm{exp}}$, for every $\mathbb P\in\mathscr P_x$.
Since $N>0$ there, \eqref{eq:lawwise-product-decomposition} shows that aggregation reduces to finding a common version $K$ of the processes $K^{\mathbb P}$. Indeed, $M=Ne^K$ and $K=\log(M/N)$.

\begin{remark}\label{rem:sdf-aggregation-failure}
The factors in \eqref{eq:lawwise-product-decomposition} may fail to aggregate even across two equivalent laws.
In the model of Appendix~\ref{app:sdf-aggregation-failure}, there exist
$\mathbb P_0,\mathbb P_1\in\mathscr P_x$ with $\mathbb P_0\sim\mathbb P_1$ such that
$K_1^{\mathbb P_0}>0$ $\mathbb P_0$-almost surely and
$K_1^{\mathbb P_1}=0$ $\mathbb P_1$-almost surely.
Equivalence rules out a common version of $K^{\mathbb P}$ and hence of $M^{\mathbb P}$.
\end{remark}

To determine when the factors in \eqref{eq:lawwise-product-decomposition} aggregate, we write $K^{\mathbb P}$ as the sum of a process common to all models and a time integral whose integrand may depend on $\mathbb P$.
Aggregation holds precisely when the integrand admits a common predictable version.
We derive this representation by studying the semimartingale decompositions of $\mathsf S_t f(X_t)$ for smooth $f$ and of $\phi_{\mathcal T}(X_t)$.

\paragraph*{The drift of discounted payoffs}
\label{subsec:sdf-characteristics}
We first test \eqref{eq:sdf-representation} against smooth payoffs.
For all sufficiently large $n$, set
\begin{equation}\label{eq:sdf-test-localization}
\gamma_n:=n\wedge\inf\{t:X_t\notin D_n\}
\wedge\inf\{t:\mathsf{S}_t\notin(1/n,n)\}.
\end{equation}
These stopping times satisfy $\gamma_n<\tau_{\mathrm{exp}}$ and increase to $\tau_{\mathrm{exp}}$ as $n\to\infty$.

\begin{lemma}\label{lem:sdf-smooth-test}
For every $\mathbb P\in\mathscr P_x$ and $f\in C_b^\infty(D)$,
\begin{equation}\label{eq:sdf-weighted-smooth-test}
\mathsf{S}_t f(X_t)-f(x)-\int_0^t \mathsf{S}_s G[f](X_s)\,ds
\end{equation}
is a local $\mathbb P$-supermartingale before $\tau_{\mathrm{exp}}$.
\end{lemma}

\begin{proof}
Fix $\mathbb P\in\mathscr P_x$. By \ref{V4}, Proposition~\ref{prop:sdf-dynamic-valuation}
and the observation preceding it,
\[
\mathbb E^{\mathbb P}[\mathsf S_{r+h}f(X_{r+h})\mid\mathcal F_r]
\le\mathsf S_r\mathcal T_h f(X_r).
\]
Taking $f=1$ and using \ref{V2} shows that $\mathsf S$ is a nonnegative supermartingale.
To prove \eqref{eq:sdf-weighted-smooth-test}, we repeat the partition
argument in the proof of Proposition~\ref{prop:recovered-characteristics}.
On $\{r<\gamma_n\}$, the conditional increment bound gains a factor
$\mathsf S_r$, bounded by $n$.
For each endpoint $t$, let $\sigma_m\downarrow\sigma:=t\wedge\gamma_n$
be the first grid points at or after $\sigma$ along nested partitions
containing $t$ with mesh tending to zero.
By optional sampling, $\mathbb E^{\mathbb P}\mathsf S_{\sigma_m}\le\mathbb E^{\mathbb P}\mathsf S_\sigma$.
Continuity at $\sigma<\tau_{\mathrm{exp}}$, Fatou's lemma and Scheff\'e's lemma
give $\mathsf S_{\sigma_m}\to\mathsf S_\sigma$ in $L^1(\mathbb P)$, hence also
$\mathsf S_{\sigma_m}f(X_{\sigma_m})\to\mathsf S_\sigma f(X_\sigma)$ in $L^1(\mathbb P)$.
\end{proof}

The following proposition identifies the coefficients governing the drift of $\mathsf S_t f(X_t)$ for smooth $f$ and relates them to the support correspondence $\mathfrak A_G$ in \eqref{eq:support-correspondence}.

\begin{proposition}\label{prop:sdf-characteristics}
Fix $x\in D$. The following hold before $\tau_{\mathrm{exp}}$.
\begin{enumerate}[resultparts]
\item\label{part:sdf-characteristics-i}
For each $\mathbb P\in\mathscr P_x$, there are continuous local $\mathbb P$-martingales $M^{\mathsf{S},\mathbb P}$ and
$M^{X,\mathbb P}$ starting at zero, and predictable processes
$c^{\mathbb P},\beta^{\mathbb P}$, such that
\begin{equation}\label{eq:sdf-joint-decomposition}
\frac{d\mathsf{S}_t}{\mathsf{S}_t}=c_t^{\mathbb P}\,dt+dM_t^{\mathsf{S},\mathbb P},\qquad X_t=x+\int_0^t\beta_s^{\mathbb P}\,ds+M_t^{X,\mathbb P}.
\end{equation}
\item\label{part:sdf-characteristics-ii}
There are predictable processes $a,q$, common to all $\mathbb P\in\mathscr P_x$, such that
\begin{equation}\label{eq:sdf-recovered-densities}
 a=\frac{d[X]}{dt},\qquad q=\frac{1}{\mathsf{S}}\frac{d[X,\mathsf{S}]}{dt},
 \qquad b^{\mathbb P}:=\beta^{\mathbb P}+q .
\end{equation}
With these versions, under each $\mathbb P\in\mathscr P_x$,
\begin{equation}\label{eq:sdf-recovered-support}
 (c_t^{\mathbb P},b_t^{\mathbb P},a_t)\in\mathfrak A_G(X_t)
 \qquad dt\otimes\mathbb P\text{-almost everywhere}.
\end{equation}
In particular, $c^{\mathbb P}\le0$, and for each $K\Subset D$ there
are $0<\nu_K\le C_K<\infty$, independent of $\mathbb P$, such that
\begin{equation}\label{eq:sdf-recovered-ellipticity}
 \nu_K I_d\le a_t\le C_K I_d\quad\text{on }\{X_t\in K,\ t<\tau_{\mathrm{exp}}\},
 \qquad dt\otimes\mathbb P\text{-almost everywhere}.
\end{equation}
\end{enumerate}
\end{proposition}

\begin{proof}
For part~\ref{part:sdf-characteristics-i}, fix $\mathbb P\in\mathscr P_x$ and
work up to $\gamma_n$ in \eqref{eq:sdf-test-localization}.
By Lemma~\ref{lem:sdf-smooth-test} applied to $\pm f$, $\mathsf S f(X)$ is a
continuous semimartingale whose predictable finite-variation part $V^f$ satisfies
\begin{equation}\label{eq:sdf-finite-variation-bounds}
 -\mathsf S_t G[-f](X_t)\,dt\le dV_t^f\le\mathsf S_t G[f](X_t)\,dt.
\end{equation}
Taking $f=1$ and smooth cutoffs of the coordinates shows that $\mathsf S$
and $\mathsf S X$ are semimartingales. Thus $X=(\mathsf S X)/\mathsf S$
is a continuous semimartingale.
Writing $B$ for the finite-variation part of $X$, It\^o's formula gives
\begin{equation}\label{eq:sdf-finite-variation-formula}
 dV_t^f=f(X_t)\,dV_t^1
 +\nabla f(X_t)^\top\bigl(\mathsf S_t\,dB_t+d[X,\mathsf S]_t\bigr)
 +\tfrac12\mathsf S_t\sum_{i,j}\partial_{ij}f(X_t)\,d[X^i,X^j]_t.
\end{equation}
As in the proof of \ref{part:law-characterization-supermartingale}$\Rightarrow$\ref{part:law-characterization-membership} in Lemma~\ref{lem:law-martingale-characterization},
use tests equal to $1$, $y_i$ and $y_i y_j$ near $\overline D_n$ in succession.
By \eqref{eq:sdf-finite-variation-bounds}--\eqref{eq:sdf-finite-variation-formula},
$dV^1$, $\mathsf S\,dB+d[X,\mathsf S]$ and $d[X]$ are absolutely continuous
with respect to $dt$. Thus $d[X,\mathsf S]\ll dt$ by Kunita--Watanabe,
so $dB\ll dt$. Uniqueness on overlaps gives \eqref{eq:sdf-joint-decomposition}.

For part~\ref{part:sdf-characteristics-ii}, construct $[X]$ and $[X,\mathsf S]$
pathwise as in \citet[Example~2.3]{nutz2012pathwise}.
For any adapted process $R$ with locally absolutely continuous paths under each law,
use the predictable slopes $(R_{k\delta}-R_{(k-1)\delta})/\delta$ on
$(k\delta,(k+1)\delta]$, $k\ge1$, and zero on $[0,\delta]$.
By Lebesgue differentiation, their limit as $\delta=2^{-m}\downarrow0$,
set to zero where no finite limit exists, gives a common predictable version of $dR/dt$.
Applying this construction to both brackets gives \eqref{eq:sdf-recovered-densities}.
Set $a^{-1}=0$ off the positive definite set.
Dividing the upper bound in \eqref{eq:sdf-finite-variation-bounds} by
$\mathsf S_t\,dt$ and using \eqref{eq:sdf-finite-variation-formula} gives
$L^{(c_t^{\mathbb P},b_t^{\mathbb P},a_t)}f(X_t)\le G[f](X_t)$ almost everywhere.
Applying this bound to a countable class with pointwise dense jets as in
\citet[Appendix~B, proof of Proposition~3.1]{ParkCriensPark2026Global},
we obtain \eqref{eq:sdf-recovered-support} by \ref{G1} and \eqref{eq:support-correspondence}.
Lemma~\ref{lem:support-correspondence-properties} and
Assumption~\ref{ass:long-term}\ref{ass:local-specification-local-ellipticity}
give \eqref{eq:sdf-recovered-ellipticity}.
\end{proof}

\paragraph*{The martingale part of the eigenfunction process}
By \eqref{eq:lawwise-product-decomposition}, $-K^{\mathbb P}$ is the
predictable finite-variation part of $\int dN/N$.
To compute it from \eqref{eq:long-bond-limits}, we identify the local
martingale part of $\phi_{\mathcal T}(X)$ and construct a common version
of the integral in \eqref{eq:common-state-integral}.
We use the Borel representative
\begin{equation}\label{eq:sdf-log-gradient}
 \nabla\log\phi_{\mathcal T}(y)
 =\frac{\nabla\phi_{\mathcal T}(y)}{\phi_{\mathcal T}(y)},
\end{equation}
with $\nabla\phi_{\mathcal T}$ equal to the classical gradient at points of
differentiability and zero elsewhere.

\begin{proposition}\label{prop:eigenfunction-martingale}
Fix $x\in D$ and let $M^{X,\mathbb P}$ be as in
Proposition~\ref{prop:sdf-characteristics}\ref{part:sdf-characteristics-i}. The following hold before $\tau_{\mathrm{exp}}$.
\begin{enumerate}[resultparts]
\item\label{item:factor-eigenfunction-martingale}
The function $\phi_{\mathcal T}$ is differentiable Lebesgue-almost everywhere
in $D$. Under each $\mathbb P\in\mathscr P_x$, $\phi_{\mathcal T}(X)$ is a
continuous semimartingale with local martingale part
\begin{equation}\label{eq:phi-martingale-integrand}
 \int_0^\cdot \nabla\phi_{\mathcal T}(X_s)^\top dM_s^{X,\mathbb P}.
\end{equation}
\item\label{item:factor-common-integral}
Under each $\mathbb P\in\mathscr P_x$, $\nabla\log\phi_{\mathcal T}(X)$ is
almost surely locally square-integrable in time and is integrable against $X$.
There is a single $(\mathcal F_t^*)$-adapted process $I^{\phi_{\mathcal T}}$,
constructed from $X$, such that
\begin{equation}\label{eq:common-state-integral}
 I_t^{\phi_{\mathcal T}}=(\mathbb P)\!\int_0^t
   \nabla\log\phi_{\mathcal T}(X_s)^\top dX_s,
 \qquad 0\le t<\tau_{\mathrm{exp}},
\end{equation}
up to indistinguishability under every $\mathbb P\in\mathscr P_x$.
\end{enumerate}
\end{proposition}

\begin{proof}
For $\phi_{\mathcal T}\in C^2(D)$, \eqref{eq:phi-martingale-integrand} follows from \eqref{eq:sdf-joint-decomposition}
by It\^o's formula. As $\phi_{\mathcal T}>0$, $\nabla\log\phi_{\mathcal T}(X)$ is locally bounded.
It\^o's formula for $\log\phi_{\mathcal T}(X)$ gives \eqref{eq:common-state-integral} with
\[
 I_t^{\phi_{\mathcal T}}
 :=\log\frac{\phi_{\mathcal T}(X_t)}{\phi_{\mathcal T}(x)}
 -\frac12\int_0^t
 \operatorname{tr}\!\left(a_sD^2\log\phi_{\mathcal T}(X_s)\right)\,ds,
 \qquad t<\tau_{\mathrm{exp}}.
\]
Since $a$ in \eqref{eq:sdf-recovered-densities} is obtained from $[X]$ pathwise, this formula depends only on $X$.
Appendix~\ref{app:sdf-technical-proofs} proves the general case.
\end{proof}

\paragraph*{A necessary and sufficient condition for aggregation}
We next compare the process $I^{\phi_{\mathcal T}}$ defined in \eqref{eq:common-state-integral} with the stochastic logarithm of $B^\infty$.
To this end, we construct $[B^\infty]$ pathwise as in \citet[Example~2.3]{nutz2012pathwise}.
Since $B_0^\infty=1$, It\^o's formula yields
\begin{equation}\label{eq:long-bond-stochastic-log}
 U_t^B:=\log B_t^\infty
       +\frac12\int_0^t(B_s^\infty)^{-2}\,d[B^\infty]_s
       =\int_0^t\frac{dB_s^\infty}{B_s^\infty},
 \qquad t<\tau_{\mathrm{exp}}.
\end{equation}

\begin{theorem}\label{prop:sdf-lawwise-decomposition}
Fix $x\in D$. For each $\mathbb P\in\mathscr P_x$, the process
$K^{\mathbb P}$ in Proposition~\ref{prop:sdf-model-factors} satisfies,
up to $\mathbb P$-indistinguishability,
\begin{equation}\label{eq:sdf-lawwise-K-state}
 -K_t^{\mathbb P}
 = U_t^B-I_t^{\phi_{\mathcal T}}
   +\int_0^t\!\left(c_s^{\mathbb P}
       +\nabla\log\phi_{\mathcal T}(X_s)^\top b_s^{\mathbb P}\right)\,ds,
 \qquad 0\le t<\tau_{\mathrm{exp}}.
\end{equation}
\Needspace{5\baselineskip}
\noindent Moreover, the following are equivalent.
\begin{enumerate}[resultparts]
\item\label{itm:sdf-lawwise-decomposition-1}
There exists a single $(\mathcal F_t^*)$-predictable process $g$ such
that, for every $\mathbb P\in\mathscr P_x$,
\begin{equation}\label{eq:sdf-common-drift-density}
 g_t=c_t^{\mathbb P}
       +\nabla\log\phi_{\mathcal T}(X_t)^\top b_t^{\mathbb P}
 \qquad dt\otimes\mathbb P\text{-a.e. on }\{t<\tau_{\mathrm{exp}}\}.
\end{equation}

\item\label{itm:sdf-lawwise-decomposition-2}
The decomposition of $\mathsf{S}$ in Corollary~\ref{cor:robust-sdf-factorization} takes the form
\begin{align}\label{eq:sdf-decomposition-final}
 \mathsf{S}_t=e^{-\lambda_{\mathcal T}t}
     \frac{\phi_{\mathcal T}(x)}{\phi_{\mathcal T}(X_t)}
     M_t e^{-K_t},
 \qquad 0\le t<\tau_{\mathrm{exp}},
\end{align}
up to indistinguishability under every $\mathbb P\in\mathscr P_x$,
with a single $(\mathcal F_t^*)$-adapted pair $(M,K)$ satisfying
$M_0=1$ and $K_0=0$. On $[0,\tau_{\mathrm{exp}})$, $M$ is a strictly positive continuous local martingale
under each such law, and $K$ is continuous and nondecreasing.
\end{enumerate}
\end{theorem}

\begin{proof}
We first prove \eqref{eq:sdf-lawwise-K-state}.
Fix $\mathbb P\in\mathscr P_x$ and work on $[0,\tau_{\mathrm{exp}})$.
By \eqref{eq:long-bond-limits}, \eqref{eq:sdf-joint-decomposition}
and \eqref{eq:phi-martingale-integrand}--\eqref{eq:long-bond-stochastic-log},
$U^B$ and $I^{\phi_{\mathcal T}}$ have the same local martingale part
$\int_0^\cdot\nabla\log\phi_{\mathcal T}(X_s)^\top dM_s^{X,\mathbb P}$.
Thus $U^B-I^{\phi_{\mathcal T}}$ has locally finite variation, and
\eqref{eq:sdf-recovered-densities} gives
\[
 \frac{d[\mathsf S,B^\infty]_t}{\mathsf S_t B_t^\infty}
 =\nabla\log\phi_{\mathcal T}(X_t)^\top q_t\,dt.
\]
In the product rule for $N=\mathsf S B^\infty$, this term combines
with the drift of $I^{\phi_{\mathcal T}}$ to replace $\beta^{\mathbb P}$
by $b^{\mathbb P}=\beta^{\mathbb P}+q$. Hence the finite-variation
part of $\int dN/N$ is the right-hand side of \eqref{eq:sdf-lawwise-K-state}.
The time integral there is locally finite by
Proposition~\ref{prop:eigenfunction-martingale}\ref{item:factor-common-integral},
\eqref{eq:sdf-recovered-support} and Lemma~\ref{lem:support-correspondence-properties}.
Comparing with \eqref{eq:lawwise-product-decomposition} proves
\eqref{eq:sdf-lawwise-K-state} and gives
\begin{equation}\label{eq:sdf-lawwise-logarithm}
 M^{\mathbb P}
 =\mathcal E\!\left(M^{\mathsf{S},\mathbb P}
   +\int_0^\cdot \nabla\log\phi_{\mathcal T}(X_s)^\top\,dM_s^{X,\mathbb P}\right).
\end{equation}

To prove that \ref{itm:sdf-lawwise-decomposition-1} implies
\ref{itm:sdf-lawwise-decomposition-2}, let $g$ be an $(\mathcal F_t^*)$-predictable
process satisfying \eqref{eq:sdf-common-drift-density} under every $\mathbb P\in\mathscr P_x$.
Since $I^{\phi_{\mathcal T}}$ and $U^B$ are common by Proposition~\ref{prop:eigenfunction-martingale}\ref{item:factor-common-integral} and
\eqref{eq:long-bond-stochastic-log}, we may define
\[
 K_t:=I_t^{\phi_{\mathcal T}}-U_t^B-\int_0^t g_s\,ds,
 \qquad M_t:=N_t e^{K_t}.
\]
These processes are $(\mathcal F_t^*)$-adapted. Under each
$\mathbb P\in\mathscr P_x$, equations \eqref{eq:sdf-lawwise-K-state}
and \eqref{eq:sdf-common-drift-density} give $K=K^{\mathbb P}$ up to
indistinguishability. Proposition~\ref{prop:sdf-model-factors}
then gives $M=M^{\mathbb P}$ in the same sense. Thus $(M,K)$ has the
properties in \ref{itm:sdf-lawwise-decomposition-2}, and substituting \eqref{eq:long-bond-limits}
into $\mathsf{S}=Me^{-K}/B^\infty$ gives the stated decomposition.

Conversely, suppose that \ref{itm:sdf-lawwise-decomposition-2} holds. Multiplying the
decomposition of $\mathsf{S}$ by $B^\infty$ in \eqref{eq:long-bond-limits} gives
$N=Me^{-K}$ under every $\mathbb P\in\mathscr P_x$. By uniqueness
in Proposition~\ref{prop:sdf-model-factors}, $K=K^{\mathbb P}$ up to
$\mathbb P$-indistinguishability. Hence \eqref{eq:sdf-lawwise-K-state}
gives, under each such law,
\[
 R_t:=I_t^{\phi_{\mathcal T}}-U_t^B-K_t
     =\int_0^t\bigl(c_s^{\mathbb P}+\nabla\log\phi_{\mathcal T}(X_s)^\top b_s^{\mathbb P}\bigr)\,ds.
\]
Applying the construction in the proof of
Proposition~\ref{prop:sdf-characteristics}\ref{part:sdf-characteristics-ii}
to this $(\mathcal F_t^*)$-adapted process gives a single predictable
version $g$ of $dR/dt$ satisfying \eqref{eq:sdf-common-drift-density}.
This proves \ref{itm:sdf-lawwise-decomposition-1}.
\end{proof}

\paragraph*{Verification of the aggregation condition}
We illustrate \eqref{eq:sdf-common-drift-density} for a smooth eigenfunction
and then verify it under volatility uncertainty and under a common pricing condition.

\begin{remark}\label{rem:sdf-smooth-factors}
If $\phi_{\mathcal T}\in C^2(D)$, apply It\^o's formula to \eqref{eq:long-bond-limits}.
By \eqref{eq:sdf-recovered-densities} and \eqref{eq:common-state-integral}--\eqref{eq:long-bond-stochastic-log},
\eqref{eq:sdf-lawwise-K-state} becomes
\[
 -K_t^{\mathbb P}=\int_0^t\!\left(
 \lambda_{\mathcal T}
 +\frac{\operatorname{tr}\!\left(a_sD^2\phi_{\mathcal T}(X_s)\right)}
 {2\phi_{\mathcal T}(X_s)}
 +c_s^{\mathbb P}
 +\nabla\log\phi_{\mathcal T}(X_s)^\top b_s^{\mathbb P}
 \right)ds,\qquad t<\tau_{\mathrm{exp}}.
\]
The first two terms are common to all laws by \eqref{eq:sdf-recovered-densities}, leaving precisely the sum in \eqref{eq:sdf-common-drift-density}.
\end{remark}

\begin{remark}\label{rem:sdf-kim-park}
A common predictable version of the triple in \eqref{eq:sdf-recovered-support} suffices for \eqref{eq:sdf-common-drift-density}.
Consider the model of \citet[Section~6]{KimPark2025} under the conditions in Appendix~\ref{app:kim-park-verification}.
The triple in \eqref{eq:sdf-recovered-support} is a function of $X$ and a common predictable version of $d[B]/dt$,
where $B$ is the driving $G$-Brownian motion.
In the notation of \citet[Theorem~6.3]{KimPark2025}, Proposition~\ref{prop:kim-park-factors} identifies
the eigenpair in \eqref{eq:original-critical-eigenpair} and the factors in \eqref{eq:sdf-decomposition-final} as
\[
 \lambda_{\mathcal T}=-\lambda_{\mathrm{KP}},\qquad
 \phi_{\mathcal T}=e^{u-u(x_\circ)},\qquad
 M=\widetilde M,\qquad K=-L.
\]
\end{remark}

When $X=(X^1,\ldots,X^d)$ in \eqref{eq:sdf-representation} consists of
ex-dividend asset prices, the pricing condition in \eqref{eq:physical-martingale-pricing}
below determines both $c^{\mathbb P}$ and $b^{\mathbb P}$ in \eqref{eq:sdf-common-drift-density}.
Let $B_t^0=\exp(\int_0^t r_s\,ds)$ be the bank account, where $r$ is a common predictable, locally time-integrable short rate, and let $\delta=(\delta^1,\ldots,\delta^d)$ be the common predictable, locally time-integrable vector of cash-dividend rates. 
Suppose that $\mathsf{S}$ prices the bank account and the dividend-paying assets in the sense that, for every $x\in D$ and $\mathbb P\in\mathscr P_x$, the processes
\begin{equation}\label{eq:physical-martingale-pricing}
 \mathsf{S}B^0,\qquad \mathsf{S}X^i+\int_0^\cdot \mathsf{S}_s\delta_s^i\,ds,\qquad 1\le i\le d,
\end{equation}
are local $\mathbb P$-martingales before $\tau_{\mathrm{exp}}$.

\begin{proposition}\label{prop:market-deflator-aggregation}
Under the local martingale condition in \eqref{eq:physical-martingale-pricing},
the factors in Proposition~\ref{prop:sdf-model-factors} admit the common versions
\begin{equation}\label{eq:physical-common-K}
 K_t=I_t^{\phi_{\mathcal T}}-U_t^B
     +\int_0^t\!\bigl[r_s-\nabla\log\phi_{\mathcal T}(X_s)^\top
    (r_sX_s-\delta_s)\bigr]ds,
 \qquad M_t=\mathsf{S}_t B_t^\infty e^{K_t}.
\end{equation}
\end{proposition}
\begin{proof}
By Proposition~\ref{prop:sdf-characteristics},
the drift rates in \eqref{eq:physical-martingale-pricing} are
$\mathsf{S}B^0(c^{\mathbb P}+r)$ and $\mathsf{S}(c^{\mathbb P}X^i+b^{\mathbb P,i}+\delta^i)$.
Their vanishing gives
\begin{equation}\label{eq:physical-recovered-drifts}
 c^{\mathbb P}=-r,\qquad b^{\mathbb P}=rX-\delta,
 \qquad dt\otimes\mathbb P\text{-a.e.}
\end{equation}
Thus \eqref{eq:sdf-common-drift-density} holds with
$g=-r+\nabla\log\phi_{\mathcal T}(X)^\top(rX-\delta)$.
Substituting \eqref{eq:physical-recovered-drifts} into
\eqref{eq:sdf-lawwise-K-state} identifies $K$ in \eqref{eq:physical-common-K},
and Proposition~\ref{prop:sdf-model-factors} gives $M$.
\end{proof}

\subsection{Change of measure and symmetry}
\label{subsec:sdf-symmetry}

Under the equivalent conditions of Theorem~\ref{prop:sdf-lawwise-decomposition}, we now examine whether the common factor $M$ in \eqref{eq:sdf-decomposition-final} defines a change of measure under each $\mathbb P\in\mathscr P_x$.
Fix $x\in D$ and suppose that the equivalent conditions of
Theorem~\ref{prop:sdf-lawwise-decomposition} hold.
Let $(M,K)$ be as in \eqref{eq:sdf-decomposition-final} and set
$M_t=0$ for $t\ge\tau_{\mathrm{exp}}$.
We ask when $M$ can serve as a density process under every $\mathbb P\in\mathscr P_x$.
The following proposition gives such a density process on each finite horizon
by stopping $M$ at the exit time
\[
 \tau_n:=\inf\{t\ge0:X_t\notin D_n\}.
\]

\begin{proposition}\label{prop:sdf-martingale-properties}
For every $n\ge1$, $M^{\tau_n}$ is a symmetric $\mathcal E^{\mathscr P_x}$-martingale.
\end{proposition}

\begin{proof}
Fix $\mathbb P\in\mathscr P_x$. By
Theorem~\ref{prop:sdf-lawwise-decomposition}\ref{itm:sdf-lawwise-decomposition-2},
each $M^{\tau_n}$ is a nonnegative local $\mathbb P$-martingale and hence a supermartingale.
For $s\le t$, conditional Fatou's lemma and $M_t\le\liminf_n M_{t\wedge\tau_n}$
give $\mathbb E^{\mathbb P}[M_t\mid\mathcal F_s]\le M_s$ on $\{s<\tau_{\mathrm{exp}}\}$.
Both sides vanish on $\{s\ge\tau_{\mathrm{exp}}\}$.
Thus $M$ is a supermartingale under each law and $\mathcal E^{\mathscr P_x}[M_t]\le1$.

Fix $T>0$ and put $m_T:=-\mathcal Q_T(-1)$. 
Lemma~\ref{lem:local-positivity} applied to $\phi_{\mathcal T}$ gives
$\mathcal T_T(-\phi_{\mathcal T})<0$.
Thus $m_T$ is strictly positive by \eqref{eq:critical-transform} and
continuous by Proposition~\ref{prop:weighted-normalization}\ref{itm:normalized-continuity}.
By \eqref{eq:sdf-critical-representation} and Corollary~\ref{thm:nonlinear-discount-factorization}\ref{itm:sdf-nonlinear-factorization},
$\mathcal Q_s(-1)\ge-1$. Thus monotonicity and \ref{V5} in
Proposition~\ref{prop:weighted-normalization}\ref{itm:normalized-semigroup} give
\[
 m_T=-\mathcal Q_{T-s}\bigl(\mathcal Q_s(-1)\bigr)
 \le-\mathcal Q_{T-s}(-1),\qquad 0\le s\le T.
\]
On $\{s<\tau_{\mathrm{exp}}\}$, Proposition~\ref{prop:sdf-model-factors},
the monotonicity of $K$ and the lower bound in \eqref{eq:sdf-conditional-bounds} give
\[
 Z_s:=\mathbb E^{\mathbb P}[M_T\mid\mathcal F_s]
 \ge e^{K_s}\mathbb E^{\mathbb P}[N_T\mid\mathcal F_s]
 \ge M_s\,m_T(X_s).
\]
Choose a right-continuous version of $Z$ in the usual augmentation.
By continuity of $M$ and $X$ before $\tau_{\mathrm{exp}}$, the last
bound then holds simultaneously for all such $s$.
For $x\in D_n$ and every stopping time $\sigma\le T\wedge\tau_n$,
\[
 M_\sigma\le\bigl(\min_{\overline D_n}m_T\bigr)^{-1} Z_\sigma.
\]
Since $Z$ is of class~(D) on $[0,T]$, so is $M^{\tau_n}$.
Thus $M^{\tau_n}$ is a true $\mathbb P$-martingale.
If $x\notin D_n$, this is immediate since $\tau_n=0$.

To verify the common version requirement in
Definition~\ref{def:sdf-nonlinear-martingale}, fix $s>0$ and
$\mathbb Q\in\mathscr P_x(s,\mathbb P)$. Under either law,
$(M^{\tau_n},K^{\tau_n})$ on $[0,s]$ has a version adapted to the
raw filtration. Indeed, the initial values are deterministic. At each $r>0$,
take limits of $\mathcal F_u$-measurable versions along rational
$u\uparrow r$, using $\mathcal F_u\subset\mathcal F_r^0$ for $u<r$
and continuity of the stopped processes.
Under the common restriction of the two laws to $\mathcal F_s^0$,
both versions therefore give decompositions of $N^{\tau_n}$.
By the uniqueness argument
in Proposition~\ref{prop:sdf-model-factors}, they are indistinguishable
on $[0,s]$. Hence the version chosen under $\mathbb P$ works for every
$\mathbb Q\in\mathscr P_x(s,\mathbb P)$. Thus each $M^{\tau_n}$ is a
symmetric $\mathcal E^{\mathscr P_x}$-martingale.
Since $\{s<\tau_n\}\in\mathcal F_s^0$ and
\[
 M_s=\lim_{n\to\infty}M_{s\wedge\tau_n}\mathbf1_{\{s<\tau_n\}},
\]
$M_s$ also admits the common version required in
Definition~\ref{def:sdf-nonlinear-martingale}.
\end{proof}

Since $M_0=1$ and $M$ is a supermartingale under each law, the characterization
following Definition~\ref{def:sdf-nonlinear-martingale} now shows that $M$ is a
symmetric $\mathcal E^{\mathscr P_x}$-martingale if and only if
$\mathbb E^{\mathbb P}[M_T]=1$ for every $\mathbb P\in\mathscr P_x$ and $T>0$.
In the linear setting, a positive eigenfunction of the pricing semigroup
gives a true martingale, whereas one of the extended generator may give
only a local martingale \citep[Corollary~6.1 and Proposition~6.2]{hansen2009long}.
Here $N_T\le M_T$, so \eqref{eq:original-critical-eigenpair},
\eqref{eq:sdf-critical-representation} and the supermartingale property of $M$ give
$\sup_{\mathbb P\in\mathscr P_x}\mathbb E^{\mathbb P}[M_T]=1$.
Nevertheless, $M$ can lose mass under an individual law.

\begin{remark}\label{rem:sdf-strict-local}
In the model of Appendix~\ref{app:strict-local}, $X$ is nonexplosive
and the factors in \eqref{eq:lawwise-product-decomposition} aggregate.
Under one admissible law, $M=N$ is a martingale.
Under another law $\mathbb P\in\mathscr P_x$, $M$ is a strict local martingale since
\begin{equation}\label{eq:strict-mass-bound}
 \mathbb E^{\mathbb P}[M_T]\le\frac{4e^{-x/4}}{T}<1
 \qquad\text{for }T>4e^{-x/4}.
\end{equation}
\end{remark}

To quantify this loss, we first change measure at a stopping time.
For $T>0$ and $n$ with $x\in D_n$, set $\sigma_n=T\wedge\tau_n$.
By Proposition~\ref{prop:sdf-martingale-properties}, each
$\mathbb P\in\mathscr P_x$ induces a probability measure on $\mathcal F_T$ via
\begin{equation}\label{eq:sdf-stopped-change}
 \frac{d\mathbb Q_{n,T}^{\mathbb P}}{d\mathbb P}=M_{\sigma_n}.
\end{equation}
We choose $\mathcal F_{\sigma_n}$-measurable versions of $M_{\sigma_n}$ and $K_{\sigma_n}$
under each $\mathbb P$ and use the usual augmentation for optional sampling.
For $R>0$ put
$\eta_R=\inf\{t<\tau_{\mathrm{exp}}:K_t\ge R\}$, with $\inf\varnothing=\infty$.
Continuity and adaptedness make $\eta_R$ a stopping time under each law.
We set $N_{\eta_R}\mathbf1_{\{\eta_R\le T\}}=0$ on $\{\eta_R>T\}$.

The same process $K$ whose aggregation we studied in Section~\ref{subsec:lawwise-factors}
also determines whether $M$ is symmetric.
The following theorem expresses $1-\mathbb E^{\mathbb P}[M_T]$ in terms of
the tails of $K_{\sigma_n}$ under the measures in \eqref{eq:sdf-stopped-change}.

\begin{theorem}\label{thm:sdf-finite-horizon}
For every $T>0$ and $\mathbb P\in\mathscr P_x$,
\begin{align}\label{eq:sdf-mass-loss}
 1-\mathbb E^{\mathbb P}[M_T]
 &=\lim_{n\to\infty}\mathbb Q_{n,T}^{\mathbb P}(\tau_n\le T) \notag\\
 &=\lim_{R\to\infty}\sup_n\mathbb Q_{n,T}^{\mathbb P}(K_{\sigma_n}\ge R)
 =\lim_{R\to\infty} e^R\mathbb E^{\mathbb P}
   [N_{\eta_R}\mathbf1_{\{\eta_R\le T\}}].
\end{align}
In particular, $M$ is a symmetric $\mathcal E^{\mathscr P_x}$-martingale
if and only if, for every $\mathbb P$ and $T$, the distributions of
$K_{\sigma_n}$ under $\mathbb Q_{n,T}^{\mathbb P}$ are tight as $n$ varies.
\end{theorem}

\begin{proof}
By \eqref{eq:sdf-stopped-change},
$\mathbb Q_{n,T}^{\mathbb P}(\tau_n>T)
=\mathbb E^{\mathbb P}[M_T\mathbf1_{\{\tau_n>T\}}]\uparrow
\mathbb E^{\mathbb P}[M_T]$, since $M_T=0$ on $\{\tau_{\mathrm{exp}}\le T\}$.
By \eqref{eq:geometric-lyapunov} and \eqref{eq:sdf-joint-decomposition}--\eqref{eq:sdf-recovered-support}, It\^o's formula makes
$e^{-Ct}\mathsf S_t V(X_t)$ stopped at $\tau_n$ a nonnegative local
supermartingale under every law. Thus \eqref{eq:long-bond-limits} and
$N=\mathsf S B^\infty$ give
\begin{equation}\label{eq:sdf-exit-weight}
 \sup_{\mathbb P\in\mathscr P_x}
 \mathbb E^{\mathbb P}[N_{\sigma_n}\mathbf1_{\{\tau_n\le T\}}]
 \le \frac{e^{(C+\lambda_{\mathcal T})T}V(x)}{\phi_{\mathcal T}(x)}
       \sup_{D\setminus D_n}\frac{\phi_{\mathcal T}}{V}
 =:\varepsilon_n\longrightarrow0
\end{equation}
by Proposition~\ref{prop:critical-eigenpair-existence} and $V\ge1$.
On $\{K_{\sigma_n}<R\}$ we have $M_{\sigma_n}\le e^R N_{\sigma_n}$.
Splitting at $\{\tau_n\le T\}$ and using \eqref{eq:sdf-exit-weight} yields
\[
 \mathbb Q_{n,T}^{\mathbb P}(K_{\sigma_n}<R)
 \longrightarrow
 \mathbb E^{\mathbb P}[M_T\mathbf1_{\{T<\eta_R\}}].
\]
On the complementary event, optional sampling of $M^{\tau_n}$ gives
\[
 \mathbb Q_{n,T}^{\mathbb P}(K_{\sigma_n}\ge R)
 = e^R\mathbb E^{\mathbb P}[N_{\eta_R}\mathbf1_{\{\eta_R\le\sigma_n\}}]
 \uparrow e^R\mathbb E^{\mathbb P}[N_{\eta_R}\mathbf1_{\{\eta_R\le T\}}],
\]
since $K_{\eta_R}=R$ and $\eta_R<\tau_{\mathrm{exp}}$ whenever
$\eta_R<\infty$. Letting $R\to\infty$ proves \eqref{eq:sdf-mass-loss},
as $K_T$ is finite on $\{T<\tau_{\mathrm{exp}}\}$.
The equivalence now follows from the characterization of symmetry
given after Proposition~\ref{prop:sdf-martingale-properties}.
\end{proof}

By \eqref{eq:sdf-mass-loss}, a deterministic bound on $K$ up to each
finite horizon before explosion, possibly depending on the law, suffices
for symmetry. For the law in \eqref{eq:strict-mass-bound}, the distributions of $K_{\sigma_n}$ under
$\mathbb Q_{n,T}^{\mathbb P}$ fail to be tight for $T>4e^{-x/4}$.
Even without symmetry, \eqref{eq:sdf-exit-weight} lets us approximate
\eqref{eq:forward-valuation-limit} uniformly over claims bounded by one
using the measures in \eqref{eq:sdf-stopped-change}.

\begin{corollary}\label{cor:sdf-finite-pricing}
For every $\mathcal F_T^0$-measurable $Y$ with $|Y|\le1$,
\[
 \left|F_{x,T}^\infty(Y)-
 \sup_{\mathbb P\in\mathscr P_x}
 \mathbb E^{\mathbb Q_{n,T}^{\mathbb P}}[e^{-K_{\sigma_n}}Y]\right|
 \le 2\varepsilon_n ,
\]
where $\varepsilon_n$ is given by \eqref{eq:sdf-exit-weight}.
If $M$ is symmetric, the probabilities $d\mathbb Q_T^{\mathbb P}=M_T\,d\mathbb P$
on $\mathcal F_T$ are consistent in $T$ and
\[
 F_{x,T}^\infty(Y)=\sup_{\mathbb P\in\mathscr P_x}
 \mathbb E^{\mathbb Q_T^{\mathbb P}}[e^{-K_T}Y].
\]
\end{corollary}
\begin{proof}
By \eqref{eq:sdf-stopped-change}, the expectation in the first display
equals $\mathbb E^{\mathbb P}[N_{\sigma_n}Y]$.
Since $\{\tau_n\le T\}\in\mathcal F_{\sigma_n}$, optional sampling of
$N$ in Corollary~\ref{thm:nonlinear-discount-factorization}\ref{itm:sdf-nonlinear-factorization}
and \eqref{eq:sdf-exit-weight} give
\[
 \mathbb E^{\mathbb P}|N_{\sigma_n}-N_T|
 \le\mathbb E^{\mathbb P}[(N_{\sigma_n}+N_T)\mathbf1_{\{\tau_n\le T\}}]
 \le 2\varepsilon_n .
\]
Apply \eqref{eq:forward-valuation-limit}. Under symmetry, $M$ is a
martingale under every law and $\mathbb Q_T^{\mathbb P}(T<\tau_{\mathrm{exp}})=1$.
The last identity follows from $N_T=M_Te^{-K_T}$ before explosion.
\end{proof}

The next proposition gives a sufficient condition for symmetry by bounding
the exit probabilities in \eqref{eq:sdf-mass-loss} uniformly over the models.

\begin{proposition}\label{prop:sdf-symmetry-lyapunov}
Suppose that a proper $W\in C^2(D)$ with $W\ge1$ and a constant $C\ge0$
satisfy, for Lebesgue-almost every $y\in D$,
\begin{equation}\label{eq:sdf-tilted-lyapunov}
 \max_{(c,b,a)\in\mathfrak A_G(y)}
 \left\{(b+a\nabla\log\phi_{\mathcal T}(y))^\top\nabla W(y)
 +\tfrac12\operatorname{tr}(aD^2W(y))\right\}\le CW(y).
\end{equation}
Then $M$ is a symmetric $\mathcal E^{\mathscr P_x}$-martingale.
\end{proposition}

\begin{proof}
By \eqref{eq:sdf-joint-decomposition}--\eqref{eq:sdf-recovered-densities}
and \eqref{eq:sdf-lawwise-logarithm},
$d[X,\log M]_t=(q_t+a_t\nabla\log\phi_{\mathcal T}(X_t))\,dt$.
Girsanov's theorem applied to \eqref{eq:sdf-stopped-change} thus
gives covariance rate $a_t$ and drift rate
\begin{equation}\label{eq:sdf-tilted-drift}
 \widehat b_t^{\mathbb P}=b_t^{\mathbb P}+a_t\nabla\log\phi_{\mathcal T}(X_t)
\end{equation}
for $X$ up to $\sigma_n$ under $\mathbb Q_{n,T}^{\mathbb P}$.
Under the equivalent measures constructed in Lemma~\ref{lem:common-integral-localization}, the stopped martingales in that lemma satisfy \eqref{eq:orthogonal-krylov-upper}. Removing the stops shows that $X$ spends zero time in
any given Lebesgue-null set before explosion under $\mathbb P$, hence
also under $\mathbb Q_{n,T}^{\mathbb P}$ by \eqref{eq:sdf-stopped-change}.
Thus
\eqref{eq:sdf-recovered-support} and
\eqref{eq:sdf-tilted-lyapunov}--\eqref{eq:sdf-tilted-drift}
make $e^{-Ct}W(X_t)$ stopped at $\sigma_n$ a nonnegative local
supermartingale under $\mathbb Q_{n,T}^{\mathbb P}$. Consequently,
\[
 \sup_{\mathbb P\in\mathscr P_x}\mathbb Q_{n,T}^{\mathbb P}(\tau_n\le T)
 \le\frac{e^{CT}W(x)}{\inf_{D\setminus D_n}W}\longrightarrow0 .
\]
The conclusion follows from \eqref{eq:sdf-mass-loss}.
\end{proof}

In the model of Remark~\ref{rem:sdf-kim-park}, \eqref{eq:sdf-tilted-lyapunov} holds with $W(y)=1+|y|^2$,
as shown in Appendix~\ref{app:kim-park-verification}.

\begin{remark}\label{rem:model-specific-sdf}
Allow the discount factor in \eqref{eq:sdf-representation} to depend on the model.
Suppose that, with $\mathsf S$ replaced by $\mathsf S^{\mathbb P}$,
Definition~\ref{def:sdf-realization}\ref{itm:sdf-realization-processes} holds
under each $\mathbb P$ and the processes in Proposition~\ref{prop:sdf-dynamic-valuation}
are $(\mathcal F_s)$-supermartingales under that law.
Then \eqref{eq:sdf-conditional-bounds} holds for
$N^{\mathbb P}:=\mathsf S^{\mathbb P}B^\infty$, and the proof of
Theorem~\ref{prop:sdf-lawwise-decomposition} gives \eqref{eq:sdf-lawwise-K-state}
with $q^{\mathbb P}$ computed from $\mathsf S^{\mathbb P}$ in \eqref{eq:sdf-recovered-densities}.
Since $U^B$ and $I^{\phi_{\mathcal T}}$ depend only on $X$,
the $K^{\mathbb P}$ aggregate if and only if \eqref{eq:sdf-common-drift-density} holds.
In that case, $M^{\mathbb P}=N^{\mathbb P}e^K$ need not aggregate.
The argument under each fixed law in the proof of
Proposition~\ref{prop:sdf-martingale-properties} still shows that
$(M^{\mathbb P})^{\tau_n}$ is a martingale. Thus \eqref{eq:sdf-stopped-change}
defines a change of measure with density $M^{\mathbb P}_{\sigma_n}$
regardless of aggregation.
By \eqref{eq:sdf-mass-loss}, $M_T^{\mathbb P}$ itself is a probability density
if and only if the laws of $K^{\mathbb P}_{\sigma_n}$ under
$\mathbb Q_{n,T}^{\mathbb P}$ are tight as $n$ varies.
\end{remark}

\section{Conclusion}\label{sec:conclusion}

We derived the Hansen--Scheinkman decomposition from a dynamic sublinear valuation. Normalization by the positive eigenfunction gives exponential convergence in a weighted norm for signed payoffs, even when the normalized semigroup preserves only nonnegative constants. When the two eigenvalues coincide, ask and bid prices have the same long-term discount rate and a single eigenfunction describes their dependence on the initial state. When the rates differ, the positive and negative eigenpairs determine the leading terms of ask and bid prices, respectively.

In a stochastic realization, normalized prices of nonzero nonnegative continuous payoffs converge exponentially to a common long bond on compact time intervals before explosion. Forward valuations converge exponentially, uniformly over bounded time intervals and claims bounded by one. The discounted long bond $N$ is a nonlinear martingale.
We characterized when it factors across all models into a common local martingale $M$ and a nonincreasing process $e^{-K}$ and identified both factors under a common pricing condition on traded assets.
For each model and horizon $T$, $M_T$ is a probability density precisely when the laws of $K_{T\wedge\tau_n}$ under the measures with densities $M_{T\wedge\tau_n}$ are tight as $n$ varies.

\appendix

\section{Proof of Proposition~\ref{prop:eigenfunction-martingale}}
\label{app:sdf-technical-proofs}

In Section~\ref{subsec:lawwise-factors}, the proof of Theorem~\ref{prop:sdf-lawwise-decomposition} uses \eqref{eq:phi-martingale-integrand}--\eqref{eq:long-bond-stochastic-log}
to show that $U^B-I^{\phi_{\mathcal T}}$ in \eqref{eq:sdf-lawwise-K-state} has locally finite
variation under each law.
For $\phi_{\mathcal T}\in C^2(D)$, \eqref{eq:phi-martingale-integrand} and \eqref{eq:common-state-integral}
follow from It\^o's formula. To prove Proposition~\ref{prop:eigenfunction-martingale} in general, we
deduce almost-everywhere differentiability from \eqref{eq:original-critical-eigenpair}.
After localization and a change of measure,
Lemma~\ref{lem:stopped-eigenfunction-martingale} gives \eqref{eq:phi-martingale-integrand}.
Applying it again under weak limits of finite mixtures of the resulting
joint laws yields Lemma~\ref{lem:common-integral-compactness}.
In Lemma~\ref{lem:common-integral-smooth-approximation}, Sion's minimax
theorem gives smooth approximations to $\nabla\phi_{\mathcal T}$ with
uniform control of \eqref{eq:direct-gradient-error}. The corresponding
pathwise integrals yield a common version in \eqref{eq:common-state-integral}.

\subsection{The local martingale part of the eigenfunction process}
\label{subsec:stopped-eigenfunction}

We first derive two inequalities for $\phi_{\mathcal T}$ from
\eqref{eq:original-critical-eigenpair}. We use them both to obtain
almost-everywhere differentiability and to estimate the size of
$\nabla\phi_{\mathcal T}$ in Lemma~\ref{lem:eigenfunction-gradient-on-balls}.

\begin{lemma}\label{lem:eigenfunction-pucci-differentiability}
For each relatively compact open set $U\Subset D$, there exist
$0<\nu\le\Lambda$ and $B,C_0\ge0$ such that for every $y\in U$
and every $q$ of class $C^2$ near $y$,
\begin{equation}\label{eq:eigenfunction-pucci}
\begin{aligned}
 \inf_{\nu I\le a\le\Lambda I}\frac12\operatorname{tr}(aD^2q(y))
       -B|\nabla q(y)| &\le C_0 &&\text{if $q$ touches $\phi_{\mathcal T}$ from below at $y$},\\
 \sup_{\nu I\le a\le\Lambda I}\frac12\operatorname{tr}(aD^2q(y))
       +B|\nabla q(y)| &\ge-C_0 &&\text{if $q$ touches $\phi_{\mathcal T}$ from above at $y$}.
\end{aligned}
\end{equation}
In particular, $\phi_{\mathcal T}$ is differentiable Lebesgue-almost
everywhere in $D$.
\end{lemma}

\begin{proof}
For this proof we work on the canonical space introduced in Section~\ref{sec:preliminaries}. Fix $y\in U$ and write $(\lambda,\phi)=(\lambda_{\mathcal T},\phi_{\mathcal T})$.
By Propositions~\ref{prop:representation}\ref{item:structure-representation} and~\ref{prop:weighted-extension}\ref{itm:weighted-truncation-attainment}, choose
$\mathbb P\in\mathcal R_y^{\mathcal T}\subseteq\mathcal P_y(G)$
attaining the maximum in \eqref{eq:valuation-representation} for $\mathcal T_1\phi(y)$.
By Proposition~\ref{prop:weighted-extension}\ref{itm:extended-orbit}, the process in \eqref{eq:recovered-structure} with $R=1$ and
$f=\phi$ is a $\mathbb P$-martingale on $[0,1]$.
Multiplying by $e^\lambda$ and using \eqref{eq:original-critical-eigenpair}, we see that
$e^{\lambda s}\phi(X_s)\mathbf1_{\{s<\zeta\}}$ is a right-continuous
$\mathbb P$-martingale on $[0,1]$.

Suppose $q$ touches $\sigma\phi$ from above at $y$, where $\sigma\in\{-1,1\}$.
Choose a ball $H$ about $y$ with $\overline H\subset U$ so small that
$q\ge\sigma\phi$ on $\overline H$, and set $\rho=1\wedge\inf\{s\ge0:X_s\notin H\}$.
Extend $q$ to a $C^2$ function on $D$ without changing it near $\overline H$.
By optional sampling, \eqref{eq:generic-killing-compensator}--\eqref{eq:generic-live-characteristics} and \eqref{eq:support-representation},
\[
\begin{aligned}
 0&\le \mathbb E^{\mathbb P}\!\left[e^{\lambda\rho}q(X_\rho)
                    \mathbf1_{\{\rho<\zeta\}}\right]-q(y)\\
 &=\mathbb E^{\mathbb P}\!\int_0^\rho e^{\lambda s}
       (\lambda q+L^{\xi_s}q)(X_s)\,ds
 \le \mathbb E^{\mathbb P}\!\int_0^\rho e^{\lambda s}
       (\lambda q+G[q])(X_s)\,ds .
\end{aligned}
\]
The stopped stochastic integrals have zero mean by the local bounds in
Lemma~\ref{lem:support-correspondence-properties}. If $\lambda q(y)+G[q](y)<0$, upper semicontinuity in \ref{G1}
allows us to shrink $H$ so that the last expectation is negative, since $\rho>0$ almost surely.
Thus $G[q](y)\ge-\lambda\phi(y)$ for an upper test of $\phi$.
Applying the same argument to $-q$ with $\sigma=-1$ yields
$-G[-q](y)\le-\lambda\phi(y)$ for a lower test.
Now \eqref{eq:support-representation}, Lemma~\ref{lem:support-correspondence-properties},
Assumption~\ref{ass:long-term}\ref{ass:local-specification-local-ellipticity} and boundedness of $\phi$ on $\overline U$ give \eqref{eq:eigenfunction-pucci}.
Applying \citet[Theorem~1]{Trudinger1989Twice} to $\phi_{\mathcal T}$ and $-\phi_{\mathcal T}$
gives upper and lower second-order differentials almost everywhere.
Their first-order terms agree, so $\phi_{\mathcal T}$ is differentiable at each such point.
\end{proof}

Let $Z$ be any continuous $d$-dimensional martingale under a law
$\mathbb Q$, stopped at a bounded stopping time $\tau$ and taking
values in a compact subset of an open set $U\Subset D$. Suppose that
$\phi_{\mathcal T}(Z)$ is a semimartingale in the same filtration and that
\[
 d[Z]_t=\mathbf1_{\{t\le\tau\}}a_t\,dt,\qquad
 \nu I_d\le a_t\le\Lambda I_d\quad\text{before }\tau
\]
for some $0<\nu\le\Lambda<\infty$. The Kunita--Watanabe decomposition of
the continuous local martingale part of $\phi_{\mathcal T}(Z)$ with respect to $Z$ gives
\begin{equation}\label{eq:orthogonal-KW}
 \phi_{\mathcal T}(Z_t)=\phi_{\mathcal T}(Z_0)+\int_0^t (h^Z_s)^\top dZ_s+O_t+V_t,\qquad [O,Z]=0,
\end{equation}
where $h^Z$ is predictable, $O$ is a continuous local martingale, and $V$ is
continuous and of finite variation, with $O_0=V_0=0$.
To prove \eqref{eq:orthogonal-elimination-conclusion}, we show that
$h^Z_t=\nabla\phi_{\mathcal T}(Z_t)$ $dt\otimes\mathbb Q$-almost everywhere
before $\tau$ and that $O$ vanishes on $[0,\tau]$.
Fix a stopping time $S\le\tau$ such that
$\mathbb E^{\mathbb Q}([\phi_{\mathcal T}(Z)]_S+\operatorname{Var}(V)_S)<\infty$.
For $p>d+1$,
Krylov's estimate applied to time-independent functions gives
\begin{equation}\label{eq:orthogonal-krylov-upper}
 \mathbb E^{\mathbb Q}\int_0^S |f(Z_t)|\,dt\le C_p\|f\|_{L^p(U)}
\end{equation}
for Borel $f$ on $U$ \citep[Chapter~2]{krylov1980controlled}.

\begin{lemma}\label{lem:eigenfunction-covariation}
Let $h^Z$ and $O$ be as in \eqref{eq:orthogonal-KW}.
The following assertions hold on $[0,S]$.
\begin{enumerate}[resultparts]
\item\label{itm:orthogonal-lipschitz}
For each Lipschitz function $g\colon\mathbb R^d\to\mathbb R$, set
$A_g=\{y\in D:\phi_{\mathcal T}(y)=g(y)\}$
and take $\nabla g=0$ wherever $g$ is not differentiable.
Then
\[
 h^Z_t=\nabla g(Z_t)\quad dt\otimes\mathbb Q\text{-a.e. on }\{Z_t\in A_g\},
 \qquad
 \int_0^S\mathbf1_{A_g}(Z_t)\,d[O]_t=0\quad\mathbb Q\text{-a.s.}
\]
\item\label{itm:orthogonal-gradient}
Let $E=\{y\in D:\limsup_{z\to y}|\phi_{\mathcal T}(z)-\phi_{\mathcal T}(y)|/|z-y|=\infty\}$.
Then $|E|=0$ and
\begin{equation}\label{eq:orthogonal-gradient-identification}
 h^Z_t=\nabla\phi_{\mathcal T}(Z_t)\quad dt\otimes\mathbb Q\text{-a.e.},
 \qquad
 \int_0^S\mathbf1_{D\setminus E}(Z_t)\,d[O]_t=0\quad\mathbb Q\text{-a.s.}
\end{equation}
\end{enumerate}
\end{lemma}

\begin{proof}
For part~\ref{itm:orthogonal-lipschitz}, fix $g$ with Lipschitz constant $L$.
Since $g(Z)$ need not be a semimartingale, we compare $\phi_{\mathcal T}(Z)$ with
$g_\varepsilon(Z)$, where $g_\varepsilon=g*\varrho_\varepsilon$ and
$\varrho$ is a standard mollifier supported in $B_1(0)$. For $p>d+1$ as in
\eqref{eq:orthogonal-krylov-upper}, we have
\[
 \|g_\varepsilon-g\|_\infty\le L\varepsilon,\qquad
 \nabla g_\varepsilon\to\nabla g\ \text{in }L^{2p}(U),\qquad
 \varepsilon\|D^2g_\varepsilon\|_{L^p(U)}\to0.
\]
To see the last limit, use $\int_{\mathbb R^d}\nabla\varrho(z)\,dz=0$ to write
\[
 \varepsilon D^2g_\varepsilon(y)
 =\int_{\mathbb R^d}
 \bigl(\nabla g(y-\varepsilon z)-\nabla g(y)\bigr)
 \nabla\varrho(z)^\top\,dz.
\]
The right-hand side tends to zero in $L^p(U)$ by continuity of
translations in $L^p_{\mathrm{loc}}$ and boundedness of $\nabla g$.

Set $R^\varepsilon=\phi_{\mathcal T}(Z)-g_\varepsilon(Z)$.
Applying It\^o's formula to $g_\varepsilon(Z)$ and using
\eqref{eq:orthogonal-KW} together with $[O,Z]=0$, we obtain
\begin{equation}\label{eq:orthogonal-residual-bracket}
 d[R^\varepsilon]_t
 =\bigl(h^Z_t-\nabla g_\varepsilon(Z_t)\bigr)^\top a_t
   \bigl(h^Z_t-\nabla g_\varepsilon(Z_t)\bigr)\,dt+d[O]_t.
\end{equation}
For $F_\varepsilon(r)=\sqrt{r^2+\varepsilon^2}$, we have
$|F_\varepsilon'|\le1$ and
\begin{equation}\label{eq:orthogonal-second-derivative-bound}
 F_\varepsilon''(r)
 =\frac{\varepsilon^2}{(r^2+\varepsilon^2)^{3/2}}
 \ge\frac{1}{(1+L^2)^{3/2}\varepsilon}
 \quad\text{if }|r|\le L\varepsilon.
\end{equation}
Applying It\^o's formula to $F_\varepsilon(R^\varepsilon)$ up to $S$
and taking expectations, we obtain
\[
\begin{aligned}
\frac12\mathbb E^{\mathbb Q}
\int_0^S F_\varepsilon''(R_t^\varepsilon)\,d[R^\varepsilon]_t
&=\mathbb E^{\mathbb Q}
\left[F_\varepsilon(R_S^\varepsilon)-F_\varepsilon(R_0^\varepsilon)\right]
-\mathbb E^{\mathbb Q}\int_0^S F_\varepsilon'(R_t^\varepsilon)\,dV_t\\
&\quad+\frac12\mathbb E^{\mathbb Q}
\int_0^S F_\varepsilon'(R_t^\varepsilon)
\operatorname{tr}\bigl(a_tD^2g_\varepsilon(Z_t)\bigr)\,dt.
\end{aligned}
\]
Multiplying both sides by $\varepsilon$, we see that each term on the
right-hand side tends to zero as $\varepsilon\downarrow0$.
Indeed, the first term is uniformly bounded since $Z$ takes values in
a compact subset of $U$ and $g_\varepsilon\to g$ uniformly.
The second term is bounded in absolute value by
$\mathbb E^{\mathbb Q}\operatorname{Var}(V)_S<\infty$
since $|F_\varepsilon'|\le1$.
Finally, by \eqref{eq:orthogonal-krylov-upper} and the bound
$a_t\le\Lambda I_d$, the absolute value of the third term multiplied by
$\varepsilon$ is at most
$C\varepsilon\|D^2g_\varepsilon\|_{L^p(U)}\to0$.
On the other hand, since $|R_t^\varepsilon|\le L\varepsilon$ whenever
$Z_t\in A_g$, \eqref{eq:orthogonal-second-derivative-bound} and the
convexity of $F_\varepsilon$ give
\[
 \frac{\varepsilon}{2}\mathbb E^{\mathbb Q}
 \int_0^S F_\varepsilon''(R_t^\varepsilon)\,d[R^\varepsilon]_t
 \ge \frac{1}{2(1+L^2)^{3/2}}
 \mathbb E^{\mathbb Q}\int_0^S
 \mathbf1_{A_g}(Z_t)\,d[R^\varepsilon]_t.
\]
Since the left-hand side tends to zero, so does the nonnegative right-hand side.
Combining this with \eqref{eq:orthogonal-residual-bracket} and uniform ellipticity gives
\begin{align}
\nu\mathbb E^{\mathbb Q}\int_0^S
\mathbf1_{A_g}(Z_t)|h^Z_t-\nabla g_\varepsilon(Z_t)|^2\,dt
+\mathbb E^{\mathbb Q}\int_0^S\mathbf1_{A_g}(Z_t)\,d[O]_t\le\mathbb E^{\mathbb Q}\int_0^S
\mathbf1_{A_g}(Z_t)\,d[R^\varepsilon]_t\longrightarrow0.
\end{align}
Since both terms on the left-hand side are nonnegative, each tends to zero.
In particular, the second term is independent of $\varepsilon$, so
$\int_0^S\mathbf1_{A_g}(Z_t)\,d[O]_t=0$ $\mathbb Q$-almost surely.
Moreover, by \eqref{eq:orthogonal-krylov-upper},
\[
 \mathbb E^{\mathbb Q}\int_0^S
 |\nabla g_\varepsilon(Z_t)-\nabla g(Z_t)|^2\,dt
 \le C_p\|\nabla g_\varepsilon-\nabla g\|_{L^{2p}(U)}^2
 \longrightarrow0.
\]
Combining this with the convergence of the first term gives
$h^Z_t=\nabla g(Z_t)$ $dt\otimes\mathbb Q$-almost everywhere on
$\{Z_t\in A_g\}$, completing the proof of
part~\ref{itm:orthogonal-lipschitz}.

For part~\ref{itm:orthogonal-gradient},
Lemma~\ref{lem:eigenfunction-pucci-differentiability} gives $|E|=0$.
For integers $k,m\ge1$, set
\[
 A_{k,m}=\left\{y\in D:
 |\phi_{\mathcal T}(z)-\phi_{\mathcal T}(y)|\le k|z-y|
 \ \text{for all }z\in D\cap B_{1/m}(y)\right\}.
\]
Each $A_{k,m}$ is relatively closed in $D$ by continuity of
$\phi_{\mathcal T}$, and $D\setminus E=\bigcup_{k,m\ge1}A_{k,m}$.
Write each $A_{k,m}$ as a countable union of Borel sets
$A_{k,m,\ell}$ of diameter less than $1/m$.
By the definition of $A_{k,m}$, the restriction of $\phi_{\mathcal T}$
to each $A_{k,m,\ell}$ is $k$-Lipschitz and hence admits a
$k$-Lipschitz extension $g_{k,m,\ell}$ to $\mathbb R^d$.
Since the collection of triples $(k,m,\ell)$ is countable, we relabel
the pairs $(A_{k,m,\ell},g_{k,m,\ell})$ as $(A_j,g_j)_{j\ge1}$.
Thus
\[
 D\setminus E=\bigcup_{j\ge1}A_j,
 \qquad A_j\subseteq A_{g_j}\quad\text{for every }j\ge1.
\]

By part~\ref{itm:orthogonal-lipschitz}, $d[O]$ vanishes on each
$\{t\le S:Z_t\in A_j\}$ and hence on their union.
At each density point $y$ of $A_j$ where both functions are differentiable,
$\nabla\phi_{\mathcal T}(y)=\nabla g_j(y)$. Indeed, if the gradients differed,
some truncated open cone with vertex $y$ would be disjoint from $A_j$,
contradicting density one.
By Lemma~\ref{lem:eigenfunction-pucci-differentiability}, Rademacher's theorem
and the Lebesgue density theorem, the gradients therefore agree almost
everywhere on $A_j$.
By \eqref{eq:orthogonal-krylov-upper}, $Z$ spends zero Lebesgue time
in $E$ and in the union of these exceptional null sets.
Applying part~\ref{itm:orthogonal-lipschitz} on each $A_j$ now gives
the gradient identity in \eqref{eq:orthogonal-gradient-identification}.
\end{proof}

For each Borel set $A\subset D$, define
\begin{equation}\label{eq:orthogonal-bracket-measures}
 \begin{aligned}
 \mu(A)&=\mathbb E^{\mathbb Q}\int_0^S\mathbf1_A(Z_t)\,d[O]_t,&
 \eta(A)&=\mathbb E^{\mathbb Q}\int_0^S\mathbf1_A(Z_t)\nabla\phi_{\mathcal T}(Z_t)^\top a_t \nabla\phi_{\mathcal T}(Z_t)\,dt,\\
 \kappa(A)&=\mathbb E^{\mathbb Q}\int_0^S\mathbf1_A(Z_t)\,d\operatorname{Var}(V)_t,&
 \rho(A)&=\mathbb Q(Z_S\in A).
 \end{aligned}
\end{equation}
By \eqref{eq:orthogonal-KW}, \eqref{eq:orthogonal-gradient-identification}
and the choice of $S$, these measures are finite and $\mu(D\setminus E)=0$.
Moreover, \eqref{eq:orthogonal-krylov-upper} gives $\eta\ll dy$.
To show that $O$ vanishes on $[0,S]$, it therefore suffices to prove that
$\mu(E)=0$. Although $|E|=0$, we cannot deduce this from
\eqref{eq:orthogonal-krylov-upper} alone, since we do not yet know whether
$d[O]$ is absolutely continuous with respect to $dt$.
We first relate the oscillation of $\phi_{\mathcal T}$ on a ball to the
size of its gradient on a subset of that ball.
For each ball $B_r(y)\Subset D$, write
$\omega_y(r)=\operatorname{osc}_{B_r(y)}\phi_{\mathcal T}$.

\begin{lemma}\label{lem:eigenfunction-gradient-on-balls}
Fix a relatively compact open set $U\Subset D$ and $0<c_0<1$.
There exist $c_1,c_2>0$ such that for every ball $B_r(y)\subset U$
with $0<r\le1$ satisfying
$\omega_y(r/4)\ge c_0\omega_y(r)$ and $\omega_y(r)\ge r^2$,
\[
 \bigl|\{z\in B_{r/2}(y):
 |\nabla\phi_{\mathcal T}(z)|\ge c_1\omega_y(r)/r\}\bigr|
 \ge c_2 r^d.
\]
\end{lemma}

\begin{proof}
Suppose the conclusion fails. For each $j\ge1$, choose a ball
$B_{r_j}(y_j)$ satisfying the hypotheses for which the conclusion
fails with $c_1=c_2=1/j$. Set $\omega_j=\omega_{y_j}(r_j)$ and
\[
 v_j(z)=\frac{\phi_{\mathcal T}(y_j+r_jz)
                 -\inf_{B_{r_j}(y_j)}\phi_{\mathcal T}}{\omega_j},
 \qquad z\in B_1.
\]
Then $0\le v_j\le1$, $\operatorname{osc}_{B_{1/4}}v_j\ge c_0$ and,
by Lemma~\ref{lem:eigenfunction-pucci-differentiability}
and a change of variables,
\[
 \bigl|\{z\in B_{1/2}:|\nabla v_j(z)|\ge1/j\}\bigr|<1/j.
\]
To rescale \eqref{eq:eigenfunction-pucci}, write
$\mathcal M^+(H)=\sup_{\nu I\le a\le\Lambda I}
\tfrac12\operatorname{tr}(aH)$ and
$\mathcal M^-(H)=-\mathcal M^+(-H)$.
Since $r_j\le1$ and $r_j^2\le\omega_j$, we obtain, in the viscosity
sense on $B_1$,
\[
 \mathcal M^-(D^2v_j)-B|\nabla v_j|\le C_0,\qquad
 \mathcal M^+(D^2v_j)+B|\nabla v_j|\ge-C_0.
\]
By the interior H\"older estimate of
\citet[Theorem~1.1 with $\gamma=0$]{ImbertSilvestre2016Estimates},
passing to a subsequence, we obtain $v_j\to v$ uniformly on
$\overline B_{1/2}$ with $\operatorname{osc}_{B_{1/4}}v\ge c_0$.

Fix $A>16e$. For some $b\in B_{1/4}$, the function
$w(z)=e^{v(z)}-A|z-b|^2$ satisfies
$\max_{\overline B_{1/2}}w>w(b)$.
Otherwise, interchanging $z$ and $b$ would give
$|e^{v(z)}-e^{v(b)}|\le A|z-b|^2$ for all $z,b\in B_{1/4}$.
Subdividing the segment from $b$ to $z$ into $n$ equal parts
would then give $|e^{v(z)}-e^{v(b)}|\le A|z-b|^2/n$,
contrary to $\operatorname{osc}_{B_{1/4}}v\ge c_0$.

Set
\[
 w_j(z)=e^{v_j(z)}-A|z-b|^2,\qquad
 u_j=w_j-\max_{\overline B_{1/2}}w_j+\eta.
\]
Since $w<0$ on $\partial B_{1/2}$ and $w(b)<\max w$,
uniform convergence allows us to fix $\rho>0$ and then
$0<\eta<A\rho$ so that
$u_j<0$ on $\overline B_\rho(b)\cup\partial B_{1/2}$
for all sufficiently large $j$.
Extend $u_j^+$ by zero to $B_2$ and set
\[
 \mathcal C_j
 =
 \left\{
 z\in B_{1/2}:
 \begin{array}{l}
 \text{there exists }p\in\mathbb R^d\text{ such that}\\
 u_j^+(y)\le u_j^+(z)+p^\top(y-z)
 \quad\text{for all }y\in B_2
 \end{array}
 \right\}.
\]

It suffices to show that the Lebesgue measure of $\mathcal C_j$
is bounded away from zero as $j\to\infty$.
Indeed, fix $z\in\mathcal C_j$ and let $p$ be as above.
Since $B_1(z)\subset B_2$,
\[
 0\le\inf_{y\in B_1(z)}
 \bigl\{u_j^+(z)+p^\top(y-z)\bigr\}
 =u_j^+(z)-|p|.
\]
Thus $|p|\le u_j^+(z)\le\eta$.
Moreover, $u_j^+(z)=0$ would imply $p=0$ and hence
$u_j^+\equiv0$, contradicting $\max u_j=\eta>0$.
Consequently, $u_j(z)>0$ and $|z-b|\ge\rho$.
At every such $z$ where $v_j$ is differentiable,
$\nabla u_j(z)=p$, so
\[
 e^{v_j(z)}|\nabla v_j(z)|
 =|2A(z-b)+p|
 \ge2A\rho-\eta>A\rho.
\]
By Lemma~\ref{lem:eigenfunction-pucci-differentiability},
this holds almost everywhere on $\mathcal C_j$.
Since $v_j\le1$, for all sufficiently large $j$ with
$1/j<A\rho/e$ we obtain
\[
 |\mathcal C_j|
 \le\bigl|\{z\in B_{1/2}:|\nabla v_j(z)|\ge1/j\}\bigr|
 <1/j,
\]
which contradicts any uniform positive lower bound.

To obtain this lower bound, we first show that
$\mathcal M^+(D^2u_j)\ge-C$ in the viscosity sense,
with $C$ independent of $j$.
If $\psi$ touches $e^{v_j}$ from above, then $\log\psi$
touches $v_j$ from above.
Writing $\xi=\nabla\log\psi$ and using
$D^2\psi=\psi(D^2\log\psi+\xi\xi^\top)$, we obtain
at the contact point
\[
 \mathcal M^+(D^2\psi)
 \ge\psi\bigl(-C_0-B|\xi|+\tfrac{\nu}{2}|\xi|^2\bigr)
 \ge-e\bigl(C_0+B^2/(2\nu)\bigr).
\]
Subtracting $A|z-b|^2$ therefore gives the asserted inequality.
Since $u_j<0$ on $\partial B_{1/2}$, applying the
Alexandrov--Bakelman--Pucci estimate
\citep[Theorem~3.6]{caffarelli1995fully}
to $-u_j$ on $B_{1/2}$ yields
\[
 0<\eta=\max_{B_{1/2}}u_j
 \le C'|\mathcal C_j|^{1/d},
\]
where $C'$ is independent of $j$.
This proves the required lower bound.
\end{proof}

We now combine Lemma~\ref{lem:eigenfunction-gradient-on-balls} with a lower
bound on occupation times to estimate $\mu(B_{r/4}(y))$ in terms of
$\eta$, $\kappa$ and $\rho$ in \eqref{eq:orthogonal-bracket-measures}.

\begin{lemma}\label{lem:eigenfunction-excursion-bound}
Fix $K\Subset U$ and $0<c_0<1$. There are $r_0,C>0$ such
that whenever $y\in K$, $0<r\le r_0$, $\omega_y(r/4)\ge c_0\omega_y(r)$
and $\omega_y(r)\ge r^2$, we have
\begin{equation}\label{eq:orthogonal-excursion-bound}
 \mu(B_{r/4}(y))\le C\bigl(\eta(B_r(y))+
 \omega_y(r)\kappa(B_r(y))+\omega_y(r)^2\rho(B_r(y))\bigr).
\end{equation}
\end{lemma}

\begin{proof}
Choose $r_0\le1$ so that $B_r(y)\subset U$ whenever $y\in K$ and $r\le r_0$.
Fix $y,r$ as in the statement.
We bound $\mu(B_{r/4}(y))$ by counting successive entrances into
$\overline B_{r/4}(y)$ separated by exits from $B_r(y)$. Each entrance contributes
a term $\omega_y(r)^2$ to this bound. We use Lemma~\ref{lem:eigenfunction-gradient-on-balls}
to control the sum of these terms by $\eta(B_r(y))$ and $\omega_y(r)^2\rho(B_r(y))$.

An entrance before $S$ may be followed by an exit after $S$.
To apply an occupation estimate up to that exit, take an independent
standard $d$-dimensional Brownian motion $W$ on a product extension and set
\[
 \widehat Z_t=Z_{t\wedge S}+\sqrt{\nu}\,(W_t-W_{t\wedge S}).
\]
We retain the notation $\mathbb Q$ and $(\mathcal F_t)$ on the extension.
Then $\widehat Z$ is a continuous martingale with
$\nu I_d\,dt\le d[\widehat Z]_t\le\Lambda I_d\,dt$ for all $t$.
Starting with $\theta_0=0$, define for $i\ge1$
\[
 \sigma_i=\inf\{t\ge\theta_{i-1}:\widehat Z_t\in\overline B_{r/4}(y)\},
 \qquad
 \theta_i=\inf\{t\ge\sigma_i:\widehat Z_t\notin B_r(y)\}.
\]
Let $N=\sum_{i\ge1}\mathbf1_{\{\sigma_i<S\}}$.
The intervals $[\sigma_i,\theta_i)$ with $\sigma_i<S$ are disjoint and
cover all $t<S$ for which $Z_t\in B_{r/4}(y)$.

Put $m=\inf_{B_r(y)}\phi_{\mathcal T}$. By continuity,
$0\le \phi_{\mathcal T}(Z_t)-m\le\omega_y(r)$ on $[\sigma_i,\theta_i\wedge S]$ whenever $\sigma_i<S$.
By \eqref{eq:orthogonal-KW} and $[O,Z]=0$,
\[
 d[\phi_{\mathcal T}(Z)]_t=(h^Z_t)^\top a_t h^Z_t\,dt+d[O]_t\ge d[O]_t
 \qquad\text{on }[0,S].
\]
Applying It\^o's formula to $(\phi_{\mathcal T}(Z)-m)^2$ between $\sigma_i\wedge S$ and
$\theta_i\wedge S$ gives
\[
 \begin{aligned}
 \mathbb E^{\mathbb Q}\!\int_{\sigma_i\wedge S}^{\theta_i\wedge S}d[O]_t
 &\le \mathbb E^{\mathbb Q}\!\biggl[
 \bigl(\phi_{\mathcal T}(Z_{\theta_i\wedge S})-m\bigr)^2
 -\bigl(\phi_{\mathcal T}(Z_{\sigma_i\wedge S})-m\bigr)^2-2\int_{\sigma_i\wedge S}^{\theta_i\wedge S}
 \bigl(\phi_{\mathcal T}(Z_t)-m\bigr)\,dV_t\biggr]\\
 &\le \omega_y(r)^2\mathbb Q(\sigma_i<S)
 +2\omega_y(r)\,\mathbb E^{\mathbb Q}\!\int_{\sigma_i\wedge S}^{\theta_i\wedge S}
 d\operatorname{Var}(V)_t .
 \end{aligned}
\]
The stochastic integral has mean zero since $\mathbb E^{\mathbb Q}([\phi_{\mathcal T}(Z)]_S)<\infty$
and the integrand is bounded on the interval. Both $[O]$ and
$\operatorname{Var}(V)$ are continuous, so the endpoints do not contribute.
Summing over $i$ and using \eqref{eq:orthogonal-bracket-measures}, we obtain
\[
 \mu(B_{r/4}(y))\le\omega_y(r)^2\mathbb E^{\mathbb Q}N+2\omega_y(r)\kappa(B_r(y)).
\]

We now estimate $\omega_y(r)^2\mathbb E^{\mathbb Q}N$.
By Lemma~\ref{lem:eigenfunction-gradient-on-balls}, there is a Borel set
$F\subset B_{r/2}(y)$ with $|F|\ge c_2r^d$ and
$|\nabla\phi_{\mathcal T}|\ge c_1\omega_y(r)/r$ on $F$.
For each $i$, we use the entire interval $[\sigma_i,\theta_i]$ to obtain
on $\{\sigma_i<S\}$
\[
 \mathbb E^{\mathbb Q}\!\left[
 \left.\int_{\sigma_i}^{\theta_i}\mathbf1_F(\widehat Z_t)\,dt
 \,\right|\,\mathcal F_{\sigma_i}\right]\ge c r^2.
\]
For $d\ge2$, this is the conditional occupation estimate for adapted
uniformly elliptic coefficients
\citep[Theorem~4.1 and proof of Corollary~4.15]{Krylov2021StochasticEquations}.
It applies since $\widehat Z_{\sigma_i}\in\overline B_{r/4}(y)$ and $|F|/|B_r(y)|$ is bounded
away from zero. For $d=1$, use the Brownian time change after $\sigma_i$
and $dt\ge d[\widehat Z]_t/\Lambda$. The Green function of Brownian motion
killed on exiting $B_r(y)$ is at least $r/4$ on
$\overline B_{r/4}(y)\times B_{r/2}(y)$, giving the lower bound $r|F|/(4\Lambda)$.

Set $b_r=\nu(c_1\omega_y(r)/r)^2$. Since
$\{\sigma_i<S\}\in\mathcal F_{\sigma_i}$ and $b_r r^2=\nu c_1^2\omega_y(r)^2$,
multiplying the conditional estimate by $b_r\mathbf1_{\{\sigma_i<S\}}$,
taking expectations and summing gives
\[
 c'\omega_y(r)^2\mathbb E^{\mathbb Q}N
 \le\mathbb E^{\mathbb Q}\!\left[
 \sum_{i:\,\sigma_i<S}\int_{\sigma_i}^{\theta_i}
 b_r\mathbf1_F(\widehat Z_t)\,dt\right].
\]
In both estimates we sum first over $i\le n$ and then use monotone convergence.
We split the integrals on the right at $S$. Up to $S$, ellipticity and
the choice of $F$ give
\[
 b_r\mathbf1_F(Z_t)\le
 \mathbf1_{B_r(y)}(Z_t)\nabla\phi_{\mathcal T}(Z_t)^\top a_t\nabla\phi_{\mathcal T}(Z_t).
\]
By disjointness and \eqref{eq:orthogonal-bracket-measures}, the expected
contribution up to $S$ is at most $\eta(B_r(y))$.

To bound the contribution after $S$, note that at most one interval
satisfies $\sigma_i<S<\theta_i$. On this event
$Z_S\in B_r(y)$ and $\theta_i=\xi$, where
$\xi=\inf\{t\ge S:\widehat Z_t\notin B_r(y)\}$.
Applying It\^o's formula to $|\widehat Z_t-y|^2$ from $S$ to
$\xi\wedge(S+n)$ and letting $n\to\infty$ yields
\[
 \mathbb E^{\mathbb Q}[\xi-S\mid\mathcal F_S]
 \le \frac{r^2}{d\nu}\mathbf1_{B_r(y)}(Z_S).
\]
Since $\rho(B_r(y))=\mathbb Q(Z_S\in B_r(y))$ by \eqref{eq:orthogonal-bracket-measures},
the expected contribution after $S$ is at most
\[
 b_r\mathbb E^{\mathbb Q}[\xi-S]
 \le \frac{b_r r^2}{d\nu}\rho(B_r(y))
 =\frac{c_1^2}{d}\omega_y(r)^2\rho(B_r(y)).
\]
Combining the two contributions gives
\[
 \omega_y(r)^2\mathbb E^{\mathbb Q}N
 \le C\bigl(\eta(B_r(y))+\omega_y(r)^2\rho(B_r(y))\bigr).
\]
Substituting this into the bound for $\mu(B_{r/4}(y))$ proves
\eqref{eq:orthogonal-excursion-bound}.
\end{proof}

\begin{lemma}\label{lem:stopped-eigenfunction-martingale}
Let $Z$ be a continuous $d$-dimensional $\mathbb Q$-martingale stopped at a
bounded stopping time $\tau$, with values in a compact subset of $D$.
Suppose $\phi_{\mathcal T}(Z)$ is a semimartingale in the same filtration and
$d[Z]_t=\mathbf1_{\{t\le\tau\}}a_t\,dt$, with
$\nu I_d\le a_t\le\Lambda I_d$ before $\tau$ for some
$0<\nu\le\Lambda<\infty$. Then the local martingale part of $\phi_{\mathcal T}(Z)$,
starting at zero, is
\begin{equation}\label{eq:orthogonal-elimination-conclusion}
 \int_0^{\cdot\wedge\tau}\nabla\phi_{\mathcal T}(Z_s)^\top\,dZ_s .
\end{equation}
\end{lemma}

\begin{proof}
Fix a localizing stopping time $S\le\tau$ as above and consider the
measures in \eqref{eq:orthogonal-bracket-measures}.
By \eqref{eq:orthogonal-KW} and \eqref{eq:orthogonal-gradient-identification},
it suffices to show that $\mu(D)=\mathbb E^{\mathbb Q}([O]_S)=0$.
Suppose instead that $\mu(D)>0$.
Fix a compact set $K\subset U$ containing the range of $Z$.
By Lemma~\ref{lem:eigenfunction-covariation}\ref{itm:orthogonal-gradient},
$\mu$ is concentrated on $E\cap K$ and $|E|=0$.
Since $\eta\ll dy$, we have $\eta\perp\mu$.

We claim that for some $c_0\in(0,1)$ and for $\mu$-almost every $y\in E\cap K$,
there is a sequence of radii $r\downarrow0$ along which
\[
 \mu(B_{r/4}(y))\ge c_0\mu(B_r(y)),\qquad
 \omega_y(r/4)\ge c_0\omega_y(r),\qquad
 \omega_y(r)\ge r^2.
\]
To see why this suffices, take such a $y$ in the support of $\mu$.
The last two inequalities allow us to apply
Lemma~\ref{lem:eigenfunction-excursion-bound} for all sufficiently small
radii in the sequence. Dividing \eqref{eq:orthogonal-excursion-bound} by
$\mu(B_r(y))>0$ and using the first inequality gives
\[
 c_0\le\frac{\mu(B_{r/4}(y))}{\mu(B_r(y))}
 \le C\left(
 \frac{\eta(B_r(y))}{\mu(B_r(y))}
 +\omega_y(r)\frac{\kappa(B_r(y))}{\mu(B_r(y))}
 +\omega_y(r)^2\frac{\rho(B_r(y))}{\mu(B_r(y))}
 \right).
\]
Since $\eta\perp\mu$, the differentiation theorem for finite measures
implies that the first ratio on the right tends to zero for $\mu$-almost
every $y$. The same theorem gives finite limits for the other two ratios
at $\mu$-almost every $y$. As $\omega_y(r)\to0$ by continuity of
$\phi_{\mathcal T}$, the right-hand side tends to zero, contradicting $c_0>0$.

It remains to construct the sequence. Set $r_j=4^{-j}$.
For $\mu$-almost every $y\in K$, we have
$\mu(B_{r_j}(y))\ge r_j^{d+1}$ for all sufficiently large $j$.
Indeed, cover $K$ by $O(r_j^{-d})$ cubes of diameter at most $r_j/2$.
Any cube containing a point $y$ where the inequality fails lies in
$B_{r_j}(y)$ and hence has $\mu$-measure less than $r_j^{d+1}$.
Thus the set of such points has $\mu$-measure at most $Cr_j$.
The assertion follows from Borel--Cantelli since $\sum_j r_j<\infty$.

Fix $y\in E\cap K$ satisfying this bound.
By the definition of $E$, there are points $z$ arbitrarily close to $y$
with $|\phi_{\mathcal T}(z)-\phi_{\mathcal T}(y)|>4|z-y|$.
Choosing $k$ so that $r_{k+1}\le |z-y|<r_k$ gives
$\omega_y(r_k)\ge r_k$ for infinitely many $k$.
For each such $k$ and $\lceil k/2\rceil\le j<k$, we have
\[
 \omega_y(r_j)\ge\omega_y(r_k)\ge r_k\ge r_j^2,
\]
so the third inequality holds throughout this range.

To obtain the first two inequalities at the same index, consider the product
$p_j=\mu(B_{r_j}(y))\omega_y(r_j)$.
For all sufficiently large $k$ as above, $p_k\ge r_k^{d+2}$.
Since $p_j$ is bounded and nonincreasing for large $j$,
\[
 \sum_{j=\lceil k/2\rceil}^{k-1}\log\frac{p_j}{p_{j+1}}
 =\log\frac{p_{\lceil k/2\rceil}}{p_k}
 \le (d+2)k\log 4+O_y(1).
\]
For all sufficiently large such $k$, the average of these
$\lfloor k/2\rfloor$ terms is at most $3(d+2)\log 4$.
Hence there is an index $j$ in this range for which
\[
 \frac{\mu(B_{r_{j+1}}(y))}{\mu(B_{r_j}(y))}
 \frac{\omega_y(r_{j+1})}{\omega_y(r_j)}
 =\frac{p_{j+1}}{p_j}\ge 4^{-3(d+2)}=:c_0.
\]
Each factor is at most one, so both are at least $c_0$.
Since $r_{j+1}=r_j/4$, all three inequalities hold at $r=r_j$.
As $j\ge k/2$, these radii have a subsequence decreasing to zero.
This proves the claim and yields the contradiction above. Thus
$\mu(D)=\mathbb E^{\mathbb Q}([O]_S)=0$.
Letting $S$ increase to $\tau$ along a localizing sequence gives
$[O]_\tau=0$ almost surely. Hence $O$ vanishes on $[0,\tau]$, and
substituting \eqref{eq:orthogonal-gradient-identification} into
\eqref{eq:orthogonal-KW} yields \eqref{eq:orthogonal-elimination-conclusion}.
\end{proof}

\subsection{Localization and proof of part~\ref{item:factor-eigenfunction-martingale}}
\label{subsec:eigenfunction-localization}

Fix $x\in D$. We first verify that $\phi_{\mathcal T}(X)$ is a continuous
semimartingale under each $\mathbb P\in\mathscr P_x$.
By Corollary~\ref{cor:robust-sdf-factorization},
\[
 \phi_{\mathcal T}(X_t)=\phi_{\mathcal T}(x)e^{-\lambda_{\mathcal T}t}
 \frac{N_t}{\mathsf{S}_t},\qquad 0\le t<\tau_{\mathrm{exp}}.
\]
Here $N$ and $\mathsf S$ are continuous semimartingales by
\eqref{eq:lawwise-product-decomposition} and \eqref{eq:sdf-joint-decomposition}, respectively, and $\mathsf S$ is strictly
positive on this interval. To apply Lemma~\ref{lem:stopped-eigenfunction-martingale} to $X$,
we next remove the drift in \eqref{eq:sdf-joint-decomposition} after stopping. The following
estimate also gives the integrability needed in part~\ref{item:factor-common-integral}.

\begin{lemma}\label{lem:sdf-drift-energy}
For each $x\in D$ and $\mathbb P\in\mathscr P_x$, the processes
$\beta^{\mathbb P}$ and $a$ in Proposition~\ref{prop:sdf-characteristics} satisfy
\begin{equation}\label{eq:sdf-drift-energy}
 \int_0^t (\beta_s^{\mathbb P})^\top a_s^{-1}\beta_s^{\mathbb P}\,ds<\infty
 \quad\text{for all }0\le t<\tau_{\mathrm{exp}},\quad \mathbb P\text{-almost surely}.
\end{equation}
\end{lemma}

\begin{proof}
Proposition~\ref{prop:sdf-characteristics} gives
$d[M^{X,\mathbb P},M^{\mathsf{S},\mathbb P}]_t=q_t\,dt$.
Since $d[M^{X,\mathbb P}]_t=a_t\,dt$, the Kunita--Watanabe projection of
$M^{\mathsf{S},\mathbb P}$ onto $M^{X,\mathbb P}$ has integrand $a^{-1}q$.
Its quadratic variation satisfies
$\int_0^t q_s^\top a_s^{-1}q_s\,ds\le[M^{\mathsf{S},\mathbb P}]_t$.
Equation~\eqref{eq:sdf-drift-energy} follows from $\beta^{\mathbb P}=b^{\mathbb P}-q$
and the local bounds on $b^{\mathbb P}$ and $a^{-1}$ from
Proposition~\ref{prop:sdf-characteristics}\ref{part:sdf-characteristics-ii}
and Lemma~\ref{lem:support-correspondence-properties}.
\end{proof}

For each $\mathbb P\in\mathscr P_x$, let $A^{\mathbb P}$ be the continuous
finite-variation part of $\phi_{\mathcal T}(X)$ starting at zero.
In addition to the integral in \eqref{eq:sdf-drift-energy}, we bound the
quadratic variation of $\phi_{\mathcal T}(X)$ and the total variation of
$A^{\mathbb P}$ to obtain uniform estimates for
Lemma~\ref{lem:common-integral-compactness}.
For all sufficiently large $n$ with $x\in D_n$, let $\gamma_n$ be as in
\eqref{eq:sdf-test-localization} and set
\begin{equation}\label{eq:common-integral-stop}
 \sigma_n^{\mathbb P}:=\gamma_n\wedge\inf\left\{0\le t\le\gamma_n:
 [\phi_{\mathcal T}(X)]_t+\operatorname{Var}(A^{\mathbb P})_t+
 \int_0^t(\beta_s^{\mathbb P})^\top a_s^{-1}\beta_s^{\mathbb P}\,ds\ge n\right\}.
\end{equation}

\Needspace{10\baselineskip}
\begin{lemma}\label{lem:common-integral-localization}
For every $\mathbb P\in\mathscr P_x$, $\sigma_n^{\mathbb P}\uparrow\tau_{\mathrm{exp}}$
$\mathbb P$-almost surely. The density process
\begin{equation}\label{eq:orthogonal-drift-removal-density}
 \left.\frac{d\mathbb Q^{\mathbb P,n}}{d\mathbb P}\right|_{\mathcal F_t}
 =\mathcal E(L)_t,\qquad
 L_t:=-\int_0^{t\wedge\sigma_n^{\mathbb P}}
 (a_s^{-1}\beta_s^{\mathbb P})^\top dM_s^{X,\mathbb P},
 \quad 0\le t\le n,
\end{equation}
defines a probability measure $\mathbb Q^{\mathbb P,n}$ equivalent to
$\mathbb P$ on $\mathcal F_n$. Under $\mathbb Q^{\mathbb P,n}$,
$X^{\sigma_n^{\mathbb P}}$ is a bounded continuous martingale with
values in $\overline D_n$ and
\[
 d[X^{\sigma_n^{\mathbb P}}]_t
 =\mathbf1_{\{t\le\sigma_n^{\mathbb P}\}}a_t\,dt,
\]
where $a$ satisfies the bounds in \eqref{eq:sdf-recovered-ellipticity}
on $\overline D_n$ up to $\sigma_n^{\mathbb P}$.
Moreover, $\phi_{\mathcal T}(X^{\sigma_n^{\mathbb P}})$ is a continuous
semimartingale whose quadratic variation at time $n$ is at most $n$
and whose finite-variation part has total variation at most $2n$ on $[0,n]$.
\end{lemma}

\begin{proof}
Since $\phi_{\mathcal T}(X)$ is a continuous semimartingale,
$[\phi_{\mathcal T}(X)]$ and $\operatorname{Var}(A^{\mathbb P})$
are continuous and finite before $\tau_{\mathrm{exp}}$.
Together with \eqref{eq:sdf-drift-energy} and $\gamma_n\uparrow\tau_{\mathrm{exp}}$,
this gives $\sigma_n^{\mathbb P}\uparrow\tau_{\mathrm{exp}}$.
For $L$ in \eqref{eq:orthogonal-drift-removal-density},
\eqref{eq:sdf-recovered-densities} and \eqref{eq:common-integral-stop} give
\[
 [L]_n=\int_0^{\sigma_n^{\mathbb P}}(\beta_s^{\mathbb P})^\top a_s^{-1}\beta_s^{\mathbb P}\,ds\le n.
\]
Novikov's criterion therefore gives equivalence. By Girsanov's theorem
and \eqref{eq:sdf-joint-decomposition}, $X^{\sigma_n^{\mathbb P}}$ is a
local $\mathbb Q^{\mathbb P,n}$-martingale. Since $\sigma_n^{\mathbb P}\le\gamma_n$,
it takes values in $\overline D_n$ and is a bounded martingale.
The assertions about its quadratic variation follow from
\eqref{eq:sdf-recovered-densities} and \eqref{eq:sdf-recovered-ellipticity}.

By equivalence, $\phi_{\mathcal T}(X^{\sigma_n^{\mathbb P}})$ remains a
continuous semimartingale with quadratic variation
$[\phi_{\mathcal T}(X)]_{\sigma_n^{\mathbb P}}\le n$ at time $n$ by
\eqref{eq:common-integral-stop}. By Girsanov's theorem, its finite-variation
part under $\mathbb Q^{\mathbb P,n}$ is
$(A^{\mathbb P})^{\sigma_n^{\mathbb P}}+[\phi_{\mathcal T}(X^{\sigma_n^{\mathbb P}}),L]$.
The covariation inequality gives
\[
 \operatorname{Var}\bigl([\phi_{\mathcal T}(X^{\sigma_n^{\mathbb P}}),L]\bigr)_n
 \le [\phi_{\mathcal T}(X)]_{\sigma_n^{\mathbb P}}^{1/2}[L]_n^{1/2}\le n.
\]
Together with $\operatorname{Var}(A^{\mathbb P})_{\sigma_n^{\mathbb P}}\le n$
from \eqref{eq:common-integral-stop}, this gives the bound $2n$.
\end{proof}

\begin{proof}[Proof of Proposition~\ref{prop:eigenfunction-martingale}\ref{item:factor-eigenfunction-martingale}]
Lemma~\ref{lem:eigenfunction-pucci-differentiability} gives the asserted
almost-everywhere differentiability. Fix $\mathbb P\in\mathscr P_x$ and
let $\sigma_n^{\mathbb P}$ be as in \eqref{eq:common-integral-stop}.
By Lemma~\ref{lem:common-integral-localization}, we may apply
Lemma~\ref{lem:stopped-eigenfunction-martingale} to $X^{\sigma_n^{\mathbb P}}$ under
$\mathbb Q^{\mathbb P,n}$ with $\tau=\sigma_n^{\mathbb P}$.
It follows from \eqref{eq:orthogonal-elimination-conclusion} that
\[
 \phi_{\mathcal T}(X_{\cdot\wedge\sigma_n^{\mathbb P}})-\phi_{\mathcal T}(x)
 -\int_0^{\cdot\wedge\sigma_n^{\mathbb P}}\nabla\phi_{\mathcal T}(X_s)^\top\,dX_s
\]
has finite variation and that
\[
 \int_0^{\sigma_n^{\mathbb P}}\nabla\phi_{\mathcal T}(X_s)^\top
 a_s\nabla\phi_{\mathcal T}(X_s)\,ds=[\phi_{\mathcal T}(X)]_{\sigma_n^{\mathbb P}}\le n.
\]
Both assertions hold under $\mathbb P$ as well, since equivalence on
$\mathcal F_n$ preserves stochastic integrals and the finite-variation
property. By Cauchy--Schwarz and \eqref{eq:common-integral-stop},
\[
 \int_0^{\sigma_n^{\mathbb P}}\bigl|\nabla\phi_{\mathcal T}(X_s)^\top\beta_s^{\mathbb P}\bigr|\,ds
 \le \sqrt n\,
 \left(\int_0^{\sigma_n^{\mathbb P}}(\beta_s^{\mathbb P})^\top a_s^{-1}\beta_s^{\mathbb P}\,ds
 \right)^{1/2}\le n.
\]
Substituting \eqref{eq:sdf-joint-decomposition} into the stochastic integral gives
\eqref{eq:phi-martingale-integrand} up to $\sigma_n^{\mathbb P}$. Since
$\inf_{\overline D_n}\phi_{\mathcal T}>0$, the two estimates above
and \eqref{eq:sdf-recovered-ellipticity} also show that $\nabla\log\phi_{\mathcal T}(X)$
is square-integrable in time and integrable against $X$ up to
$\sigma_n^{\mathbb P}$. Since $\sigma_n^{\mathbb P}\uparrow\tau_{\mathrm{exp}}$
by Lemma~\ref{lem:common-integral-localization}, this proves part~\ref{item:factor-eigenfunction-martingale}
and the integrability assertions in part~\ref{item:factor-common-integral}.
\end{proof}

\subsection{Proof of part~\ref{item:factor-common-integral}}
\label{subsec:construction-common-integral}

Fix $x\in D$. To construct a common version of the integrals in
\eqref{eq:common-state-integral}, we use the stopping times $\sigma_n^{\mathbb P}$
in \eqref{eq:common-integral-stop} and the measures $\mathbb Q^{\mathbb P,n}$
in \eqref{eq:orthogonal-drift-removal-density}.
Fix a sufficiently large $n$ with $x\in D_n$.
By Lemma~\ref{lem:common-integral-localization},
$X^{\sigma_n^{\mathbb P}}$ is a bounded martingale under
$\mathbb Q^{\mathbb P,n}$.
We introduce the following weakly closed convex hull
$\mathfrak Q_n$ to apply Sion's minimax theorem and thereby obtain
a smooth approximation of $\nabla\phi_{\mathcal T}$ that is uniform
over $\mathbb P\in\mathscr P_x$.

Consider the path space
\[
 \Omega_n:=C\!\left([0,n];\,
 \overline D_n\times[0,n]\times\mathbb S_+^d\times\mathbb R^d
 \times[0,\infty)\right)
\]
with the uniform topology and its Borel $\sigma$-field.
Let $\mathfrak Q_n$ be the weakly closed convex hull of the joint laws of
\[
 \left(
 X_{t\wedge\sigma_n^{\mathbb P}},\ t\wedge\sigma_n^{\mathbb P},\
 [X]_{t\wedge\sigma_n^{\mathbb P}},\
 [X,\phi_{\mathcal T}(X)]_{t\wedge\sigma_n^{\mathbb P}},\
 [\phi_{\mathcal T}(X)]_{t\wedge\sigma_n^{\mathbb P}}
 \right)_{0\le t\le n}
\]
under $\mathbb Q^{\mathbb P,n}$ as $\mathbb P$ ranges over
$\mathscr P_x$, where $[X,\phi_{\mathcal T}(X)]$ is a column vector.

On $\Omega_n$, let $\pi^1,\ldots,\pi^5$ be the coordinate processes
and set $\tau=\pi^2_n$.
Under each $Q\in\mathfrak Q_n$, we use the usual augmentation of the
filtration generated by $\pi^1,\ldots,\pi^5$.
Since the paths $t\mapsto t\wedge u$, $0\le u\le n$, form a compact
set, $\pi^2_t=t\wedge\tau$ for all $t\in[0,n]$ almost surely under
every $Q\in\mathfrak Q_n$.
The next lemma establishes compactness of $\mathfrak Q_n$ and shows
that the last three coordinates retain their interpretation as
quadratic variations and covariations under every $Q\in\mathfrak Q_n$.

\begin{lemma}\label{lem:common-integral-compactness}
The set $\mathfrak Q_n$ is compact. Under every $Q\in\mathfrak Q_n$,
$\tau$ is a stopping time, $\pi^1$ is a continuous martingale in $\overline D_n$ stopped
at $\tau$, and $\phi_{\mathcal T}(\pi^1)$ is a semimartingale in the same
filtration. The coordinate processes on $\Omega_n$ satisfy
\[
 (\pi^3,\pi^4,\pi^5)
 =\bigl([\pi^1], [\pi^1,\phi_{\mathcal T}(\pi^1)], [\phi_{\mathcal T}(\pi^1)]\bigr)
 \qquad Q\text{-almost surely}.
\]
With the constants in \eqref{eq:sdf-recovered-ellipticity}, there is
a predictable matrix process $a^Q$ on $\Omega_n$ such that
\[
 [\phi_{\mathcal T}(\pi^1)]_n\le n,\qquad
 d[\pi^1]_s=\mathbf1_{\{s\le\tau\}}a^Q_s\,ds,\qquad
 \nu_{\overline D_n} I_d\le a^Q_s\le C_{\overline D_n} I_d\quad\text{before }\tau,
\]
and
\[
 d[\pi^1,\phi_{\mathcal T}(\pi^1)]_s=d[\pi^1]_s\,\nabla\phi_{\mathcal T}(\pi^1_s),\qquad
 d[\phi_{\mathcal T}(\pi^1)]_s=\nabla\phi_{\mathcal T}(\pi^1_s)^\top
    d[\pi^1]_s\,\nabla\phi_{\mathcal T}(\pi^1_s).
\]
\end{lemma}

\begin{proof}
Let $\mathcal C_n$ be the set of finite convex combinations of the laws
defining $\mathfrak Q_n$.
Under each $R\in\mathcal C_n$, $\pi^1$ is a martingale by linearity.
Let $\mathcal H(R)$ denote the set of simple predictable processes
bounded by one on deterministic partitions in the $R$-augmented canonical
filtration. Since each constituent with positive weight is absolutely
continuous with respect to $R$, every $H\in\mathcal H(R)$ remains
predictable under each such constituent.
For every scalar component $U$ of $(\pi^1,\phi_{\mathcal T}(\pi^1))$,
Lemma~\ref{lem:common-integral-localization} and the It\^o isometry
therefore give, by averaging,
\[
 \sup_{R\in\mathcal C_n}\sup_{H\in\mathcal H(R)}
 \mathbb E^R\left|\int_0^t H_s\,dU_s\right|
 \le \sqrt{C_{\overline D_n}n}+\sqrt n+2n,\qquad 0\le t\le n.
\]
Thus $\phi_{\mathcal T}(\pi^1)$ is a semimartingale under each $R$
by the Bichteler--Dellacherie theorem
\citep[Section~VIII.4]{dellacherie1982probabilities}.
Moreover, Markov's inequality gives the uniform tightness condition
\citep[Definition~1-1]{MeminSlominski1991UT}
\begin{equation}\label{eq:common-integral-uniform-tightness}
 \lim_{K\to\infty}\sup_{R\in\mathcal C_n}\sup_{H\in\mathcal H(R)}
 R\left(\left|\int_0^t H_s\,dU_s\right|>K\right)=0,
 \qquad 0\le t\le n.
\end{equation}
The dyadic covariation sums converge in probability under each
constituent and hence under $R$, giving
\[
 (\pi^3,\pi^4,\pi^5)
 =\bigl([\pi^1],[\pi^1,\phi_{\mathcal T}(\pi^1)],
 [\phi_{\mathcal T}(\pi^1)]\bigr).
\]

By Lemma~\ref{lem:common-integral-localization} and the
Burkholder--Davis--Gundy inequality,
$\sup_{R\in\mathcal C_n}\mathbb E^R|\pi^1_t-\pi^1_s|^4\le c_n|t-s|^2$.
Since $\pi^1_0=x$ and $\phi_{\mathcal T}$ is continuous, the laws of
$(\pi^1,\phi_{\mathcal T}(\pi^1))$ are tight.
By \eqref{eq:common-integral-uniform-tightness} and
\citet[Corollary~1-9(a)]{MeminSlominski1991UT},
each pair of components converges jointly with its covariation along
any subsequence on which $(\pi^1,\phi_{\mathcal T}(\pi^1))$ converges in law.
This gives tightness of the last three coordinates.
Since $\pi^2$ ranges over a compact set, $\mathfrak Q_n$ is compact.

Fix $Q\in\mathfrak Q_n$ and choose $Q_k\in\mathcal C_n$ with
$Q_k\Rightarrow Q$. By \eqref{eq:common-integral-uniform-tightness} and
\citet[Lemma~1-2]{MeminSlominski1991UT} applied with all five coordinates,
$\phi_{\mathcal T}(\pi^1)$ is a semimartingale in the full canonical
filtration under $Q$.
The joint convergence above identifies $\pi^3,\pi^4,\pi^5$ with the
asserted brackets under $Q$, since each covariation is determined
by the corresponding pair of paths.
The martingale identities for $\pi^1$ pass to the limit by boundedness
and testing against bounded continuous functions of the past.
Moreover, $\tau$ is a stopping time by right continuity and
$\{\tau<t\}=\{\pi^2_t<t\}$ almost surely.

The conditions $\pi^1=\pi^1_{\cdot\wedge\tau}$, $\pi^5_n\le n$, and
\[
 \nu_{\overline D_n}(\pi^2_t-\pi^2_s)I_d
 \le \pi^3_t-\pi^3_s
 \le C_{\overline D_n}(\pi^2_t-\pi^2_s)I_d,
 \qquad 0\le s\le t\le n,
\]
hold under each $Q_k$ by Lemma~\ref{lem:common-integral-localization}
and pass to $Q$ by closedness. Backward difference quotients of
$\pi^3$ give the asserted predictable density $a^Q$.
Finally, applying Lemma~\ref{lem:stopped-eigenfunction-martingale}
to $\pi^1$ under $Q$ and taking the covariation with $\pi^1$ and
the quadratic variation in \eqref{eq:orthogonal-elimination-conclusion}
gives the two remaining identities.
\end{proof}

For $Q\in\mathfrak Q_n$ and $v\in C_c^\infty(D;\mathbb R^d)$,
Lemma~\ref{lem:common-integral-compactness} gives the two expressions
\begin{equation}\label{eq:direct-gradient-error}
\begin{aligned}
 F(Q,v)&:=\mathbb E^Q\!\left[\pi^5_n
     -2\int_0^n v(\pi^1_s)^\top d\pi^4_s
     +\int_0^n v(\pi^1_s)^\top d\pi^3_s\,v(\pi^1_s)\right]\\
 &=\mathbb E^Q\!\int_0^\tau\bigl(\nabla\phi_{\mathcal T}(\pi^1_s)-v(\pi^1_s)\bigr)^\top
       a^Q_s\bigl(\nabla\phi_{\mathcal T}(\pi^1_s)-v(\pi^1_s)\bigr)\,ds .
\end{aligned}
\end{equation}

\begin{lemma}\label{lem:common-integral-smooth-approximation}
For every sufficiently large $n$ with $x\in D_n$ and every integer $k\ge1$, there
exists a deterministic $v_{n,k}\in C_c^\infty(D;\mathbb R^d)$ such that
\[
 \sup_{Q\in\mathfrak Q_n} F(Q,v_{n,k})\le 2^{-4k}.
\]
\end{lemma}

\begin{proof}
By Lemma~\ref{lem:common-integral-compactness} and the covariation
inequality, the total variations of $\pi^3,\pi^4,\pi^5$ are uniformly
bounded over $\mathfrak Q_n$.
Hence the first line of \eqref{eq:direct-gradient-error} is affine
and continuous in $Q$ by continuity of the Stieltjes integrals
under uniform convergence with uniformly bounded total variation.
The second line is convex and continuous in $v$ with respect to
the supremum norm.

For each $Q\in\mathfrak Q_n$, define the finite measure
$\mu_Q(B)=\mathbb E^Q\int_0^\tau\mathbf1_{\{\pi^1_s\in B\}}\,ds$.
By Lemma~\ref{lem:common-integral-compactness},
$\int|\nabla\phi_{\mathcal T}|^2\,d\mu_Q\le n/\nu_{\overline D_n}$.
Thus smooth approximation in $L^2(\mu_Q;\mathbb R^d)$ and the upper
bound on $a^Q$ give $\inf_v F(Q,v)=0$ by the second line of
\eqref{eq:direct-gradient-error}. Since $\mathfrak Q_n$ is compact and
convex, Sion's minimax theorem
\citep[Corollary~3.3]{sion1958general} yields
\[
 \inf_{v\in C_c^\infty(D;\mathbb R^d)}
 \sup_{Q\in\mathfrak Q_n} F(Q,v)
 =
 \sup_{Q\in\mathfrak Q_n}
 \inf_{v\in C_c^\infty(D;\mathbb R^d)} F(Q,v)=0,
\]
which proves the claim.
\end{proof}

\begin{proof}[Proof of Proposition~\ref{prop:eigenfunction-martingale}\ref{item:factor-common-integral}]
We now work on $\Omega_*$ with the state process $X$.
For the fields from
Lemma~\ref{lem:common-integral-smooth-approximation}, set
\[
 J_t^{n,k}=\int_0^t\frac{v_{n,k}(X_s)^\top}{\phi_{\mathcal T}(X_s)}\,dX_s,
 \qquad t<\tau_{\mathrm{exp}} .
\]
The integrand is continuous before $\tau_{\mathrm{exp}}$. The pathwise
construction of \citet{Karandikar1995Pathwise}, localized at compact state
exits, gives an adapted version of $J^{n,k}$ depending only on $X$.

Fix $\mathbb P\in\mathscr P_x$ and let $Q\in\mathfrak Q_n$ be the joint law
on $\Omega_n$ corresponding to $\mathbb Q^{\mathbb P,n}$.
In particular, $(\pi^1,\tau)$ under $Q$ has the same law as
$((X_{t\wedge\sigma_n^{\mathbb P}})_{0\le t\le n},\sigma_n^{\mathbb P})$
under $\mathbb Q^{\mathbb P,n}$.
By Lemma~\ref{lem:common-integral-localization}, the stochastic integrals
up to the stopping time $\sigma_n^{\mathbb P}$ of \eqref{eq:common-integral-stop}
agree under
$\mathbb P$ and $\mathbb Q^{\mathbb P,n}$, and $X^{\sigma_n^{\mathbb P}}$
is a martingale under the latter measure.
Let $H^{\mathbb P}$ denote the right-hand side of \eqref{eq:common-state-integral}.
Doob's inequality, \eqref{eq:direct-gradient-error}, and
Lemma~\ref{lem:common-integral-smooth-approximation} give
\[
 \mathbb E^{\mathbb Q^{\mathbb P,n}}\!
 \left[\sup_{t\le\sigma_n^{\mathbb P}}|J_t^{n,k}-H_t^{\mathbb P}|^2\right]
 \le \frac{4 F(Q,v_{n,k})}{(\inf_{\overline D_n}\phi_{\mathcal T})^2}
 \le \frac{4\cdot 2^{-4k}}{(\inf_{\overline D_n}\phi_{\mathcal T})^2}.
\]
By Borel--Cantelli and equivalence, $J^{n,k}\to H^{\mathbb P}$ uniformly
on $[0,\sigma_n^{\mathbb P}]$, $\mathbb P$-almost surely, for every such $n$.

Set $I_t^{\phi_{\mathcal T}}=\limsup_{n\to\infty}\limsup_{k\to\infty}J_t^{n,k}$
on $\{t<\tau_{\mathrm{exp}}\}$ wherever the right-hand side is finite,
and set $I_t^{\phi_{\mathcal T}}=0$ elsewhere. This definition uses only $X$ and gives an
$(\mathcal F_t^*)$-adapted process. Under each $\mathbb P$, the preceding
uniform convergence holds on one event of full probability for all
sufficiently large $n$. Since $\sigma_n^{\mathbb P}\uparrow\tau_{\mathrm{exp}}$,
on that event the inner limit equals $H_t^{\mathbb P}$ for every
$t<\tau_{\mathrm{exp}}$ and all sufficiently large $n$ depending on $t$.
This proves \eqref{eq:common-state-integral} up to $\mathbb P$-indistinguishability.
\end{proof}

\section{Proofs and proof sketches for Section~\ref{sec:preliminaries}}
\label{app:prelim-proofs}

Throughout Sections~\ref{app:admissibility-proofs}
and~\ref{app:representation-proofs}, we assume that $G$ satisfies \ref{G1}--\ref{G3}
and that \eqref{eq:preliminary-lyapunov} holds for some proper function $\Xi\in C^2(D)$
and some constant $C_\Xi\ge0$.

\subsection{The upper generator}
\label{app:generator-proofs}

\begin{proof}[Proof sketch for Proposition~\ref{prop:upper-generating-function}]
To prove \eqref{eq:chosen-upper-generator}, we use the
sublinearity of $\overline{\mathcal G}^{\mathcal T}$, which follows
from \ref{V1}, together with a local form of the positive maximum
principle. For the pointwise generator, this principle states that
its value at $x$ is nonpositive whenever $f$ attains a nonnegative
global maximum at $x$ \citep[Lemma~2.1]{kuhn2021infinitesimal}.
Indeed, if $m=f(x)=\sup_D f\ge0$, then \ref{V1}--\ref{V2} give
\[
\frac{\mathcal T_h f(x)-f(x)}{h}
\le \frac{m\bigl(\mathcal T_h1(x)-1\bigr)}{h}
\le 0,\qquad h>0.
\]

To pass from this estimate at $x$ to the joint upper limit in
\eqref{eq:relaxed-upper-generator}, one first subtracts a small
quadratic perturbation and then uses Taylor's formula to move the
maximum to each nearby $y$ by an affine correction. By the finiteness
in Assumption~\ref{ass:local-specification}, the contribution of this
correction to the difference quotient tends to zero as $y\to x$,
uniformly for small $h$. Locality then extends the conclusion to any
$f$ with a nonnegative local maximum at $x$, giving
$\overline{\mathcal G}^{\mathcal T}f(x)\le0$.
See \citet[Lemma~A.1]{ParkCriensPark2026Global} for details.

Now suppose $J_x^2r=0$ and choose $q\in C_b^\infty(D)$ equal to $|\cdot-x|^2$ near $x$.
Since $r(y)=o(|y-x|^2)$, the function $r-\varepsilon q$ has a local maximum of zero at $x$ for every $\varepsilon>0$, so the local positive maximum principle and sublinearity give $\overline{\mathcal G}^{\mathcal T}r(x)\le \varepsilon\overline{\mathcal G}^{\mathcal T}q(x)\to0$ as $\varepsilon\downarrow0$.
Applying this bound to $f-g$ and $g-f$ and using sublinearity shows that $J_x^2f=J_x^2g$ implies $\overline{\mathcal G}^{\mathcal T}f(x)=\overline{\mathcal G}^{\mathcal T}g(x)$.
Since cutoff quadratic polynomials realize every jet, \eqref{eq:chosen-upper-generator} defines $G$ uniquely.
For \ref{G1}, \eqref{eq:chosen-upper-generator} shows that $G(x,\cdot)$ inherits the sublinearity of $\overline{\mathcal G}^{\mathcal T}$.
On each compact $K\Subset D$, the jets of a fixed cutoff polynomial basis form a continuously varying basis of $\mathsf J$.
For each basis function $\psi$, the functions $\overline{\mathcal G}^{\mathcal T}(\pm\psi)$ are upper semicontinuous and hence bounded above on $K$, which gives the Lipschitz estimate in \ref{G1} by sublinearity.
Joint upper semicontinuity follows from this estimate, \eqref{eq:chosen-upper-generator}, and the fact that $\overline{\mathcal G}^{\mathcal T}f$ is upper semicontinuous for every $f\in C_b^\infty(D)$.
For \ref{G2} and \ref{G3}, sublinearity of $G(x,\cdot)$ reduces the proof to showing that $G(x,0,0,-H)\le0$ for every $H\in\mathbb S_+^d$ and that $G(x,1,0,0)\le0$.
By \eqref{eq:chosen-upper-generator}, these inequalities follow by applying the local positive maximum principle at $x$ to a cutoff quadratic equal to $-\frac12(y-x)^\top H(y-x)$ near $x$ and to the constant function $1$, respectively.
For details, see \citet[Proposition~2.1]{ParkCriensPark2026Global}.
\end{proof}

\subsection{Admissible laws}
\label{app:admissibility-proofs}

For $s\ge0$, $x\in D$ and $\mathbb P\in\mathcal P_{s,x}(G)$,
\eqref{eq:no-fixed-time-killing} and \eqref{eq:lifetime-properties} follow from
\eqref{eq:generic-killing-compensator} alone. We also need the following estimates in the proof
of Proposition~\ref{prop:representation} and in Appendix~\ref{app:sdf-examples}.

\begin{lemma}\label{lem:admissible-law-estimates}
Let $s\ge0$, $x\in D$, and $\mathbb P\in\mathcal P_{s,x}(G)$.
For every $n$ with $x\in D_n$ and every $s<T<\infty$,
\begin{equation}\label{eq:live-compact-containment-here}
\mathbb P(\tau_n^s\le T,\ \tau_n^s<\zeta)
\le\frac{e^{C_\Xi(T-s)}\Xi(x)}{\inf_{D\setminus D_n}\Xi}.
\end{equation}
Moreover, if $\overline{B_{2r}(z)}\Subset D$ and $\rho:=\inf\{v\ge0:X_v\notin B_{2r}(z)\}$, then
\begin{equation}\label{eq:local-live-exit-here}
\sup_{y\in B_r(z)}\ \sup_{\mathbb P\in\mathcal P_y(G)}
\mathbb P(\rho\le t,\ \rho<\zeta)=O(t^2)
\qquad(t\downarrow0).
\end{equation}
\end{lemma}

\begin{proof}
Let $\mathbb P\in\mathcal P_{s,x}(G)$, and let $\xi=(c,b,a)$ be a progressively measurable process as in \eqref{eq:generic-killing-compensator}--\eqref{eq:generic-live-characteristics}.
By \eqref{eq:support-representation} and \eqref{eq:preliminary-lyapunov}, $L^{\xi_r}\Xi(X_r)\le C_\Xi\Xi(X_r)$ before killing.
By \eqref{eq:generic-killing-compensator} and \eqref{eq:generic-live-characteristics}, the drift of $e^{-C_\Xi(t-s)}\Xi(X_t)\mathbf1_{\{t<\zeta\}}$ up to $T\wedge\tau_n^s$ is therefore nonpositive, so the stopped process is a nonnegative supermartingale.
On $\{\tau_n^s\le T,\ \tau_n^s<\zeta\}$ its value at that time is at least $e^{-C_\Xi(T-s)}\inf_{D\setminus D_n}\Xi$, which proves \eqref{eq:live-compact-containment-here}.
Properness of $\Xi$ makes the bound tend to zero as $n\to\infty$.

For \eqref{eq:local-live-exit-here}, start at $y\in B_r(z)$ and stop \eqref{eq:generic-live-characteristics} at $t\wedge\rho$.
Local boundedness of \eqref{eq:support-correspondence} on $\overline{B_{2r}(z)}$ bounds the drift displacement by $Ct$ and the trace of the quadratic variation by $Ct$, uniformly over the indicated laws.
For $Ct\le r/2$, an exit before killing and by time $t$ requires the stopped martingale to move at least $r/2$ from its initial value.
The fourth-moment maximal inequality bounds the probability of this event by a constant times $t^2$.
See also \citet[Lemma~3.3 and Supplementary Proposition~E.3]{ParkCriensPark2026Global}.
\end{proof}

With $c=0$ and fixed coefficients $b_r=b(X_r)$ and $a_r=a(X_r)$, the martingale condition in Lemma~\ref{lem:law-martingale-characterization}\ref{part:law-characterization-linear} below takes the form of the generalized martingale problem in \citet[Section~1.13]{pinsky1995positive}.

\begin{lemma}\label{lem:law-martingale-characterization}
Fix $s\ge0$, $x\in D$, and $\mathbb P\in\mathcal M$ with $\mathbb P(X_r=x\text{ for all }0\le r\le s)=1$.
The following are equivalent.
\begin{enumerate}[resultparts]
\item\label{part:law-characterization-membership}
$\mathbb P\in\mathcal P_{s,x}(G)$ as defined in Section~\ref{sec:preliminaries} by \eqref{eq:support-correspondence} and \eqref{eq:generic-killing-compensator}--\eqref{eq:generic-live-characteristics}.
\item\label{part:law-characterization-linear}
There is a progressively measurable $\xi=(c,b,a)$ with $\xi_r\in\mathfrak A_G(X_r)$ for $dr\otimes\mathbb P$-almost every $(r,\omega)$ on $\{s\le r<\zeta\}$ such that, for every $f\in C^2(D)$, the process
\begin{equation}\label{eq:killed-characteristics}
\left(
f(X_t)\mathbf1_{\{t<\zeta\}}-f(x)
-\int_s^t L^{\xi_r}f(X_r)\mathbf1_{\{r<\zeta\}}\,dr
\right)_{t\ge s}
\end{equation}
is a local $\mathbb P$-martingale when stopped at any $\rho$ as in \eqref{eq:generic-live-characteristics}.
\item\label{part:law-characterization-supermartingale}
$\mathbb P$ solves the $G$-supermartingale problem, meaning that for every $f\in C_b^\infty(D)$ and every $n$ with $x\in D_n$, the process
\begin{equation}\label{eq:G-supermartingale-problem}
\left(
f(X_{t\wedge\tau_n^s})\mathbf1_{\{t\wedge\tau_n^s<\zeta\}}-f(x)
-\int_s^{t\wedge\tau_n^s}G[f](X_r)\mathbf1_{\{r<\zeta\}}\,dr
\right)_{t\ge s}
\end{equation}
is a $\mathbb P$-supermartingale.
\end{enumerate}
\end{lemma}

\begin{proof}[Proof sketch]
For \ref{part:law-characterization-membership}$\Rightarrow$\ref{part:law-characterization-linear}, apply It\^o's formula to $f(X^\rho)$ in \eqref{eq:generic-live-characteristics} and multiply by $1-N^\zeta_{t\wedge\rho}$. The product rule and \eqref{eq:generic-killing-compensator} give the drift $L^{\xi_r}f(X_r)\mathbf1_{\{r<\zeta\}}\,dr$ up to $\rho$.
For \ref{part:law-characterization-linear}$\Rightarrow$\ref{part:law-characterization-supermartingale}, stop \eqref{eq:killed-characteristics} at $T\wedge\tau_n^s$. The stopped local martingale is bounded, and \eqref{eq:support-representation} gives $G[f](X_r)-L^{\xi_r}f(X_r)\ge0$ before killing. Subtracting the time integral of this difference up to killing and exit gives \eqref{eq:G-supermartingale-problem} on $[s,T]$.

For \ref{part:law-characterization-supermartingale}$\Rightarrow$\ref{part:law-characterization-membership}, fix $n$ with $x\in D_n$. The Doob--Meyer decompositions of \eqref{eq:G-supermartingale-problem} for $f$ and $-f$ show that the predictable finite-variation part of $f(X_{t\wedge\tau_n^s})\mathbf1_{\{t\wedge\tau_n^s<\zeta\}}$ is $\int_s^{t\wedge\tau_n^s}\alpha_r^f\mathbf1_{\{r<\zeta\}}\,dr$, where $dr\otimes\mathbb P$-almost everywhere on $\{s<r<\tau_n^s\}$,
\[
-G[-f](X_r)\le\alpha_r^f\le G[f](X_r).
\]
The test $1$ gives $c_r=\alpha_r^1$, so $-c_r$ is the density of the stopped killing compensator. Use test functions equal to $y_i$ and $y_i y_j$ on a neighborhood of $\overline D_n$. Restoring the value at the killing jump and applying the product rule gives the drift and covariation densities in \eqref{eq:generic-live-characteristics},
\[
b_r^i=\alpha_r^{y_i}-c_r X_r^i,\qquad
a_r^{ij}=\alpha_r^{y_i y_j}-X_r^i b_r^j-X_r^j b_r^i-c_rX_r^iX_r^j.
\]
It\^o's formula now gives $\alpha_r^f=L^{\xi_r}f(X_r)$ for $\xi=(c,b,a)$. Applying the upper bound to a countable family of cutoff quadratic polynomials with pointwise dense jets, and using \ref{G1}, gives $\langle\xi_r,Z\rangle_{\mathsf J}\le G(X_r,Z)$ for every $Z\in\mathsf J$ outside a common $dr\otimes\mathbb P$-null set. Hence $\xi_r\in\mathfrak A_G(X_r)$ by \eqref{eq:support-correspondence}.
By uniqueness, the stopped characteristics agree on overlapping localizations, so their densities can be patched and a raw progressively measurable version of $\xi$ chosen. Using \eqref{eq:preliminary-lyapunov} as in the proof of Lemma~\ref{lem:admissible-law-estimates} gives \eqref{eq:live-compact-containment-here} and excludes continuous explosion. The stopped compensators therefore give \eqref{eq:generic-killing-compensator} on every finite horizon, proving \ref{part:law-characterization-membership}. See \citet[Proposition~3.1 and Appendix~B]{ParkCriensPark2026Global}.
\end{proof}

The following proposition shows that $\mathcal P(G)$ is an uncertainty structure.

\begin{proposition}\label{prop:admissible-law-nonemptiness}
For every $(s,x)\in[0,\infty)\times\widehat D$, we have $\mathcal P_{s,x}(G)\ne\varnothing$.
Hence $\mathcal P(G)$ is an uncertainty structure.
\end{proposition}

\begin{proof}[Proof sketch]
Fix $s\ge0$ and $x\in D$. First assume that for each compact $K\Subset D$ there is a $\nu_K>0$ such that $a\ge\nu_K I_d$ for every $y\in K$ and $(c,b,a)\in\mathfrak A_G(y)$.
By Lemma~\ref{lem:support-correspondence-properties}, \eqref{eq:support-correspondence} admits a locally bounded Borel selector $\widehat\xi=(c,b,a)$.
Localizing \citet[Theorem~3(b)]{Krylov1973MarkovSelection} gives a weak diffusion with drift $b$ and covariance $a$ up to explosion. Hold the path at $x$ up to $s$, start the diffusion at time $s$, and kill it at rate $-c$.
Since $L^{\widehat\xi(y)}\Xi(y)\le G[\Xi](y)\le C_\Xi\Xi(y)$, It\^o's formula up to $\rho_n:=T\wedge\tau_n^s$ gives
\[
\mathbb E\!\left[
e^{-C_\Xi(\rho_n-s)}\Xi(X_{\rho_n})
\mathbf1_{\{\rho_n<\zeta\}}\right]\le\Xi(x)
\qquad(T>s,\ x\in D_n).
\]
On $\{\tau_n^s\le T,\ \tau_n^s<\zeta\}$ this yields \eqref{eq:live-compact-containment-here}, whose right-hand side tends to zero by properness of $\Xi$. This excludes continuous explosion before killing.
With $\xi_r=\widehat\xi(X_r)$ before killing, the killed law satisfies the local martingale condition in Lemma~\ref{lem:law-martingale-characterization}\ref{part:law-characterization-linear} and therefore belongs to $\mathcal P_{s,x}(G)$.

For general $G$, Supplementary Proposition~F.1(i)--(iv) of \citet{ParkCriensPark2026Global} gives continuous outer approximations $\widetilde G_j\ge G$ whose support correspondences are bounded uniformly in $j$ on each compact subset of $D$. Taking the approximations with index $2j$ gives
$\widetilde G_{2j}[\Xi]\le(C_\Xi+1/(2j))\Xi$ and
$\limsup_{j\to\infty,\,(y,Y)\to(x,Z)}\widetilde G_{2j}(y,Y)\le G(x,Z)$.
Set
\[
G_j(x,z,p,H):=\widetilde G_{2j}(x,z,p,H)
+\frac{\operatorname{tr}H}{2j(1+|\Delta\Xi(x)|)}.
\]
Adding $I_d/[j(1+|\Delta\Xi(x)|)]$ to each covariance matrix gives local uniform ellipticity and preserves the uniform local coefficient bounds. Since $\Xi\ge1$, we have $G_j[\Xi]\le(C_\Xi+1)\Xi$.
Choose $\mathbb P_j\in\mathcal P_{s,x}(G_j)$ by the elliptic case. These bounds give tightness. Since the added term vanishes locally uniformly,
$\limsup_{j\to\infty,\,y'\to y}G_j[f](y')\le G[f](y)$ for every $f\in C_b^\infty(D)$ and $y\in D$.
Thus every weak limit has past constant at $x$ through $s$ and solves the $G$-supermartingale problem \citep[Supplementary Propositions~E.5 and~E.10(i)--(ii)]{ParkCriensPark2026Global}.
By Lemma~\ref{lem:law-martingale-characterization}\ref{part:law-characterization-supermartingale}, every such limit belongs to $\mathcal P_{s,x}(G)$. Finally, $\mathcal P_{s,\Delta}(G)=\{\delta_\Delta\}$ by definition.
\end{proof}

\begin{proposition}\label{lem:admissible-law-families}
The uncertainty structure $\mathcal P(G)$ is time-homogeneous and stable.
\end{proposition}

\begin{proof}[Proof sketch]
We use the $G$-supermartingale characterization of $\mathcal P_{s,x}(G)$ in Lemma~\ref{lem:law-martingale-characterization}\ref{part:law-characterization-supermartingale}.
Time shifts preserve the supermartingale condition, the defining inequalities are linear in the law, and the standard martingale problem arguments of \citet{stroock1997multidimensional} give stability.
For the full proof, see \citet[Proposition~3.4 and Supplementary Appendix~E]{ParkCriensPark2026Global}.
\end{proof}

\subsection{Stochastic representation}
\label{app:representation-proofs}

We now establish the inclusion in Proposition~\ref{prop:representation}\ref{item:structure-representation}.
Lemma~\ref{lem:sdf-smooth-test} uses the same partition argument,
localized at the stopping times in \eqref{eq:sdf-test-localization}, to prove \eqref{eq:sdf-weighted-smooth-test}.

\begin{proposition}\label{prop:recovered-characteristics}
Suppose that $\mathcal T$ satisfies Assumption~\ref{ass:local-specification} and that $G$ is its upper generating function in \eqref{eq:chosen-upper-generator}.
Then, for every $(s,x)\in[0,\infty)\times\widehat D$,
\begin{equation}\label{eq:recovered-generator-inclusion}
\mathcal R^{\mathcal T}_{s,x}\subseteq\mathcal P_{s,x}(G).
\end{equation}
\end{proposition}

\begin{proof}[Proof sketch]
At $x=\Delta$, \eqref{eq:recovered-generator-inclusion} follows from the constant past and absorption.
Fix $\mathbb P\in\mathcal R^{\mathcal T}_{s,x}$ with $x\in D$, $f\in C_b^\infty(D)$, and $n$ with $x\in D_n$.
For any continuous $q>G[f]$ on $\overline D_n$, \eqref{eq:relaxed-upper-generator} and \eqref{eq:chosen-upper-generator} give $\mathcal T_hf-f\le hq$ there for all sufficiently small $h>0$.
Taking $R=r+h$ in \eqref{eq:recovered-structure} therefore bounds the conditional expected increment of $f(X_t)\mathbf1_{\{t<\zeta\}}$ over $[r,r+h]$ by $h q(X_r)$ on $\{r<\tau_n^s\}$.
Summing over a time partition stopped at the first grid point at or after $\tau_n^s$ and letting the mesh tend to zero gives the supermartingale inequality in \eqref{eq:G-supermartingale-problem} with $q$ in place of $G[f]$.
Letting $q\downarrow G[f]$ verifies the supermartingale condition in Lemma~\ref{lem:law-martingale-characterization}\ref{part:law-characterization-supermartingale}, which gives $\mathbb P\in\mathcal P_{s,x}(G)$.
\end{proof}

\begin{proof}[Proof sketch for Proposition~\ref{prop:representation}]
We first prove part~\ref{item:structure-representation}. In view of \eqref{eq:recovered-generator-inclusion},
it remains to prove \eqref{eq:valuation-representation}.
By \eqref{eq:chosen-upper-generator}, the generator inequality in
\citet[Theorem~4.1]{ParkCriensPark2026Global} holds with equality.
Thus, for every $t\ge0$, $x\in D$ and $f\in\operatorname{USC}_b(D)$,
\[
 \mathcal T_t f(x)\le
 \sup_{\mathbb P\in\mathcal P_x(G)}\mathbb E^{\mathbb P}[f(X_t)].
\]
The construction in \citet[Proposition~3.16]{ParkCriensPark2026Global}
then yields a law in $\mathcal R_x^{\mathcal T}$ attaining the value
$\mathcal T_t f(x)$. The reverse bound over $\mathcal R_x^{\mathcal T}$
follows from \eqref{eq:recovered-structure}, proving \eqref{eq:valuation-representation}.

For part~\ref{item:structure-stability}, time shifts preserve \eqref{eq:recovered-structure}, so \eqref{eq:valuation-representation}
gives nonempty fibers for all $s\ge0$ and $x\in D$.
For $x=\Delta$, the law concentrated on the constant path suffices.
By \ref{V3} and \ref{V5}, \eqref{eq:recovered-structure} is equivalent to requiring
\begin{equation}\label{eq:conditional-terminal-domination-here}
\mathbb E^{\mathbb P}[F g(X_v)\mathbf1_{\{v<\zeta\}}]
\le \mathbb E^{\mathbb P}[F (\mathcal T_{v-r}g)(X_r)\mathbf1_{\{r<\zeta\}}]
\end{equation}
for all $s\le r\le v$, $g\in C_b(D)$, and $0\le F\in L^\infty(\mathcal F_r)$.
As in the classical theory of martingale problems \citep{stroock1997multidimensional}, conditioning \eqref{eq:conditional-terminal-domination-here} at a deterministic time gives the same inequalities for the law in \eqref{eq:restarted-conditioning}, and the tower property preserves the inequalities under the concatenation in \eqref{eq:restarted-concatenation}.
By \eqref{eq:recovered-generator-inclusion} and Proposition~\ref{lem:admissible-law-families}, the restarted laws already belong to $\mathcal P(G)$ almost surely. Hence the countable tests in
\citet[Lemma~3.15 and Supplementary Propositions~D.3 and~E.12(iii)]{ParkCriensPark2026Global}
allow a single exceptional set for all these inequalities.
For topological stability and the details of these arguments, see \citet[Proposition~3.17 and Supplementary Proposition~E.12]{ParkCriensPark2026Global}.
\end{proof}

\section{Models and calculations for Section~\ref{sec:pricing-applications}}
\label{app:sdf-examples}

We consider the three models in Section~\ref{sec:pricing-applications}.
In Section~\ref{subsec:lawwise-factors}, aggregation fails in the model of Remark~\ref{rem:sdf-aggregation-failure} and holds
in that of Remark~\ref{rem:sdf-kim-park}. The model of Remark~\ref{rem:sdf-strict-local} in Section~\ref{subsec:sdf-symmetry} shows
that even when the factors aggregate, $M_T$ need not be a probability
density under every model. In each case, we define $\mathcal T$ by
\eqref{eq:sdf-representation}.
Under Definition~\ref{def:sdf-realization}\ref{itm:sdf-realization-space}--\ref{itm:sdf-realization-restarts}, $\mathcal T_0=I$ and \ref{V1}--\ref{V2} follow directly.
Conditioning and pasting with \eqref{eq:sdf-shift} give the semigroup identity \ref{V5}
on bounded upper semianalytic payoffs \citep[Theorem~2.3]{nutz2013constructing}.
Thus, once \ref{V3} and \ref{V4} are verified, \eqref{eq:sdf-representation} defines a dynamic
sublinear valuation in the sense of Definition~\ref{def:valuation}.

For the first two models, we use the following sufficient condition for
Assumption~\ref{ass:long-term}\ref{ass:lyapunov}. Suppose that Assumptions~\ref{ass:local-specification} and~\ref{ass:long-term}\ref{ass:local-specification-local-ellipticity} hold and that
there exist a proper function $V\in C^2(D)$ with $V\ge1$, a constant
$C_0\ge0$ and a continuous nonnegative proper function $\ell$ such that
\[
 G[V]\le(C_0-\ell)V\quad\text{on }D.
\]
Choose a ball $B_r(x_0)\Subset D$ and define
$\psi(x)=\exp\!\bigl(-1/(r^2-|x-x_0|^2)\bigr)$ on $B_r(x_0)$
and $\psi(x)=0$ elsewhere.
By Assumption~\ref{ass:long-term}\ref{ass:local-specification-local-ellipticity} and the local boundedness of $\mathfrak A_G$
in Lemma~\ref{lem:support-correspondence-properties}, this choice satisfies \eqref{eq:lower-lyapunov-test} for some $\beta\ge0$.
For any $\alpha>\beta$, choose a nonempty compact set $K_V\Subset D$
containing $\{\ell\le C_0+\alpha\}$. Then $G[V]\le-\alpha V$ on
$D\setminus K_V$, so \eqref{eq:geometric-lyapunov} holds for sufficiently large $C$.
This proves Assumption~\ref{ass:long-term}\ref{ass:lyapunov} with $\beta/\alpha$ arbitrarily small.

\subsection{Equivalent laws with different factors}
\label{app:sdf-aggregation-failure}

On $\Omega_*=C([0,\infty),\mathbb R)$, let $X$ be the coordinate process,
$\mathcal F$ the Borel $\sigma$-field, $\mathcal F_t^0=\sigma(X_r:0\le r\le t)$,
and $\vartheta_s\omega=\omega(s+\cdot)$. For $x\in\mathbb R$, let
$\mathscr P_x$ consist of all laws under which
\begin{equation}\label{eq:aggregation-counter-controlled-state}
 dX_t=(-X_t+u_t)\,dt+dW_t,\qquad X_0=x,\qquad 0\le u_t\le1,
\end{equation}
for some predictable $u$ and Brownian motion $W$ in the usual augmentation
of $(\mathcal F_t^0)$. To specify the discount factor, set
\begin{equation}\label{eq:aggregation-counter-profile}
 \varphi(y)=2+\tanh y,\qquad
 F(y)=\frac{\frac12\varphi''(y)+(1-y)\varphi'(y)}{\varphi(y)} .
\end{equation}
Choose $\lambda_0>\max\{0,-\inf F\}$ and put $c=-\lambda_0-F$. For
$f\in\operatorname{USC}_b(\mathbb R)$, consider the valuation
\begin{equation}\label{eq:aggregation-counter-valuation}
 \mathcal T_t f(x)=\sup_{\mathbb P\in\mathscr P_x}
                     \mathbb E^{\mathbb P}[\mathsf{S}_t f(X_t)],
 \qquad
 \mathsf{S}_t=\exp\!\left(\int_0^t c(X_r)\,dr\right).
\end{equation}

To verify the assumptions on \eqref{eq:aggregation-counter-valuation}, we distinguish
the generator of the controlled state from that of the discounted valuation. Put
\begin{equation}\label{eq:aggregation-counter-generators}
 G_0(y,z,p,H)=\frac12 H-yp+p^+,\qquad
 G(y,z,p,H)=c(y)z+G_0(y,z,p,H).
\end{equation}
By \eqref{eq:aggregation-counter-profile}, $1<\varphi<3$,
$\varphi'>0$, and $F$ is smooth and bounded. Hence $c$ is bounded
and strictly negative.

\begin{proposition}\label{prop:counterexample-valuation}
Equation~\eqref{eq:aggregation-counter-valuation} defines a dynamic
sublinear valuation with stochastic realization
$(\Omega_*,\mathcal F,(\mathscr P_x)_{x\in\mathbb R},
(\mathcal F_t^0)_{t\ge0},(\vartheta_t)_{t\ge0},X,\mathsf{S})$
as specified above.
It satisfies Assumptions~\ref{ass:local-specification} and~\ref{ass:long-term}
with upper generating function $G$ in \eqref{eq:aggregation-counter-generators}.
Its normalized positive eigenpair in \eqref{eq:original-critical-eigenpair} is
\[
 (\lambda_{\mathcal T},\phi_{\mathcal T})
 =\bigl(\lambda_0,\varphi/\varphi(x_\circ)\bigr).
\]
\end{proposition}

\begin{proof}
We verify Definition~\ref{def:sdf-realization} and Assumption~\ref{ass:local-specification} for
\eqref{eq:aggregation-counter-controlled-state} and \eqref{eq:strict-state}
together. In both cases $G[f]=G_0[f]+cf$, where $c$ is continuous,
bounded and nonpositive. For \eqref{eq:strict-state}, we use
\eqref{eq:strict-generators} with $c=-r$.
The argument requires $G_0[V]\le CV$ for a proper $V\in C^2(\mathbb R)$
with $V\ge1$. For \eqref{eq:aggregation-counter-controlled-state}, take
$V(y)=e^{\eta y^2}$ with $0<\eta<1/2$. Then \eqref{eq:aggregation-counter-generators} gives
\begin{equation}\label{eq:aggregation-counter-lyapunov}
 \frac{G[V]}V\le\frac{G_0[V]}V
 =\eta+(2\eta^2-2\eta)y^2+2\eta y^+
 \le 2\eta-\eta(1-2\eta)y^2.
\end{equation}
The proof of Proposition~\ref{prop:strict-valuation} verifies the
corresponding bound for \eqref{eq:strict-state}.

For $G_0$, the killing rate is zero and \eqref{eq:lifetime-properties}
excludes continuous explosion.
By \eqref{eq:support-correspondence}, the possible drift and covariance pairs at $y$ are
$(-y+u,1)$ and $(r(y)-10-3u,2+4u)$, respectively, with $u$ in the
indicated ranges. In \eqref{eq:generic-live-characteristics} we recover a predictable $u$
from the drift in the first case and the covariance in the second.
Integrating the reciprocal square root of the covariance rate against
the local martingale part gives a Brownian motion. Conversely, both equations
give the required characteristics. Thus $\mathscr P_x=\mathcal P_x(G_0)$
on $C([0,\infty),\mathbb R)$ in each case.

This space is Polish with a countably generated raw filtration at each
time. Propositions~\ref{prop:admissible-law-nonemptiness}
and~\ref{lem:admissible-law-families} applied to $G_0$ give nonempty fibers, a closed graph,
compactness over compact sets of initial states, and stability under
conditioning and pasting for the shifts $\vartheta_s$. Moreover,
$\mathsf S_t=\exp(\int_0^t c(X_s)\,ds)$ satisfies \eqref{eq:sdf-shift} and
$0<\mathsf S_t\le1$ on every path. For $f\in\operatorname{USC}_b(\mathbb R)$,
$(t,\omega)\mapsto\mathsf S_t(\omega)f(\omega(t))$ is bounded and upper
semicontinuous. Thus the supremum in \eqref{eq:sdf-representation} is attained.
For $(t_j,x_j)\to(t,x)$, taking a convergent subsequence of maximizing
laws along the upper limit and applying the Portmanteau inequality gives
\ref{V4}. For $f_j\downarrow f$ at fixed $(t,x)$, apply the same argument
to $f_j\le f_k$ for $j\ge k$ and then let $k\to\infty$ to obtain \ref{V3}.
The argument at the beginning of Appendix~\ref{app:sdf-examples} now gives
the remaining properties in Definition~\ref{def:valuation}.

For $f\in C_b^\infty(\mathbb R)$, fix $x$ and let $\rho$ be the first
exit from a bounded open interval centered at $x$. By
\eqref{eq:local-live-exit-here} and $\mathsf S\le1$, stopping at $\rho$
changes $\mathbb E^{\mathbb P}[\mathsf S_h f(X_h)]$ by $O(h^2)$ uniformly
over $y$ near $x$ and $\mathbb P\in\mathscr P_y$. It\^o's formula bounds
the stopped expected increment by
\[
 \mathbb E^{\mathbb P}\!\int_0^{h\wedge\rho}
 \mathsf S_s G[f](X_s)\,ds=hG[f](x)+o(h)
 \qquad(h\downarrow0,\ y\to x).
\]
Indeed, the coefficients are bounded up to $\rho$, so
$\mathbb E^{\mathbb P}\sup_{s\le h}|X_{s\wedge\rho}-y|^2=O(h)$
uniformly, and $G[f]$ is continuous. The drift of $\mathsf S f(X)$ is affine in $u$.
The choices $u_t=0$ and $u_t=1$ in \eqref{eq:aggregation-counter-controlled-state}, and
$u_t=0$ and $u_t=4e^{X_t/4}$ in \eqref{eq:strict-state}, give global solutions
by local Lipschitz continuity and $G_0[V]\le CV$.
In each case, choose the endpoint maximizing the drift at $x$.
Repeating the calculation with the corresponding continuous generator
gives the matching lower bound. Thus \eqref{eq:relaxed-upper-generator} yields
$\overline{\mathcal G}^{\mathcal T}f=G[f]$ in both cases.

We return to \eqref{eq:aggregation-counter-controlled-state}.
The covariance is one, so Assumption~\ref{ass:long-term}\ref{ass:local-specification-local-ellipticity} holds.
By \eqref{eq:aggregation-counter-lyapunov}, the argument at the beginning
of Appendix~\ref{app:sdf-examples} applies with $C_0=2\eta$ and
$\ell(y)=\eta(1-2\eta)y^2$, giving Assumption~\ref{ass:long-term}\ref{ass:lyapunov}.
It\^o's formula and \eqref{eq:aggregation-counter-profile} now give
\begin{equation}\label{eq:aggregation-counter-eigenprocess}
 d\bigl(e^{\lambda_0t}\mathsf{S}_t\varphi(X_t)\bigr)
 =e^{\lambda_0t}\mathsf{S}_t\varphi'(X_t)\bigl[dW_t+(u_t-1)\,dt\bigr].
\end{equation}
The stochastic integral is square integrable on each finite horizon
since $\mathsf{S}\le1$ and $\varphi'$ is bounded. The drift is nonpositive for
every $u$ and vanishes for $u\equiv1$. Taking the supremum in
\eqref{eq:aggregation-counter-valuation} gives
$\mathcal T_t\varphi=e^{-\lambda_0t}\varphi$. Since $\varphi$ is bounded and strictly positive, uniqueness in
Corollary~\ref{cor:critical-eigenpair-uniqueness} gives $\lambda_{\mathcal T}=\lambda_0$ and
$\phi_{\mathcal T}=\varphi/\varphi(x_\circ)$ in \eqref{eq:original-critical-eigenpair}.
\end{proof}

\begin{proposition}\label{prop:counterexample-factors}
Fix $x\in\mathbb R$. For $\mathbb P\in\mathscr P_x$ with $u,W$ as in
\eqref{eq:aggregation-counter-controlled-state}, the factors in Proposition~\ref{prop:sdf-model-factors} satisfy
\begin{equation}\label{eq:aggregation-counter-K}
\begin{aligned}
 K_t^{\mathbb P}&=\int_0^t(1-u_s)\frac{\varphi'(X_s)}{\varphi(X_s)}\,ds,\\
 M_t^{\mathbb P}&=\mathcal E\!\left(\int_0^\cdot
             \frac{\varphi'(X_s)}{\varphi(X_s)}\,dW_s\right)_t.
\end{aligned}
\end{equation}
The controls $u^0\equiv0$ and $u^1_s=\mathbf1_{\{s\le1\}}$ yield
equivalent laws $\mathbb P_0,\mathbb P_1\in\mathscr P_x$ under which
$K_1^{\mathbb P_0}>0$ and $K_1^{\mathbb P_1}=0$, respectively, almost surely.
Thus neither family of factors admits a common version over $\mathscr P_x$.
\end{proposition}

\begin{proof}
By Proposition~\ref{prop:counterexample-valuation} and Corollary~\ref{cor:robust-sdf-factorization},
$N_t=e^{\lambda_0t}\mathsf{S}_t\varphi(X_t)/\varphi(x)$.
Dividing \eqref{eq:aggregation-counter-eigenprocess} by
$e^{\lambda_0t}\mathsf{S}_t\varphi(X_t)$ gives the local martingale and
finite-variation parts of $dN_t/N_t$. Taking the stochastic exponential
and using uniqueness in Proposition~\ref{prop:sdf-model-factors} yields \eqref{eq:aggregation-counter-K}.
To see why the factors fail to aggregate, let $\mathbb P_0$ be the state
law for $u^0$. Under $\mathbb P_0$, $W_t=X_t-x+\int_0^t X_s\,ds$ is
Brownian. The density
\begin{equation}\label{eq:aggregation-counter-equivalence}
 \frac{d\mathbb P_1}{d\mathbb P_0}=\exp(W_1-\frac12)
\end{equation}
is strictly positive and has expectation one. Thus \eqref{eq:aggregation-counter-equivalence}
defines an equivalent law on the entire state path space. By Girsanov's formula,
$W_t-(t\wedge1)$ is Brownian under $\mathbb P_1$, so the control in
\eqref{eq:aggregation-counter-controlled-state} is $u^1$. Thus $\mathbb P_0,\mathbb P_1\in\mathscr P_x$ are equivalent
on $\mathcal F$. Since $\varphi'/\varphi>0$, \eqref{eq:aggregation-counter-K} gives
$K_1^{\mathbb P_0}>0$ $\mathbb P_0$-almost surely and
$K_1^{\mathbb P_1}=0$ $\mathbb P_1$-almost surely.
Equivalence precludes a common $K_1$ and hence a common $M$, since $K=\log(M/N)$.
This proves Remark~\ref{rem:sdf-aggregation-failure} and rules out a common predictable version in
\eqref{eq:sdf-common-drift-density} by Theorem~\ref{prop:sdf-lawwise-decomposition}.
\end{proof}

\subsection{Volatility uncertainty under \texorpdfstring{$G$}{G}-expectation}
\label{app:kim-park-verification}

Consider the model of
\citet[Section~6]{KimPark2025} under their
Assumption~6.1. Let $\Gamma$ be the compact convex covariance set of the
driving $G$-Brownian motion. Write $k=(k_{ij})$ and assume that
\begin{equation}\label{eq:kim-park-coefficient-conditions}
 r(x)+\operatorname{tr}(\gamma k(x))\ge\frac12 v(x)^\top \gamma v(x),
 \qquad \sigma(x)\sigma(x)^\top>0
 \qquad (x\in\mathbb R^m,\ \gamma\in\Gamma).
\end{equation}
The second condition is Assumption~5.2 of \citet{KimPark2025}.

On the space $\Omega_*$ of continuous paths $(B,X,\mathsf{S})$ in
$\mathbb R^d\times\mathbb R^m\times(0,\infty)$ with $B_0=0$ and $\mathsf{S}_0=1$,
take $\mathcal F$ to be the Borel $\sigma$-field and $(\mathcal F_t^0)$ the raw coordinate filtration.
Let $\mathscr P_x$ consist of all laws under which $X_0=x$,
$B$ is a martingale with $d[B]_t=\alpha_t\,dt$ for some predictable $\Gamma$-valued $\alpha$,
and
\begin{equation}\label{eq:kim-park-state-and-kernel}
\begin{aligned}
 dX_t &= b(X_t)\,dt+\sum_{i,j=1}^d h_{ij}(X_t)\,d[B^i,B^j]_t
                    +\sigma(X_t)\,dB_t,\\
 d\log \mathsf{S}_t &= -r(X_t)\,dt-\sum_{i,j=1}^d k_{ij}(X_t)\,d[B^i,B^j]_t
                    -v(X_t)\cdot dB_t .
\end{aligned}
\end{equation}
Equip this space with the shifts
\[
 \vartheta_s(B,X,\mathsf{S})=
 (B_{s+\cdot}-B_s,\ X_{s+\cdot},\ \mathsf{S}_{s+\cdot}/\mathsf{S}_s).
\]
For $f\in\operatorname{USC}_b(\mathbb R^m)$, set
\begin{equation}\label{eq:kim-park-valuation}
 \mathcal T_t f(x)=\sup_{\mathbb P\in\mathscr P_x}
                    \mathbb E^{\mathbb P}[\mathsf{S}_t f(X_t)].
\end{equation}
For $\gamma\in\Gamma$, use the coefficients in \eqref{eq:kim-park-state-and-kernel} to set
\begin{equation}\label{eq:kim-park-characteristics}
\begin{aligned}
 c_{\gamma}(y)&=-r(y)-\operatorname{tr}(\gamma k(y))+\frac12 v(y)^\top \gamma v(y),\\
 b_{\gamma}(y)&=b(y)+\sum_{i,j=1}^d \gamma_{ij}h_{ij}(y)-\sigma(y)\gamma v(y),\\
 A_{\gamma}(y)&=\sigma(y)\gamma\sigma(y)^\top.
\end{aligned}
\end{equation}

\begin{proposition}\label{prop:kim-park-valuation}
Under the above assumptions, the following hold.
\begin{enumerate}[resultparts]
\item\label{item:kim-park-realization}
Equation~\eqref{eq:kim-park-valuation} defines a dynamic sublinear
valuation with stochastic realization
\[
(\Omega_*,\mathcal F,(\mathscr P_x)_{x\in\mathbb R^m},
(\mathcal F_t^0)_{t\ge0},(\vartheta_t)_{t\ge0},X,\mathsf{S})
\]
as specified above.
\item\label{item:kim-park-assumptions}
This valuation satisfies Assumptions~\ref{ass:local-specification}
and~\ref{ass:long-term}. Its upper generating function from
Proposition~\ref{prop:upper-generating-function} is
\begin{equation}\label{eq:kim-park-generator}
 G(x,z,p,H)=\max_{\gamma\in\Gamma}
 \bigl\{c_{\gamma}(x)z+b_{\gamma}(x)\cdot p+\frac12\operatorname{tr}(A_{\gamma}(x)H)\bigr\},
\end{equation}
where $c_{\gamma},b_{\gamma},A_{\gamma}$ are given by \eqref{eq:kim-park-characteristics}.
\end{enumerate}
\end{proposition}

\begin{proof}
For part~\ref{item:kim-park-realization}, let $\widehat{\mathbb E}$ denote the $G$-expectation on the path space of $B$ and let $L^1_G$ denote its domain, as in \citet{KimPark2025}.
Fix a representing martingale law of $B$.
The first equation in
\eqref{eq:kim-park-state-and-kernel} has a unique strong solution and the
second determines $\mathsf{S}$. Thus $\mathscr P_x$ consists of the corresponding
joint laws, and \eqref{eq:kim-park-valuation} agrees with
$\widehat{\mathbb E}[\mathsf{S}_t f(X_t)]$ whenever the argument belongs to
$L^1_G$. The shifts defined above satisfy
\eqref{eq:sdf-shift} on every path. The bracket constraint is stable under
conditioning and pasting \citep[Proposition~3.1]{nutz2013constructing}.
Since \eqref{eq:kim-park-state-and-kernel} restarts with initial data
$(0,X_s,1)$, the conditional joint law solves the same equations.
Conversely, pasting any admissible continuation kernel preserves the
martingale and covariation identities of those equations before and
after the pasting time. This gives
Definition~\ref{def:sdf-realization}\ref{itm:sdf-realization-restarts}.

For compact sets of initial states, the joint laws are weakly compact.
To see this, adjoin $[B]$ as a fourth coordinate. Its paths start at
zero and satisfy $([B]_t-[B]_s)/(t-s)\in\Gamma$ for $s<t$. This is a closed
constraint, equivalent to absolute continuity with derivative in $\Gamma$
by compactness and convexity. The boundedness of $\sigma$, the linear
growth of $b,h_{ij},r,k_{ij}$ and $|v|^2$, and the
Burkholder--Davis--Gundy inequality give tightness of $(B,X,\log \mathsf{S},[B])$ on
each finite horizon, uniformly for initial states in a compact set.
For closedness, apply smooth compactly supported martingale tests to
$(B,X,\log \mathsf{S})$. By \eqref{eq:kim-park-state-and-kernel}, their drift integrals
involve continuous integrands against $dt$ and $d[B^i,B^j]$. In particular,
\[
 d[(B,X,\log \mathsf{S})]_t
 =\begin{pmatrix}I_d\\ \sigma(X_t)\\ -v(X_t)^\top\end{pmatrix}
  d[B]_t\,
  \begin{pmatrix}I_d & \sigma(X_t)^\top & -v(X_t)\end{pmatrix}.
\]
These integrals pass to locally uniform limits since the paths of $[B^i,B^j]$
have uniformly bounded variation on finite horizons. Thus each weak limit
satisfies the same martingale tests with the limiting initial state.
In particular, the localized tests for $B^i$ and $B^iB^j$ identify the
$(i,j)$ entry of the fourth coordinate with $[B^i,B^j]$ under the limiting law. Projecting onto the first three coordinates and exponentiating
the third yields the claimed compactness of the laws of $(B,X,\mathsf{S})$ and a
closed graph for $x\mapsto\mathscr P_x$.

Under a law with $d[B]_t=\alpha_t\,dt$, put
$M_t^{\mathsf{S}}=-\int_0^t v(X_s)\cdot dB_s$. By \eqref{eq:kim-park-characteristics}
and \eqref{eq:kim-park-coefficient-conditions},
\begin{equation}\label{eq:kim-park-discount-bound}
 \mathsf{S}_t=\mathcal E(M^{\mathsf{S}})_t\exp\!\left(\int_0^t c_{\alpha_s}(X_s)\,ds\right)
 \le\mathcal E(M^{\mathsf{S}})_t .
\end{equation}
In particular, $\sup_{\mathbb P\in\mathscr P_x}\mathbb E^{\mathbb P}\mathsf{S}_t\le1$.
For any $p>1$, Cauchy--Schwarz applied to $\mathcal E(2pM^{\mathsf{S}})_t^{1/2}$
gives $\mathbb E^{\mathbb P}\mathsf{S}_t^p\le
(\mathbb E^{\mathbb P}\exp((2p^2-p)[M^{\mathsf{S}}]_t))^{1/2}$.
By \citet[Lemma~6.1 and (6.9)]{KimPark2025}, the right-hand side is
bounded uniformly over $\mathbb P\in\mathscr P_x$, $t\le T$, and $x$
in a compact set. Indeed, $[M^{\mathsf{S}}]_T\le C\int_0^T(1+|X_s|)\,ds$, and the
estimate in their proof of Lemma~6.1 is uniform on compact sets of
initial states. For bounded upper semicontinuous $f$ and $n\ge1$,
$(t,\omega)\mapsto(\mathsf{S}_t\wedge n)f(X_t)$ is bounded and upper
semicontinuous. The preceding moment bound allows $n\to\infty$ uniformly
in expectation. The compactness and Portmanteau argument in
Proposition~\ref{prop:counterexample-valuation} now gives \ref{V3}
and \ref{V4}. In view of \eqref{eq:kim-park-discount-bound}, the argument at
the beginning of Appendix~\ref{app:sdf-examples} applies to \eqref{eq:kim-park-valuation}.
Thus the valuation and the tuple satisfy Definitions~\ref{def:valuation} and~\ref{def:sdf-realization}, respectively.

For part~\ref{item:kim-park-assumptions}, fix $f\in C_b^\infty(\mathbb R^m)$. The product rule in
\eqref{eq:kim-park-state-and-kernel} gives the drift of $\mathsf{S}_t f(X_t)$ as
$\mathsf{S}_t L_{\alpha_t}f(X_t)\,dt$, where
\[
 L_{\gamma} f=c_{\gamma} f+b_{\gamma}\cdot\nabla f+\frac12\operatorname{tr}(A_{\gamma}D^2f).
\]
In particular, $-\sigma \gamma v$ in \eqref{eq:kim-park-characteristics}
comes from $d[\mathsf{S},f(X)]$. The functions $L_{\gamma} f$ are equicontinuous on
compact sets and have at most linear growth, uniformly in $\gamma\in\Gamma$.
For $X_0=y$ in a compact set, the state equation gives
$\sup_{\mathbb P\in\mathscr P_y}
\mathbb E^{\mathbb P}[\sup_{s\le h}|X_s-y|^2]=O(h)$, and the
second equation gives $\mathsf{S}_s\to1$ in probability uniformly as $s\downarrow0$.
Together with the preceding moment estimates, these bounds yield
\[
 \sup_{\mathbb P\in\mathscr P_y}
 \frac1h\mathbb E^{\mathbb P}\int_0^h
 \big|\mathsf{S}_s L_{\alpha_s}f(X_s)-L_{\alpha_s}f(y)\big|\,ds\longrightarrow0
\]
locally uniformly in $y$. The stochastic integral in the product rule is
a true martingale on finite horizons by the same moment estimates.
Hence $(\mathcal T_h f(y)-f(y))/h\le\max_{\gamma\in\Gamma}L_{\gamma} f(y)+o(1)$.
Choosing a constant bracket density attaining the maximum at $y$
gives the reverse bound with the same uniform error. Thus \eqref{eq:relaxed-upper-generator} yields \eqref{eq:kim-park-generator}, verifying Assumption~\ref{ass:local-specification}. The discount
inequality in \eqref{eq:kim-park-coefficient-conditions} is also necessary
for \ref{V2}. For $\gamma\in\Gamma$, let $\mathbb E_x^\gamma$ denote expectation under the law in $\mathscr P_x$ with $d[B]_t=\gamma\,dt$. The expansion for
$f=1$ gives $\mathbb E_x^{\gamma} \mathsf{S}_h=1+h c_{\gamma}(x)+o(h)$. For either sign of $c_{\gamma}$, its at most linear growth and the exponential
moments in \citet[Lemma~6.1]{KimPark2025} justify the expansion by controlling
the factor
$\exp(\int_0^h c_{\gamma}(X_s)\,ds)$ in \eqref{eq:kim-park-discount-bound}.

Since \eqref{eq:kim-park-characteristics} is affine in $\gamma$ and $\Gamma$
is compact and convex, its image is exactly the support correspondence
in \eqref{eq:support-correspondence}. Let $\underline\sigma>0$ denote the lower volatility bound in
\citet[(2.4)]{KimPark2025}. Since $\gamma\ge\underline\sigma^2 I_d$ for every $\gamma\in\Gamma$, \eqref{eq:kim-park-characteristics} gives
$A_{\gamma}(x)\ge\underline\sigma^2\sigma(x)\sigma(x)^\top$. By continuity and
\eqref{eq:kim-park-coefficient-conditions}, the right-hand side has a
positive lower bound on each compact set, as required in
Assumption~\ref{ass:long-term}\ref{ass:local-specification-local-ellipticity}.
Conversely, every vector in the kernel of $\sigma(x)^\top$ lies in the
kernel of each $A_{\gamma}(x)$, so local ellipticity requires full row rank.

Let $\eta>0$ denote the dissipativity constant in \citet[(6.4)]{KimPark2025}.
Taking $x'=0$ in that inequality and dropping the nonnegative
quadratic term in $\sigma(x)-\sigma(0)$ gives
$x\cdot(b_{\gamma}(x)-b_{\gamma}(0))\le-\eta |x|^2$ for every $\gamma\in\Gamma$.
Since $A_{\gamma}(x)=\sigma(x)\gamma\sigma(x)^\top$ is bounded uniformly in $x$ and
$\gamma\in\Gamma$, choose $\delta>0$ with
$\delta\sup_{x,\gamma}\|A_{\gamma}(x)\|_{\rm op}<\eta$ and let $V(x)=e^{\delta |x|^2}$. Using
$c_{\gamma}\le0$ and $\sup_{\gamma}|b_{\gamma}(0)|<\infty$ in \eqref{eq:kim-park-generator},
we obtain
\[
 \frac{G[V](x)}{V(x)}
 =\max_{\gamma\in\Gamma}\bigl\{c_{\gamma}(x)+2\delta x\cdot b_{\gamma}(x)
      +\delta\operatorname{tr}A_{\gamma}(x)+2\delta^2x^\top A_{\gamma}(x)x\bigr\}
 \le C_0-\kappa |x|^2
\]
for some $C_0,\kappa>0$. Taking $\ell(x)=\kappa|x|^2$ in the argument
at the beginning of Appendix~\ref{app:sdf-examples} gives Assumption~\ref{ass:long-term}\ref{ass:lyapunov}.
\end{proof}

\begin{proposition}\label{prop:kim-park-factors}
Under the hypotheses of Proposition~\ref{prop:kim-park-valuation},
let $\lambda_{\mathrm{KP}},u,\widetilde M,L$ be as in \citet[Theorem~6.3]{KimPark2025},
where $\widetilde M$ is their positive symmetric $G$-martingale and $L$ their decreasing $G$-martingale.
The normalized positive eigenpair of \eqref{eq:kim-park-valuation} is
\[
 (\lambda_{\mathcal T},\phi_{\mathcal T})
 =\bigl(-\lambda_{\mathrm{KP}},e^{u-u(x_\circ)}\bigr).
\]
For each $x\in\mathbb R^m$, up to indistinguishability under every
$\mathbb P\in\mathscr P_x$, we have
\begin{equation}\label{eq:kim-park-normalized-kernel}
 \mathsf{S}_t B_t^\infty=e^{-\lambda_{\mathrm{KP}}t+u(X_t)-u(x)}\mathsf{S}_t
                 =\widetilde M_t e^{L_t}.
\end{equation}
The pullbacks of $\widetilde M$ and $-L$ by the coordinate $B$ give
common versions of $M^{\mathbb P}$ and $K^{\mathbb P}$ in Proposition~\ref{prop:sdf-model-factors}.
\end{proposition}

\begin{proof}
The proof of \citet[Theorem~6.3, following (6.19)]{KimPark2025}
gives $|u(x)|\le C(1+|x|)$. For $V(x)=e^{\delta|x|^2}$ as in the proof of
Proposition~\ref{prop:kim-park-valuation}\ref{item:kim-park-assumptions}, it follows
that $e^u/V^\theta\in C_0(\mathbb R^m)$ for every $\theta>0$.
Their theorem gives the second equality in \eqref{eq:kim-park-normalized-kernel}, where
$\widetilde M e^L$ is a $G$-martingale starting at one. Taking the
upper expectation gives $\mathcal T_t e^u=e^{\lambda_{\mathrm{KP}}t}e^u$ by
\eqref{eq:kim-park-valuation}, extended to $e^u$ by truncation.
By Proposition~\ref{prop:kim-park-valuation}\ref{item:kim-park-assumptions}
and uniqueness in Corollary~\ref{cor:critical-eigenpair-uniqueness}, the positive eigenpair in \eqref{eq:original-critical-eigenpair}
is $(-\lambda_{\mathrm{KP}},e^{u-u(x_\circ)})$. Corollary~\ref{thm:maturity-limits} then gives the first equality in
\eqref{eq:kim-park-normalized-kernel}. For each $x$, the symmetric
$G$-martingale $\widetilde M$ is a martingale under each representing
law of $B$. Its pullback has the same property in the joint filtration
since $X,\mathsf{S}$ are adapted to the completed filtration of $B$ under each
law. As $-L$ is continuous, nondecreasing, and starts at zero,
uniqueness in Proposition~\ref{prop:sdf-model-factors} gives the asserted
common versions.
\end{proof}

To verify \eqref{eq:sdf-common-drift-density} as claimed in Remark~\ref{rem:sdf-kim-park}, we recover the covariance of $B$ from its paths.
Apply the construction in the proof of
Proposition~\ref{prop:sdf-characteristics}\ref{part:sdf-characteristics-ii}
to the pathwise bracket $[B]$ to obtain a common predictable version
$\alpha$ of $d[B]/dt$, replacing values outside $\Gamma$ by a fixed element of $\Gamma$.
Under each $\mathbb P\in\mathscr P_x$, \eqref{eq:kim-park-state-and-kernel}
gives $q_t=-\sigma(X_t)\alpha_t v(X_t)$. It\^o's formula for
$\mathsf{S}=\exp(\log \mathsf{S})$, together with $b^{\mathbb P}=\beta^{\mathbb P}+q$
and $a=d[X]/dt$ from \eqref{eq:sdf-recovered-densities}, gives
\[
 (c_t^{\mathbb P},b_t^{\mathbb P},a_t)
 =\bigl(c_{\alpha_t}(X_t),b_{\alpha_t}(X_t),A_{\alpha_t}(X_t)\bigr)
 \qquad dt\otimes\mathbb P\text{-almost everywhere}.
\]
By \eqref{eq:kim-park-characteristics} and the predictability of $\alpha$ and $X$,
the right-hand side gives a
common predictable version of the triple in \eqref{eq:sdf-recovered-support}.
This verifies \eqref{eq:sdf-common-drift-density} in Theorem~\ref{prop:sdf-lawwise-decomposition}\ref{itm:sdf-lawwise-decomposition-1}.

Finally, we verify \eqref{eq:sdf-tilted-lyapunov} in Proposition~\ref{prop:sdf-symmetry-lyapunov} with $W(y)=1+|y|^2$.
By \eqref{eq:support-correspondence} and \eqref{eq:kim-park-generator},
$\mathfrak A_G(y)=\{(c_\gamma,b_\gamma,A_\gamma)(y):\gamma\in\Gamma\}$.
By \eqref{eq:kim-park-characteristics}, $b_\gamma$ has at most linear
growth and $A_\gamma$ is bounded, uniformly in $\gamma$.
Proposition~\ref{prop:kim-park-factors} gives $\log\phi_{\mathcal T}=u-u(x_\circ)$.
The common Lipschitz bound in the proof of \citet[Theorem~5.2]{KimPark2025}
passes to $u$ by locally uniform convergence. Thus
$\nabla\log\phi_{\mathcal T}$ is essentially bounded. For almost every $y$
and every $\gamma\in\Gamma$ we therefore have
\[
 2y^\top\bigl(b_\gamma(y)+A_\gamma(y)\nabla\log\phi_{\mathcal T}(y)\bigr)
 +\operatorname{tr} A_\gamma(y)\le C(1+|y|^2),
\]
which proves \eqref{eq:sdf-tilted-lyapunov}. By Proposition~\ref{prop:sdf-symmetry-lyapunov}, $M$ is therefore symmetric.

\subsection{A strict local martingale under one admissible law}
\label{app:strict-local}

On the canonical space of Section~\ref{app:sdf-aggregation-failure}, put
$r(y)=(12-e^{y/4})^+$ and $\mathsf S_t=\exp(-\int_0^t r(X_s)\,ds)$.
Let $\mathscr P_x$ consist of all laws under which $X_0=x$ and
\begin{equation}\label{eq:strict-state}
 dX_t=(r(X_t)-10-3u_t)\,dt+\sqrt{2+4u_t}\,dW_t,
 \qquad 0\le u_t\le 4e^{X_t/4},
\end{equation}
for a predictable $u$ and a Brownian motion $W$ in the usual
augmentation of the coordinate filtration.
Define $\mathcal T$ by \eqref{eq:sdf-representation}. For $y\in\mathbb R$, put
\begin{equation}\label{eq:strict-generators}
\begin{aligned}
 G[f](y)&=f''(y)+(r(y)-10)f'(y)-r(y)f(y)
           +4e^{y/4}\bigl(2f''(y)-3f'(y)\bigr)^+,\\
 G_0[f](y)&=G[f](y)+r(y)f(y).
\end{aligned}
\end{equation}
Under \eqref{eq:strict-state}, maximizing the drift of $\mathsf S f(X)$
over $u$ gives $\mathsf S G[f](X)$, and maximizing the drift of
$f(X)$ gives $G_0[f](X)$.

\begin{proposition}\label{prop:strict-valuation}
The above data give a stochastic
realization of a dynamic sublinear valuation satisfying
Assumptions~\ref{ass:local-specification} and~\ref{ass:long-term} with
upper generating function $G$ in \eqref{eq:strict-generators}.
For $x_\circ=0$, the positive eigenpair is $(9,y\mapsto e^y)$,
and the factors in Proposition~\ref{prop:sdf-model-factors} admit the
common versions
\begin{equation}\label{eq:strict-factors}
 K_t=\tfrac14([X]_t-2t)=\int_0^t u_s\,ds,\qquad
 M_t=e^{9t+X_t-x+K_t}\mathsf S_t .
\end{equation}
The state process $X$ is nonexplosive under every admissible law.
For $u=0$, $M=N$ is a martingale. For $u_t=4e^{X_t/4}$, $M$ is a strict
local martingale satisfying \eqref{eq:strict-mass-bound}.
\end{proposition}

\begin{proof}
Set $V(y)=e^{3y/2}+e^{-y}$. Since $2V''-3V'=5e^{-y}$,
\eqref{eq:strict-generators} gives
\[
 \lim_{y\to-\infty}\frac{G[V](y)}{V(y)}=-13,\qquad
 \lim_{y\to+\infty}\frac{G[V](y)}{V(y)}=-\frac{51}{4}.
\]
Thus \eqref{eq:geometric-lyapunov} holds with $\alpha=25/2$.
Since $G[-1]=r\le12$, we may take $\psi=1$ and $\beta=12$ in
\eqref{eq:lower-lyapunov-test}. The covariance in \eqref{eq:strict-state}
is at least two. Moreover, $G_0[V]=G[V]+rV$ by \eqref{eq:strict-generators},
so $r\le12$ and \eqref{eq:geometric-lyapunov} give $G_0[V]\le CV$ for some $C$.
This is the bound required for \eqref{eq:strict-state} in the proof of
Proposition~\ref{prop:counterexample-valuation}. The argument there gives
nonexplosion, the stochastic realization and Assumption~\ref{ass:local-specification}.

For $Z_t=e^{9t+X_t-x}\mathsf S_t$,
\eqref{eq:strict-state} gives
\[
 \frac{dZ_t}{Z_t}=-u_t\,dt+\sqrt{2+4u_t}\,dW_t .
\]
Hence $Z$ is a supermartingale under every law and a martingale for
$u=0$. For every $\theta\in(\beta/\alpha,1)=(24/25,1)$,
$\varphi(y)=e^y$ belongs to $C_{V^\theta,0}(\mathbb R)$.
Using \eqref{eq:sdf-representation} by truncation gives
$\mathcal T_t\varphi=e^{-9t}\varphi$. Since $\varphi(0)=1$, uniqueness in
Corollary~\ref{cor:critical-eigenpair-uniqueness} gives $(\lambda_{\mathcal T},\phi_{\mathcal T})=(9,\varphi)$
in \eqref{eq:original-critical-eigenpair} for $x_\circ=0$. By Corollary~\ref{cor:robust-sdf-factorization}, $N=Z$.
Since $[X]_t=2t+4\int_0^t u_s\,ds$, the process $K$ in
\eqref{eq:strict-factors} equals $\int_0^\cdot u_s\,ds$ and $Ze^K$ is
a local martingale. Uniqueness in Proposition~\ref{prop:sdf-model-factors} proves \eqref{eq:strict-factors}.

By \eqref{eq:strict-state} and \eqref{eq:strict-factors},
$dM_t/M_t=\sqrt{2+4u_t}\,dW_t$. Thus $M=N$ is a martingale for $u=0$.
For $u_t=1\wedge 4e^{X_t/4}$, $M$ is still a martingale by Novikov's
criterion, while $K_t>0$ and $\mathbb E^{\mathbb P}[N_t]<1$ for $t>0$.
For $u_t=4e^{X_t/4}$, It\^o's formula gives the drift rate of
$M_te^{-X_t/4}$ as
\[
 -\tfrac14 M_te^{-X_t/4}
 \bigl(r(X_t)-\tfrac{33}{4}+\tfrac12u_t\bigr)\le-\tfrac14 M_t,
\]
since $r(y)\ge12-e^{y/4}$. Hence
$M_te^{-X_t/4}+\tfrac14\int_0^t M_s\,ds$ is a nonnegative local
supermartingale. As $M$ is a supermartingale, for $T>0$ we obtain
\[
 \mathbb E^{\mathbb P}[M_T]
 \le \frac1T\int_0^T\mathbb E^{\mathbb P}[M_s]\,ds
 \le \frac{4e^{-x/4}}{T}.
\]
This proves \eqref{eq:strict-mass-bound} and the strict local martingale property in Remark~\ref{rem:sdf-strict-local}.
For $T>4e^{-x/4}$, Theorem~\ref{thm:sdf-finite-horizon} now implies that the distributions of
$K_{\sigma_n}$ under the measures in \eqref{eq:sdf-stopped-change} are not tight as $n$ varies.
\end{proof}

\Needspace{5\baselineskip}
\section*{Statements and Declarations}

\subsection*{Conflict of interest}
The authors have no conflicts of interest to declare.

\subsection*{Author contributions}
All authors equally contributed to the writing and to the review of the entire
manuscript.

\subsection*{Data availability}
No datasets were generated or analysed during this study.

\subsection*{Funding}
Hyungbin Park was supported by grants from the National Research
Foundation of Korea (NRF) funded by the Ministry of Science and ICT
(2022R1A5A6000840 and RS-2026-25488333) and by the Basic Science Research
Program through the NRF funded by the Ministry of Education
(RS-2019-NR040082). The authors gratefully acknowledge financial support
from the Institute for Research in Finance and Economics at Seoul National
University.

\subsection*{Statement on AI use}
The authors used ChatGPT (OpenAI) to improve the language and
readability of the article and to assist in correcting errors.
The ideas and results
presented in this article are the authors' original intellectual contributions.
The authors take full responsibility for the content of the article, including
its mathematical statements and proofs.

\bibliographystyle{plainnat}
\bibliography{references}

\end{document}